\documentclass[a4paper,11pt]{article}
\usepackage[T1]{fontenc}
\usepackage{lmodern}
\usepackage{jheppub}
\usepackage{mathtools,booktabs,array,bm,microtype}
\usepackage[dvipsnames]{xcolor}
\usepackage{tikz,orcidlink}

\makeatletter
\def\@fpheader{\relax}
\makeatother

\hypersetup{bookmarksdepth=3,pdfauthor={Vishnu Jejjala},pdftitle={The non-Abelian D-brane effective action from the Drinfeld associator}}

\newcommand{\Tr}{\operatorname{Tr}}
\newcommand{\STr}{\operatorname{STr}}
\newcommand{\tr}{\operatorname{tr}}
\newcommand{\YM}{\mathrm{YM}}
\newcommand{\disk}{\mathrm{disk}}
\newcommand{\ii}{\mathrm{i}}
\newcommand{\dd}{\mathrm{d}}
\newcommand{\cL}{\mathcal{L}}
\newcommand{\cA}{\mathcal{A}}
\newcommand{\Q}{\mathbb{Q}}
\newcommand{\XX}{\mathbb{X}}
\newcommand{\VV}{\mathsf{V}}
\newcommand{\im}{\operatorname{im}}
\newcommand{\rank}{\operatorname{rank}}

\title{The non-Abelian D-brane effective action\\ from the Drinfeld associator}

\author{Vishnu Jejjala\,\orcidlink{0000-0003-2603-6717}}

\affiliation{Mandelstam Institute for Theoretical Physics, School of Physics, University of the Witwatersrand, Johannesburg, South Africa}
\affiliation{National Institute for Theoretical and Computational Sciences (NITheCS), Gauteng, South Africa}

\emailAdd{v.jejjala@wits.ac.za}

\abstract{
We construct a non-Abelian extension of the Dirac--Born--Infeld effective action for the massless bosonic fields on coincident D-branes in flat space.
The commutator of two covariant derivatives relates the ordering of field strengths to derivative corrections.
We determine both by matching spacetime tree amplitudes to the parity-even, single trace sector of the open superstring disk at arbitrary multiplicity and to all orders in $\alpha'$.
At each multiplicity, we subtract the complete tree amplitude of the lower interactions and express the remaining local contact in field strengths and covariant derivatives.
A single Drinfeld associator generates both the disk integrals and the products of lower interactions in this subtraction.
For a fixed number of field strengths and a suitable ordering of the derivatives, finite matrices sum the momentum expansion near the origin.
With the Abelian disk normalization, the action reduces to a sum of Born--Infeld determinants on covariantly constant Cartan backgrounds.
Dimensional reduction gives the flat space Myers determinant and its first correction from the four- and five-gluon amplitudes.
We give the interactions through fifth order in the inverse string tension, including the terms with six and seven field strengths.
At this order, we verify that fluctuations about constant Cartan magnetic fields in common planes receive no mass shift.}


\begin{document}
\maketitle

\renewcommand\baselinestretch{1.2}

\section{Introduction and summary}\label{sec:intro}

A D-brane is a dynamical object whose fluctuations we can study by scattering the open strings that end on it.
Our aim is to determine the non-Abelian generalization of the Dirac--Born--Infeld (DBI) action for coincident D-branes.
We begin with the actions of Leigh and Myers and explain what open string scattering tells us about a stack in flat space.

The boundary conditions on the string worldsheet specify the directions in which the endpoints of an open string are free to move~\cite{Dai:1989ua}.
In spacetime, these directions span the worldvolume of the brane, which carries Ramond--Ramond charge~\cite{Polchinski:1995mt}.
For a single D$p$-brane, the massless bosons of the open string are a gauge field $A_a$ on the worldvolume and scalars $X^i$ that describe transverse displacements of the brane.

Leigh derived the DBI action for these fields from the Dirichlet sigma model~\cite{Leigh:1989jq}.
His result extended the relation between open strings in a background gauge field and Born--Infeld electrodynamics~\cite{Fradkin:1985qd,Abouelsaood:1986gd}.
In flat space and in static gauge, the leading term in the derivative expansion is
\begin{equation}
 S_{\mathrm{DBI}}=-T_p\int \dd^{p+1}x\,
 \sqrt{-\det\!\left(\eta_{ab}+\partial_a X^i\partial_b X^i+\ell F_{ab}\right)}
 \,,\qquad \ell=2\pi\alpha'\,.
 \label{eq:leigh}
\end{equation}
We absorb the constant dilaton into the tension $T_p$.
At $F=0$, the square root gives the volume element of the moving brane.
For constant $X^i$, the action describes nonlinear electrodynamics.
The determinant also fixes the mixed interactions at this order, for example the response of a tilted brane to a uniform electromagnetic field.

When $N$ parallel D-branes coincide, the lightest modes of strings stretched between different branes become massless.
The fields now take values in the adjoint of $U(N)$~\cite{Witten:1995im}.
For mutually commuting scalars, the eigenvalues give the brane positions.
Myers used T-duality to determine couplings of the matrix coordinates to background fields~\cite{Myers:1999ps}.
In the dielectric effect he described, a Ramond--Ramond four-form field strength polarizes a collection of D$0$-branes into a configuration carrying a D$2$-brane dipole moment.
The three matrices describing the resulting fuzzy sphere obey the commutation relations of $\mathfrak{su}(2)$ up to a common scale.

Even in the absence of background flux, the determinant in~\eqref{eq:leigh} poses an ordering problem for a stack of branes.
We take the gauge fields to be Hermitian and write
\begin{equation}
 D_M=\partial_M+\ii[A_M,\,\cdot\,]\,,\qquad
 F_{MN}=\partial_M A_N-\partial_N A_M+\ii[A_M,A_N]\,.
 \label{eq:conv}
\end{equation}
These conventions imply
\begin{equation}
 [D_M,D_N]F_{PQ}=\ii[F_{MN},F_{PQ}]\,.
 \label{eq:ddf}
\end{equation}
By~\eqref{eq:ddf}, interchanging two adjacent field strengths in a color trace changes the interaction by a term with two covariant derivatives.
Tseytlin proposed symmetrizing the color trace of the Abelian answer and assigning commutators to the derivative corrections~\cite{Tseytlin:1997csa}.
Fluctuations of strings stretched between magnetized branes probe interactions omitted by the symmetrized trace~\cite{Hashimoto:1997gm,Denef:2000rj,Sevrin:2001ha}.

We determine the ordering and the derivative corrections together by matching spacetime tree amplitudes to the oriented open superstring disk.
At every multiplicity, the matching holds to all orders in $\alpha'$ at leading order in the string coupling $g_s$.
Our starting point is the parity-even gluon amplitude in ten dimensions, expanded about the trivial vacuum of a flat stack.
We work with cyclic color traces before imposing identities specific to finite $N$.
Dimensional reduction gives the couplings of the transverse scalars.
Local field redefinitions and an additive constant in the action leave the scattering amplitudes unchanged~\cite{Kamefuchi:1961sb,Criado:2018sdb}.

\subsection{From a scattering amplitude to a local interaction}

The interactions have the schematic form $(\alpha')^w D^{2k}F^r$, where we call $w$ the weight.
Kitazawa extracted terms at $w=3$ from the five-gluon amplitude~\cite{Kitazawa:1987xj}.
The full five-gluon calculation of Medina, Brandt, and Machado~\cite{Medina:2002nk} confirmed the action at this order obtained by Koerber and Sevrin~\cite{Koerber:2001uu}.
Supersymmetry gives an independent construction at the same order~\cite{Collinucci:2002ac}.
Koerber and Sevrin determined the bosonic action through $w=4$, with a sign correction by Sevrin and Wijns~\cite{Koerber:2002zb,Sevrin:2003vs}.
Barreiro and Medina recovered the same orders from the four-gluon amplitude and kinematic constraints on higher amplitudes~\cite{Barreiro:2012aw}.
For $r=4$ and $r=5$, the derivative expansion has been summed to all orders~\cite{deRoo:2003xv,Chandia:2003sh,Barreiro:2005hv}.
Other approaches use superspace equations of motion~\cite{Fujii:2023gkk}, Wilsonian string field theory, or homotopy transfer~\cite{Sen:2016qap,Erbin:2020eyc,Arvanitakis:2021ecw}.

To see how the interactions at successive multiplicities are related, we consider a term with four field strengths.
At five points, its quartic vertex can exchange a gluon with a Yang--Mills cubic vertex.
The nonlinear terms in $F$ and $D$ also give a direct five-gluon vertex.
Barreiro and Medina subtracted both contributions to isolate the five-field interaction to all orders in $\alpha'$~\cite{Barreiro:2005hv}.
At six points, the propagator can join two corrected quartic vertices.
A term proportional to the inverse propagator at either vertex leaves the pole residue unchanged and shifts the local part of the exchange.
The six-field contact must compensate for this shift.

Carrasco and Zekio{\u{g}}lu give a general prescription for isolating contact terms in scattering amplitudes and promoting amplitude numerators to differential operators~\cite{Carrasco:2025ymt}.
Their prescription applies to ordered amplitudes and explains how to adjust the contact for a given choice of lower vertices and propagator.
For the open superstring, they construct a five-point numerator and the corresponding operator and describe how to obtain color-dual numerators at arbitrary multiplicity.

We show that the entire reconstruction can be carried out directly on ordered disk amplitudes for any number of external gluons.
At each order in $\alpha'$, we prove that subtracting the complete tree amplitude of the lower interactions leaves a polynomial on the ten-dimensional mass shell, even where several factorization channels intersect.
We then use the Ward identities to replace the polarizations on all legs simultaneously by linearized field strengths without dividing by momentum invariants.
Promoting the field strengths and momenta to $F$ and $D$ in a chosen order fixes all the higher vertices of that interaction.
The resulting sum over trees gives a local gauge invariant action without requiring a choice of color-dual numerators.
At $w=5$, we carry the subtraction through the six- and seven-gluon amplitudes to determine $D^2F^6$ and $F^7$ in the same field variables.

\subsection{Why an associator enters}

At six points, the exchange of a gluon between two quartic vertices involves a product of two four-point disk integrals.
We would like a single prescription for this product and the integrals in the six-gluon amplitude.
The key is to understand how a single disk integral depends on the position of a vertex operator.

Let us begin with four vertex operators on the boundary of a disk in the cyclic order $(1,2,3,4)$.
We map the disk to the upper half-plane and use conformal symmetry to fix $z_1=0$, $z_3=1$, and $z_4=\infty$.
We integrate the position $z_2=x$ of the remaining operator from zero to one.
At either end of this interval, we can use the operator product expansion.
Near zero, we first combine operators 1 and 2, while near one, we first combine operators 2 and 3.
The two choices correspond to the two ways of placing parentheses around three objects, $(12)3$ and $1(23)$, as shown in Figure~\ref{fig:assoc}.

In spacetime, the parentheses tell us which gluons first combine to form an intermediate open string.
The string carries momentum $p_1+p_2$ in the $s$ channel and $p_2+p_3$ in the $t$ channel.
Summing over the open string spectrum in either channel gives the same ordered amplitude.
This is the duality of the Veneziano amplitude~\cite{Veneziano:1968yb}.

To relate the two expansions, we follow the integral as its upper endpoint moves from zero to one.
Up to an overall factor, the four-gluon integral takes the form $\int_0^1 \dd x\,y(x)/x$, where $y(x)$ is a product of powers of $x$ and $1-x$.
If we stop the integration at $x$, the derivative of the partial integral is $y(x)/x$.
The logarithmic derivative of $y(x)$ is a sum of simple poles at zero and one.
Putting $y(x)$ and the partial integral in a column thus gives a linear system with a pole at either end of the interval.
We have arrived at the Knizhnik--Zamolodchikov (KZ) equation~\cite{Knizhnik:1984nr}.

\begin{figure}[htbp]
\centering
\begin{tikzpicture}[
  x=1cm,y=1cm,
  rim/.style={draw=MidnightBlue,fill=MidnightBlue!4,line width=.75pt},
  fixed/.style={circle,draw=white,line width=.45pt,fill=MidnightBlue,inner sep=0pt,minimum size=5.2pt},
  moving/.style={fixed,fill=BrickRed,minimum size=6pt},
  every node/.style={font=\small}]
 \foreach \shiftx/\pos/\first/\last/\limit/\grouping/\chan in
 {-3.55/208/180/208/0/{(12)3}/s,3.55/332/332/360/1/{1(23)}/t}{
  \begin{scope}[shift={(\shiftx,0)}]
   \draw[rim] (0,0) circle (1.26);
   \draw[MidnightBlue!85,densely dashed,line width=.65pt]
     ({\first-26}:1.26) -- ({\last+26}:1.26);
   \draw[BrickRed!75,line width=1.85pt,line cap=round]
     (\first:1.26) arc[start angle=\first,end angle=\last,radius=1.26];
   \foreach \a/\k in {180/1,0/3,90/4}{
    \node[fixed] at (\a:1.26) {};
    \node[text=MidnightBlue] at (\a:1.55) {$\k$};
   }
   \node[moving] at (\pos:1.26) {};
   \node[text=BrickRed] at (\pos:1.58) {$2$};
   \node at (0,0) {$x\to\limit$};
   \node[font=\normalsize] at (0,-1.66) {$\grouping\quad(\chan\text{ channel})$};
  \end{scope}
 }
 \draw[->,>=stealth,line width=.8pt] (-1.34,0)--(1.34,0)
     node[midway,above=3pt,font=\normalsize] {$\Phi$};
 \node[below=2pt] at (-1.17,0) {$c_L$};
 \node[below=2pt] at (1.17,0) {$c_R$};
\end{tikzpicture}
\caption{\textsf{The two collision limits of the same ordered disk.
The dashed cuts show the intermediate open string in each channel.
The associator relates the two expansions at fixed cyclic order.}}
\label{fig:assoc}
\end{figure}

At any interior point, the value of the column determines the solution throughout the interval.
The matrix that transports the column from one point to another is a Wilson line.
To extend the Wilson line to the endpoints, we must account for the poles.
At each end, the residue fixes the leading behavior of the solution.
Factoring it out leaves finite boundary data $c_L$ at zero and $c_R$ at one.
The matrix $\Phi$ that takes $c_L$ to $c_R$ for the same solution is the Drinfeld associator of the KZ equation~\cite{Drinfeld:1989st,Drinfeld:1991}.
Its name refers to the change of parentheses in Figure~\ref{fig:assoc}.

For four gluons, a matrix element of $\Phi$ gives the form factor that multiplies the Yang--Mills amplitude.
A local $F^4$ interaction leaves both massless pole residues unchanged, so factorization on these poles alone cannot fix its coefficient.
In Section~\ref{sec:amplitudes}, we will see how the first correction to the identity in $\Phi$ gives this coefficient as a sum over massive open string levels.

At higher multiplicity, the column contains more integrals, but each integration step still involves just two residue matrices built from the external momenta.
Since these matrices need not commute, their order in the expansion of the Wilson line matters.
We label them by the letters $0$ and $1$ according to the location of the pole.
For example, $01$ and $10$ represent the two possible orders of the two matrices.
The coefficient of each word is an iterated integral independent of the momenta.
We can therefore use the same series of words at every multiplicity~\cite{Drummond:2013vz,Broedel:2013aza,Kaderli:2019dny}.

Mafra and Schlotterer developed a Berends--Giele recursion for the $\alpha'$ expansion of disk integrals at arbitrary multiplicity~\cite{Mafra:2016mcc}.
They expressed this recursion as the equation of motion of non-Abelian $Z$-theory, a theory of scalars whose tree amplitudes are the disk integrals.
They also suggested that evaluating the associator on a suitable pair of operators might generate the tree-level effective action of the open superstring from super Yang--Mills theory.

We construct this pair of operators for the massless bosons on a space that includes the disk integrals, the local couplings, and their products.
We extend the action of each letter on the disk integrals to the coefficients of the local interactions built from $F$ and $D$.
The matching equation determines how a variation of the disk integrals changes the couplings at successive multiplicities.

Let us consider again the six-gluon exchange.
A string correction at each end of the propagator gives a product of two ordered integrals.
The shuffle identity expresses this product as a sum over all ways of interleaving the two sequences of letters.
The product rule generates precisely these interleavings, since each letter can act at either end of the propagator.
Applying this rule to every vertex of a tree allows a single associator to generate the disk amplitude and the complete subtraction, including the regular parts of exchange diagrams.

With the overall coupling $g^{-2}=T_p\ell^2$ extracted and the vacuum energy omitted, our answer is
\begin{equation}
 \boxed{\displaystyle
 g^2\cL_{\mathrm{eff}}=-\frac14\Tr_c F_{MN}F^{MN}
  +\Pi_U\,\Phi(\alpha'\XX_0,\alpha'\XX_1)\,\mathbf e_\varnothing\,.}
 \label{eq:answer}
\end{equation}
The column $\mathbf e_\varnothing$ specifies the Yang--Mills starting point, the matrices $\XX_b$, $b=0,1$, implement the two variations, and $\Pi_U$ selects the local interactions.
The matrices depend on how we lift each gluon contact term to a local gauge invariant interaction.
Once we fix these lifts, the associator generates the sum over trees at every multiplicity, as shown in~\eqref{eq:physical-action}.

To evaluate~\eqref{eq:answer} through successively higher orders in $\alpha'$, we need increasingly large blocks of the matrices $\XX_b$.
Our second result is that once we fix the number $r$ of field strengths, we can sum the \emph{entire} derivative expansion with matrices of fixed size.
For a suitable ordering of the covariant derivatives, the scalar coefficient $h_\gamma$ of each tensor $T_\gamma$ takes the form
\begin{equation}
 \boxed{\displaystyle
 h_\gamma=l_\gamma\,\Phi(\alpha' X_{0,\gamma},\alpha' X_{1,\gamma})\,c_\gamma\,.}
 \label{eq:finite-intro}
\end{equation}
The entries of the row $l_\gamma$, the column $c_\gamma$, and the two matrices are polynomials in the momentum invariants.
Adding derivatives simply requires reading longer words in the same two matrices.
The momentum series converges near the origin before covariantization, and the sum over $r$ is formal.

We use the five-gluon amplitude as a running example.
In Section~\ref{sec:amplitudes}, we compute the disk integrals.
In Section~\ref{sec:reconstruction}, we subtract the diagrams fixed by four-gluon scattering.
Sections~\ref{sec:section} and~\ref{sec:operators} establish locality and derive~\eqref{eq:answer} at arbitrary multiplicity.
At five points, we construct the two matrices explicitly through order $(\alpha')^3$.
Section~\ref{sec:reduction} identifies the determinant in~\eqref{eq:answer} and shows how the five-field interaction corrects the flat space Myers action.

We then examine~\eqref{eq:answer} from two complementary perspectives, holding either the number of field strengths or the order in $\alpha'$ fixed.
Section~\ref{sec:example} sums the derivative expansion of a six-gluon exchange.
In Section~\ref{sec:vertices}, we determine the interactions through order $(\alpha')^5$, including the six- and seven-field terms, and check the resulting action on magnetized branes.
Section~\ref{sec:finite} constructs the finite matrices in~\eqref{eq:finite-intro} for general $r$, and Section~\ref{sec:outlook} discusses the consequences for D-branes.

\noindent
\begin{minipage}{\linewidth}
The following table summarizes how the two letters $b=0,1$ act at each stage of the calculation.
\begin{center}
\small
\setlength{\tabcolsep}{4pt}
\renewcommand{\arraystretch}{1.12}
\begin{tabular}{@{}cl>{\raggedright\arraybackslash}p{.343\linewidth}>{\raggedright\arraybackslash}p{.395\linewidth}@{}}
\toprule
Section & Matrices & What they act on & What the associator gives\\
\midrule
\ref{sec:amplitudes} & $X_{b,j}$ & A column of partial integrals & One integration on the disk\\[3pt]
\ref{sec:operators} & $\XX_b$ & Disk coefficients, couplings, and their products & The local action, graded by multiplicity and weight\\[3pt]
\ref{sec:example} & $\mathsf C_{b,I}$ & The two currents joined by a gluon propagator & Gluon exchange between quartic vertices, with $34^2$ states per channel\\[3pt]
\ref{sec:finite} & $X_{b,\gamma}$ & Momentum polynomials for tensor $\gamma$ at fixed $r$ & Its full derivative expansion from a finite pair\\
\bottomrule
\end{tabular}
\end{center}
\end{minipage}
\smallskip

\section{The disk and the associator}\label{sec:amplitudes}

The input to the non-Abelian DBI action is a scattering amplitude for each cyclic ordering of the external gluons.
We start with the single integral that fixes the quartic interaction.
At five points, a second integration mixes two orderings, and we can see why the same associator computes the disk integrals for any number of gluons.

\subsection{The four-gluon amplitude}

We use the mostly plus metric, take all momenta incoming, and suppress the common factor $\ii/g^2$ and the ordered Chan--Paton trace in a partial amplitude.
The generators are normalized with the fundamental trace, so the color decomposition sums inequivalent cyclic words and keeps both orientations.
We write $Y_n$ for the Yang--Mills partial amplitude and $[\,\cdot\,]_w$ for the coefficient of $(\alpha')^w$.
With $s=-2p_1\cdot p_2$, $t=-2p_2\cdot p_3$, and $u=-s-t$, the first nontrivial example is
\begin{align}
 \cA_4^{\disk}&=V(s,t)Y_4\,,\qquad
 V(s,t)=-\alpha' s\int_0^1\dd x\, x^{-1-\alpha's}(1-x)^{-\alpha't}
 =\frac{\Gamma(1-\alpha's)\Gamma(1-\alpha't)}
 {\Gamma(1-\alpha'(s+t))}\,,\label{eq:four}\\
 \log V&=\sum_{w\geq 2}\frac{\zeta(w)}{w}(\alpha')^w
 \big[s^w+t^w-(s+t)^w\big]\,.
 \label{eq:log}
\end{align}
Analytic continuation of the Euler integral is understood.
We set $f_i=p_i\wedge\epsilon_i$ with $(p\wedge\epsilon)_{MN}=p_M\epsilon_N-p_N\epsilon_M$.
In our normalization, $K=-stY_4$ is the symmetric tensor
\begin{align}
 K(a,b,c,d)={}&4\tr(abcd+acbd+abdc)\nonumber\\
 &-\tr(ab)\tr(cd)-\tr(ac)\tr(bd)-\tr(ad)\tr(bc)\,,
 \label{eq:t8}
\end{align}
evaluated on the four $f_i$.
Here, $\tr$ contracts Lorentz indices, while $\Tr_c$ traces color.
The factors of $st$ remove the two possible Yang--Mills poles.
Since the disk three-point vertex is the Yang--Mills vertex, all of $\cA_4^{\disk}-Y_4$ can be assigned to a quartic interaction.
Writing this difference as $hK$ gives
\begin{align}
 h=\frac{1-V}{st}
 ={}&(\alpha')^2\zeta(2)+(\alpha')^3\zeta(3)(s+t)
 +(\alpha')^4\zeta(4)\big(s^2+\tfrac14 st+t^2\big)\nonumber\\
 &+(\alpha')^5\left[\zeta(5)(s+t)(s^2+st+t^2)
 -\zeta(2)\zeta(3)st(s+t)\right]+O\big((\alpha')^6\big)\,.
 \label{eq:h}
\end{align}
At four points, any ordering of $F^4$ supplies four momenta, and $F^5$ first contributes at five points.
The six momenta in $(s+t)K$ therefore require a $D^2F^4$ correction to the determinant at weight three.
Its gauge completion contributes to five-gluon scattering.

\subsection{From the four-point integral to the associator}

We can now derive the matrix in Figure~\ref{fig:assoc} and check the result against the ratio of gamma functions in~\eqref{eq:four}.
To do so, we let the upper limit of the integral vary and define
\begin{equation}
 y(x)=x^{-\alpha's}(1-x)^{-\alpha't}\,,\qquad
 V_x(s,t)=-\alpha's\int_0^x\frac{\dd z}{z}\,y(z)\,.
 \label{eq:partial-four}
\end{equation}
We want to compute $V_1(s,t)=V(s,t)$.
Since $\dd V_x/\dd x=-\alpha's\,y(x)/x$, differentiating both entries of the column gives
\begin{equation}
 \frac{\dd}{\dd x}\binom{y}{V_x}
 =\alpha'\left[
 \frac{1}{x}\underbrace{\begin{pmatrix}-s&0\\-s&0\end{pmatrix}}_{X_{0,1}}
 +\frac{1}{x-1}\underbrace{\begin{pmatrix}-t&0\\0&0\end{pmatrix}}_{X_{1,1}}
 \right]\binom{y}{V_x}\,.
 \label{eq:fourmat}
\end{equation}
The first subscript labels the pole and the second labels the integration step.
At four points, there is only one step.

To solve a system of this form, we collect a basis of solutions in the columns of a matrix $G$.
With the factors of $\alpha'$ included in the residues $X_0$ and $X_1$, the KZ equation reads
\begin{equation}
 \frac{\dd G}{\dd x}=\left(\frac{X_0}{x}+\frac{X_1}{x-1}\right)G\,,
 \qquad 0<x<1\,.
 \label{eq:kz}
\end{equation}
Near zero, the pole term alone gives $G=x^{X_0}=\exp(X_0\log x)$.
Near one, the corresponding factor is $(1-x)^{X_1}$.
We use these factors to normalize two bases of solutions of the full equation,
\begin{equation}
 \lim_{x\to0}G_0(x)x^{-X_0}=I\,,\qquad
 \lim_{x\to1}G_1(x)(1-x)^{-X_1}=I\,.
 \label{eq:kz-normalization}
\end{equation}
We take the limits order by order in the residues.
A solution $\Psi$ has two descriptions, $\Psi(x)=G_0(x)c_L=G_1(x)c_R$.
Thus, $c_R=\Phi c_L$, where the change of basis is
\begin{equation}
 \Phi(X_0,X_1)=G_1(x)^{-1}G_0(x)\,.
 \label{eq:phi}
\end{equation}
Differentiating the right hand side using~\eqref{eq:kz} shows that it is independent of $x$.
If the residues commute, $x^{X_0}(1-x)^{X_1}$ has both normalizations, and the associator is the identity.
In~\eqref{eq:fourmat}, it is the inclusion of the integral $V_x$ alongside $y$ that makes the two residues noncommuting.
This happens even for a single D-brane, where the Chan--Paton factors commute.

We can now read off the boundary data for our example.
Near zero, replacing $(1-z)^{-\alpha't}$ by one in~\eqref{eq:partial-four} gives $V_x\sim x^{-\alpha's}$, with the same leading coefficient as $y$.
The column $(1,1)^{\mathsf T}$ is an eigenvector of $X_{0,1}$ with eigenvalue $-s$, so removing $x^{-\alpha's}$ leaves $c_L=(1,1)^{\mathsf T}$.
At the other endpoint, the second row of $X_{1,1}$ vanishes, so removing the singular factor leaves the second component unchanged.
This component of $c_R$ is precisely the integral we want,
\begin{equation}
 V(s,t)=\begin{pmatrix}0&1\end{pmatrix}
 \Phi(\alpha' X_{0,1},\alpha' X_{1,1})\binom{1}{1}\,.
 \label{eq:four-transfer}
\end{equation}

\paragraph{Expanding the Wilson line:}
Let us integrate~\eqref{eq:kz} between two interior points and substitute the result back into the integral.
Repeating this step produces a sequence of nested integrals.
Each iteration introduces one of the two integration measures $\omega_0=\dd x/x$ and $\omega_1=\dd x/(x-1)$, together with the corresponding matrix.
Recording the successive choices as a word $v$ gives
\begin{equation}
 \Phi(X_0,X_1)=\sum_{v\in\{0,1\}^*}Z(v)X_{v_1}\cdots X_{v_{|v|}}\,.
 \label{eq:phi-words}
\end{equation}
The empty word contributes the identity.
The first letter denotes the outermost integral~\cite{Chen:1977oja}.
For example, the coefficient of $X_0X_1$ is
\begin{equation}
 Z(01)=\int_0^1\frac{\dd x}{x}\int_0^x\frac{\dd z}{z-1}
 =\int_0^1\frac{\dd x}{x}\,\log(1-x)
 =-\sum_{m=1}^\infty\frac{1}{m^2}=-\zeta(2)\,.
 \label{eq:period01}
\end{equation}
The minus sign comes from the denominator $z-1$.
More generally, the integrals converge for words starting in $0$ and ending in $1$.
Expanding each factor of $1/(1-x)$ as a geometric series gives multiple zeta values,
\begin{align}
 Z(v)&=\int_{1>x_1>\cdots>x_d>0}
       \omega_{v_1}(x_1)\cdots\omega_{v_d}(x_d)\,,\qquad d=|v|\,,\\
 Z(0^{a_1-1}1\cdots 0^{a_k-1}1)&=(-1)^k
 \sum_{m_1>\cdots>m_k>0}\frac{1}{m_1^{a_1}\cdots m_k^{a_k}}\,,
 \qquad a_1\geq 2\,.
 \label{eq:mzv}
\end{align}

For the other words, we cut off both endpoints and keep the constant term in the polynomial in the cutoff logarithms.
This prescription, called tangential regularization, implements~\eqref{eq:kz-normalization} and gives $Z(0)=Z(1)=0$.

Let us consider the product of two single integrals with the same cutoffs.
The two possible orderings of the integration variables divide the square of integration into two triangles.
For two iterated integrals, we likewise interleave the two ordered lists of variables in all possible ways.
Taking the constant term then gives the shuffle identity
\begin{equation}
 Z(u)Z(v)=\sum_{w\in\operatorname{Sh}(u,v)}Z(w)\,,
 \label{eq:shuffle}
\end{equation}
where each interleaving counts separately, even when several give the same word.
In particular, $0=Z(0)Z(1)=Z(01)+Z(10)$, so $Z(10)=\zeta(2)$.

The first correction to the identity in~\eqref{eq:phi-words} is therefore $-\zeta(2)[X_0,X_1]$.
In~\eqref{eq:four-transfer}, the product $X_{0,1}X_{1,1}$ contributes $st$, while $X_{1,1}X_{0,1}$ has zero second row.
We recover
\begin{equation}
 V(s,t)=1-(\alpha')^2\zeta(2)st+O\big((\alpha')^3\big)\,.
 \label{eq:four-check}
\end{equation}
Multiplying by $Y_4$ gives the quartic correction $(\alpha')^2\zeta(2)K$ in~\eqref{eq:h}.

\paragraph{The massive open string spectrum:}
The integer $m$ in the sum for $Z(01)$ in~\eqref{eq:period01} labels an open string mass level.
To see this, let us keep $s$ finite and take the forward limit $t\to0$ after subtracting the Yang--Mills amplitude.
Since $V(s,0)=1$, we can form $V(s,t)-1$ under the integral in~\eqref{eq:four} by replacing $(1-x)^{-\alpha't}$ with $(1-x)^{-\alpha't}-1$.
To first order in $t$, this difference is $-\alpha't\log(1-x)$.
Expanding the logarithm and setting $x=e^{-\tau}$ gives the open string pole expansion~\cite{Green:2019tpt},
\begin{align}
 h(s,0)&=-(\alpha')^2\int_0^1\frac{\dd x}{x}\,x^{-\alpha's}\log(1-x)\nonumber\\
 &=(\alpha')^2\sum_{m=1}^\infty\frac{1}{m}\int_0^\infty\dd\tau\,e^{-\tau(m-\alpha's)}
 =\sum_{m=1}^\infty\frac{1}{M_m^2(M_m^2-s)}\,,\qquad M_m^2=\frac{m}{\alpha'}\,.
 \label{eq:strip-spectrum}
\end{align}
The change of variable has a geometric meaning.
In the upper half-plane, $w=\log z$ maps the half annulus $x<|z|<1$ to a strip of width $\pi$ and length $\tau$.
As insertion 2 approaches insertion 1 in Figure~\ref{fig:assoc}, the strip becomes long.
The exponential in~\eqref{eq:strip-spectrum} describes an open string of mass $M_m$ propagating along this strip.
Integrating over its length gives the pole at $s=M_m^2$.
Each term in the sum includes all the states at that level that couple to the gluons.

For $|\alpha's|<1$, we can expand each propagator in powers of $s$.
At $s=0$, we recognize the integral for $Z(01)$ in~\eqref{eq:period01} and find
\begin{equation}
 h(0,0)=-(\alpha')^2 Z(01)=\sum_{m=1}^\infty\frac{1}{M_m^4}=(\alpha')^2\zeta(2)\,.
 \label{eq:quartic-moment}
\end{equation}
More generally, the coefficient of $s^k$ in $h(s,0)$ is $\sum_{m\geq1}M_m^{-2k-4}$.
Thus, the derivative corrections probe successive inverse moments of the open string spectrum.

For small nonzero $t$, the binomial expansion of $(1-x)^{-\alpha't}$ multiplies the $m$th term of the pole sum in~\eqref{eq:strip-spectrum} by $\prod_{j=1}^{m-1}(1+\alpha't/j)$.
This gives $h(s,t)$ as a sum over poles in $s$.
Since $h(s,t)=h(t,s)$, interchanging $s$ and $t$ gives the expansion in the other channel of Figure~\ref{fig:assoc}.
Both descriptions of the entire tower of intermediate strings follow from a single matrix element of the associator in~\eqref{eq:four-transfer}.

\subsection{Two integrations at five points}\label{sec:five-disk}

At five points, we can insert a gluon between the formation and decay of the intermediate string in Figure~\ref{fig:assoc}.
The four-point function $V$ supplies the boundary value for a second integration.
Together, the two integrations describe string propagation on either side of the extra insertion.
We fix $z_1=0$, $z_4=1$, and $z_5=\infty$, and write $z_2=z$ and $z_3=x$.
For the cyclic ordering $(1,2,3,4,5)$, the integration region is the triangle $0<z<x<1$.
We first integrate over $z$ at fixed $x$ and then let $x$ run from zero to one.

At four points, a single scalar function multiplies the Yang--Mills amplitude in~\eqref{eq:four}.
At five points, we need two Yang--Mills partial amplitudes~\cite{Mafra:2011nv,Mafra:2011nw,Mafra:2022wml},
\begin{equation}
 \cA_5^{\disk}=F_{(2,3)}\,Y(1,2,3,4,5)+F_{(3,2)}\,Y(1,3,2,4,5)\,.
 \label{eq:five-basis}
\end{equation}
The subscripts on $F$ record the order of legs 2 and 3 in the Yang--Mills amplitude.
Both disk functions are integrated over the same triangle.
With $K_{ij}=2p_i\cdot p_j$ and $K_{ijk}=K_{ij}+K_{ik}+K_{jk}$, the common Koba--Nielsen factor is
\begin{equation}
 W(z,x)=z^{\alpha'K_{12}}(x-z)^{\alpha'K_{23}}x^{\alpha'K_{13}}
 (1-z)^{\alpha'K_{24}}(1-x)^{\alpha'K_{34}}\,.
 \label{eq:five-weight}
\end{equation}
Each integrated leg $i$ contributes a sum of $K_{ij}/(z_i-z_j)$ over the legs $j$ to its left in the Yang--Mills ordering.
For example, in $(1,3,2,4,5)$, leg 2 follows both 1 and 3, so its factor is $K_{12}/z+K_{23}/(z-x)$.
Multiplying the factors for legs 2 and 3 gives
\begin{equation}
 \binom{F_{(2,3)}}{F_{(3,2)}}=(\alpha')^2\int_0^1\dd x\int_0^x\dd z\,W(z,x)
 \begin{pmatrix}
 \dfrac{K_{12}}{z}\left(\dfrac{K_{13}}{x}+\dfrac{K_{23}}{x-z}\right)\\[6pt]
 \dfrac{K_{13}}{x}\left(\dfrac{K_{12}}{z}-\dfrac{K_{23}}{x-z}\right)
 \end{pmatrix}\,.
 \label{eq:five-integrals}
\end{equation}
We first take the exponents to have sufficiently large positive real parts so that boundary terms vanish and then continue the result to small momenta.

\paragraph{The inner integral:}
The logarithmic derivative of $W$ with respect to $z$ has poles at the positions of operators 1, 3, and 4.
We associate an integral to each pole,
\begin{equation}
 \begin{pmatrix}q_1(x)\\q_3(x)\\q_4(x)\end{pmatrix}
 =\alpha'\int_0^x\dd z\,W(z,x)
 \begin{pmatrix}K_{12}/z\\K_{23}/(x-z)\\K_{24}/(1-z)\end{pmatrix}\,.
 \label{eq:five-q}
\end{equation}
Only two of these are independent, since
\begin{equation}
 q_1-q_3-q_4=\int_0^x\dd z\,\partial_z W(z,x)=0\,.
 \label{eq:five-ibp}
\end{equation}
We keep $q=(q_1,q_4)^{\mathsf T}$.
To express~\eqref{eq:five-integrals} in terms of $q$, we first use $x/[z(x-z)]=1/z+1/(x-z)$ in the upper row.
After factoring out $\alpha'\,\dd x/x$, the two rows become $(K_{13}+K_{23})q_1+K_{12}q_3$ and $K_{13}(q_1-q_3)$, respectively.
Eliminating $q_3$ gives
\begin{equation}
 \binom{F_{(2,3)}}{F_{(3,2)}}=\alpha'\int_0^1\frac{\dd x}{x}\,M q(x)\,,
 \qquad M=\begin{pmatrix}K_{123}&-K_{12}\\0&K_{13}\end{pmatrix}\,.
 \label{eq:five-outer}
\end{equation}

We can now follow $q$ as we move the third insertion.
Differentiating $W$ with respect to $x$ brings down a factor of $\alpha'[K_{13}/x+K_{23}/(x-z)+K_{34}/(x-1)]$.
For $q_1$, we can use the same partial fraction identity as above.
For $q_4$, we use $(x-1)/[(1-z)(x-z)]=1/(1-z)-1/(x-z)$.
We again eliminate $q_3$ by~\eqref{eq:five-ibp} and find
\begin{equation}
 \frac{\dd q}{\dd x}=\alpha'\left(\frac{M}{x}+\frac{N}{x-1}\right)q\,,
 \qquad N=\begin{pmatrix}K_{34}&0\\-K_{24}&K_{234}\end{pmatrix}\,.
 \label{eq:five-system}
\end{equation}
The same matrix $M$ governs the behavior at zero and supplies the integrand in~\eqref{eq:five-outer}.

\paragraph{The four-point boundary value:}
As $x$ tends to zero, the interval $0<z<x$ shrinks to a point, but the ratio $u=z/x$ still runs from zero to one.
On setting $z=xu$, the first three factors in~\eqref{eq:five-weight} supply a common power $x^{\alpha'K_{123}}$.
The measure $\dd z/z=\dd u/u$ survives the limit, while $\dd z/(1-z)$ supplies an extra power of $x$.
Thus,
\begin{align}
 \lim_{x\to0}x^{-\alpha'K_{123}}q(x)
 &=\alpha'K_{12}\int_0^1\frac{\dd u}{u}\,
 u^{\alpha'K_{12}}(1-u)^{\alpha'K_{23}}\binom{1}{0}\nonumber\\
 &=V(-K_{12},-K_{23})\,\mathbf e_1\,,\qquad
 \mathbf e_1=\binom{1}{0}\,.
 \label{eq:five-input}
\end{align}
The first application of the associator is therefore the four-point calculation~\eqref{eq:four-transfer}, evaluated on the five-point momenta.

\paragraph{The outer integral:}
We now repeat the step that led to~\eqref{eq:fourmat}.
We adjoin to $q(x)$ the column $r(x)=\alpha'\int_0^x\dd t\,t^{-1}Mq(t)$.
The resulting system has the same form as at four points, with the numbers $-s$ and $-t$ replaced by the matrices $M$ and $N$.
Explicitly,
\begin{equation}
 \frac{\dd}{\dd x}\binom{q}{r}
 =\alpha'\left[
 \frac{1}{x}\underbrace{\begin{pmatrix}M&0\\M&0\end{pmatrix}}_{X_{0,2}}
 +\frac{1}{x-1}\underbrace{\begin{pmatrix}N&0\\0&0\end{pmatrix}}_{X_{1,2}}
 \right]\binom{q}{r}\,.
 \label{eq:five-pair}
\end{equation}
Since $M\mathbf e_1=K_{123}\mathbf e_1$, integrating the leading term in~\eqref{eq:five-input} gives the same leading term for $r$.
At $x=1$, the lower block row of $X_{1,2}$ vanishes, so the last two entries of the normalized column give $r(1)$ directly.
The second application of the associator gives both disk functions,
\begin{equation}
 \binom{F_{(2,3)}}{F_{(3,2)}}=
 \begin{pmatrix}0&I_2\end{pmatrix}
 \Phi(\alpha' X_{0,2},\alpha' X_{1,2})
 \binom{\mathbf e_1}{\mathbf e_1}\,V(-K_{12},-K_{23})\,.
 \label{eq:five-transfer}
\end{equation}

\paragraph{The first string correction:}
At $\alpha'=0$, both associators reduce to the identity, and only $Y(1,2,3,4,5)$ survives.
The entry $-K_{24}$ of $N$ mixes the first component of $q$ into the second.
At weight two, the word $01$ in the second associator contributes $-\zeta(2)MN\mathbf e_1$.
Combining this with the correction to $V$ in~\eqref{eq:four-check} gives
\begin{align}
 F_{(2,3)}&=1-(\alpha')^2\zeta(2)
 \big(K_{12}K_{23}+K_{123}K_{34}+K_{12}K_{24}\big)+O\big((\alpha')^3\big)\,,\nonumber\\
 F_{(3,2)}&=(\alpha')^2\zeta(2)K_{13}K_{24}+O\big((\alpha')^3\big)\,.
 \label{eq:five-weight-two}
\end{align}
We can check the coefficient of the second ordering directly in~\eqref{eq:five-outer}.
The second row involves only $q_4$.
After extracting $(\alpha')^2 K_{13}K_{24}$, we can set $W=1$ to obtain the convergent integral
\begin{equation}
 \int_0^1\frac{\dd x}{x}\int_0^x\frac{\dd z}{1-z}=\zeta(2)\,.
 \label{eq:five-direct}
\end{equation}
The factors $K_{13}$ and $K_{24}$ cancel the poles of $Y(1,3,2,4,5)$ in the $13$ and $24$ channels.
Neither pair is adjacent in the original disk ordering.

\paragraph{Propagation between insertions:}
Let us follow the intermediate string as it interacts with gluon 3.
With $z=xu$, the variables $u$ and $x$ range independently from zero to one.
In the upper half-plane, the two half annuli $z<|\xi|<x$ and $x<|\xi|<1$ meet at the radius of insertion 3.
Under $w=\log\xi$, they become the two strips in Figure~\ref{fig:two-strips}, of lengths $\tau_1=-\log u$ and $\tau_2=-\log x$.
The string carries momentum $p_1+p_2$ along the first strip and $p_1+p_2+p_3=-(p_4+p_5)$ along the second.

\begin{figure}[!htbp]
\centering
\begin{tikzpicture}[x=1cm,y=1cm,>=stealth,
  edge/.style={draw=black!78,line width=.7pt},
  cut/.style={draw=black!60,densely dashed,line width=.52pt},
  leg/.style={circle,draw=white,line width=.45pt,fill=MidnightBlue,inner sep=0pt,minimum size=5.5pt},
  every node/.style={font=\small}]
 \fill[BrickRed!10] (2.12,0) arc(0:180:2.12) -- (-1.20,0) arc(180:0:1.20) -- cycle;
 \fill[MidnightBlue!13] (1.20,0) arc(0:180:1.20) -- (-.57,0) arc(180:0:.57) -- cycle;
 \foreach \r in {.57,1.20,2.12}{\draw[cut] (\r,0) arc(0:180:\r);}
 \draw[edge,->] (-2.38,0)--(2.84,0);
 \foreach \a/\i in {0/1,.57/2,2.12/4}{
   \node[leg] at (\a,0) {};
   \node[below=2pt] at (\a,0) {$\i$};
 }
 \node[leg,fill=BrickRed] at (1.20,0) {};
 \node[below=2pt,text=BrickRed] at (1.20,0) {$3$};
 \node[below=2pt] at (2.84,0) {$5$};
 \node[text=MidnightBlue] at (0,.87) {$m$};
 \node[text=BrickRed] at (0,1.65) {$n$};
 \draw[->,line width=.75pt] (2.70,.92)--(4.87,.92)
    node[midway,above=2pt] {$w=\log\xi$};
 \begin{scope}[shift={(5.10,0)}]
  \fill[MidnightBlue!13] (.92,0) rectangle (3.60,1.70);
  \fill[BrickRed!10] (3.60,0) rectangle (5.97,1.70);
  \foreach \h in {0,1.70}{
    \draw[edge] (.32,\h)--(6.57,\h);
    \draw[edge,dotted] (-.06,\h)--(.32,\h) (6.57,\h)--(6.95,\h);
  }
  \foreach \a in {.92,3.60,5.97}{\draw[cut] (\a,0)--(\a,1.70);}
  \draw[<->,MidnightBlue] (.92,1.94)--(3.60,1.94) node[midway,above] {$\tau_1$};
  \draw[<->,BrickRed] (3.60,1.94)--(5.97,1.94) node[midway,above] {$\tau_2$};
  \node[text=MidnightBlue] at (2.26,1.12) {level $m$};
  \node[text=BrickRed] at (4.785,1.12) {level $n$};
  \node[text=MidnightBlue] at (2.26,.58) {$p_1+p_2$};
  \node[text=BrickRed] at (4.785,.58) {$-p_4-p_5$};
  \foreach \a/\i in {.92/2,5.97/4}{\node[leg] at (\a,0) {};}
  \node[leg,fill=BrickRed] at (3.60,0) {};
  \node[below=2pt,text=BrickRed] at (3.60,0) {$3$};
  \foreach \a/\i in {0/1,.92/2,5.97/4,6.89/5}{\node[below=2pt] at (\a,0) {$\i$};}
 \end{scope}
\end{tikzpicture}
\caption{\textsf{Two successive intervals of open string propagation on the same disk.
On the left, the semicircles have radii $xu$, $x$, and $1$.
On the right, insertions 1 and 5 lie at the two infinite ends of the strip.
At insertion 3, the string can change its mass level.}}
\label{fig:two-strips}
\end{figure}

To see the two propagators, we write $\kappa_{ij}=\alpha'K_{ij}$ and use $K_{123}=K_{45}$ to separate the powers that measure the two lengths,
\begin{equation}
 W(xu,x)=u^{\kappa_{12}}x^{\kappa_{45}}B(u,x)
 \,,\qquad B(u,x)=(1-u)^{\kappa_{23}}(1-x)^{\kappa_{34}}(1-ux)^{\kappa_{24}}\,.
 \label{eq:strip-weight}
\end{equation}
The two rows of~\eqref{eq:five-outer} now read
\begin{align}
 F_{(2,3)}&=\mathcal J-\kappa_{12}\kappa_{24}\mathcal I
 \,,\qquad F_{(3,2)}=\kappa_{13}\kappa_{24}\mathcal I\,,
 \label{eq:strip-rows}\\
 \mathcal I&=\int_0^1\dd x\int_0^1\dd u\,\frac{W(xu,x)}{1-ux}
 \,,\qquad
 \mathcal J=\kappa_{12}\kappa_{45}\int_0^1\frac{\dd x}{x}\int_0^1\frac{\dd u}{u}\,W(xu,x)\,.
 \label{eq:strip-integrals}
\end{align}
Let $\rho_{mn}$ be the coefficient of $u^{m-1}x^{n-1}$ in $B(u,x)/(1-ux)$ and $\sigma_{mn}$ the coefficient of $u^mx^n$ in $B(u,x)$.
Integrating each monomial over the two strip lengths gives
\begin{align}
 \mathcal I&=\sum_{m,n\geq1}
 \frac{\rho_{mn}}{(m+\kappa_{12})(n+\kappa_{45})}
 \,,\qquad
 \mathcal J=\kappa_{12}\kappa_{45}\sum_{m,n\geq0}
 \frac{\sigma_{mn}}{(m+\kappa_{12})(n+\kappa_{45})}\,.
 \label{eq:strip-sums}
\end{align}
For example, the first integral over length gives $\int_0^\infty\dd\tau_1\,e^{-(m+\kappa_{12})\tau_1}=1/(m+\kappa_{12})$.
We first integrate where the series converge absolutely and then continue in the momentum invariants.

At a single massive pole, the disk factorizes on the physical states of an intermediate string, as in the five-gluon example of Bianchi and Guerrieri~\cite{Bianchi:2015yta}.
At simultaneous poles, cutting both strips gives a product of three-point amplitudes summed over the physical states at levels $m$ and $n$.
In the middle amplitude, gluon 3 couples the two intermediate strings.

Let us take $m=2$ and $n=1$.
In~\eqref{eq:strip-sums}, we need only $\rho_{21}=-\kappa_{23}$ and $\sigma_{21}=\kappa_{23}\kappa_{24}-\tfrac12\kappa_{34}\kappa_{23}(\kappa_{23}-1)$.
Writing $Y$ and $Y'$ for the two Yang--Mills amplitudes in~\eqref{eq:five-basis}, in that order, we find
\begin{equation}
 \underset{\kappa_{12}=-2}{\operatorname{Res}}\,
 \underset{\kappa_{45}=-1}{\operatorname{Res}}\,\cA_5^{\disk}
 =\left.\kappa_{23}(1-\kappa_{23})
 \big(\kappa_{34}Y-\kappa_{24}Y'\big)\right|_{\kappa_{12}=-2,\,\kappa_{45}=-1}\,.
 \label{eq:strip-residue}
\end{equation}
This residue is generically nonzero.
In Section~\ref{sec:five-subtraction}, we will see how the sums over both levels enter the local five-gluon interaction.

\subsection{Ordered disks at arbitrary multiplicity}\label{sec:all-disks}

At five points, the first integration determines a boundary value and the second produces the two coefficients in~\eqref{eq:five-basis}.
At $n$ points, there are $m=n-3$ integrations and $m!$ Yang--Mills orderings~\cite{Mafra:2011nv,Mafra:2011nw,Mafra:2022wml}.
We fix $z_1=0$, $z_{n-1}=1$, and $z_n=\infty$.
Let $S_m$ act on the $m$ labels $2,\ldots,n-2$ of the integrated punctures.
For $\sigma\in S_m$, we write $h\prec_\sigma i$ if $h$ precedes $i$ in $(1,\sigma,n-1,n)$.
In the natural ordering of the integration domain,
\begin{align}
 \cA_n^{\disk}
 &=\sum_{\sigma\in S_m} F_\sigma\,Y(1,\sigma,n-1,n)\,,\nonumber\\
 F_\sigma
 &=\int\limits_{0<z_2<\cdots<z_{n-2}<1}
   \dd z_2\cdots\dd z_{n-2}\,
   \prod_{1\leq a<b\leq n-1}|z_a-z_b|^{\alpha' K_{ab}}
   \prod_{i=2}^{n-2}\left(\alpha'\sum_{h\prec_\sigma i}\frac{K_{ih}}{z_i-z_h}\right)\,.
 \label{eq:disk}
\end{align}
For $n=5$, the two permutations reproduce the two rows of~\eqref{eq:five-integrals}.
For the six-gluon disk amplitude, see also~\cite{Oprisa:2005wu}.
The disk has a single boundary, and the $F_\sigma$ depend only on momentum products.
Since the Yang--Mills trees contract Lorentz indices with the metric, the full gluon amplitude on this disk is already parity even and single trace.

The key to iterating the construction is the rescaling in~\eqref{eq:five-input}.
We hold the last integrated puncture at $z_{n-2}=x$ and set $z_i=xu_i$ for $2\leq i\leq n-3$.
As $x$ tends to zero, the $u_i$ range over the ordered region $0<u_2<\cdots<u_{n-3}<1$.
The Koba--Nielsen factors among the first $n-2$ legs contribute a common power of $x$, just as the first three factors in~\eqref{eq:five-weight} gave $x^{\alpha'K_{123}}$.
Removing this power leaves a column of integrals with one fewer variable and $u_{n-2}=1$ as the new right endpoint.
Repeating the rescaling takes us back to a single Euler integral.
We then work outward, using the result at each step as the boundary data for the next.

The associator recursion for disk amplitudes is well established~\cite{Broedel:2013aza,Kaderli:2019dny}.
For the action, it is useful to have polynomial coefficients \emph{before} evaluating the periods $Z(v)$.
Appendix~\ref{app:disk} constructs integer boundary maps $i_j,\pi_j$ and matrices $X_{b,j}$ linear in the $K_{ab}$ such that
\begin{equation}
 T_j=\pi_j\Phi(\alpha' X_{0,j},\alpha' X_{1,j})i_j\,,
 \qquad F_\sigma=\big[T_mT_{m-1}\cdots T_1(1)\big]_\sigma\,.
 \label{eq:stages}
\end{equation}
The map $i_j$ places the incoming data in both blocks of the column, just as in~\eqref{eq:five-transfer}.
The associator transports the column to the other endpoint, and $\pi_j$ extracts the components needed for the next integration.
The last map $\pi_m$ selects the coefficients of the Yang--Mills amplitudes.
In the two independent coordinates of Section~\ref{sec:five-disk}, $T_1(1)=V(-K_{12},-K_{23})\mathbf e_1$, and $T_2$ sends this column to the two disk functions in~\eqref{eq:five-transfer}.

Each letter now supplies one power of a momentum product.
Thus, the coefficient of a word of length $w$ in a disk function is a homogeneous polynomial of degree $w$ in the $K_{ab}$.
All denominators in the corresponding amplitude come from Yang--Mills trees.
Since the disk functions are independent of the polarizations, each word satisfies the linear gluon Ward identities.

For the reconstruction, we also use tree factorization of the full disk amplitude on its massless poles with the Yang--Mills three-point normalization.
Individual Yang--Mills orderings can have poles that cancel in the sum, and the residues of a single word need not obey factorization.
We expand about zero momentum, where the massive poles have a Taylor expansion~\cite{Brown:2019wna}.
A cut of a purely bosonic tree cannot carry a single fermion since each side would have odd fermion number.
The ten-dimensional gluon sum includes the polarizations that become scalars after reduction.

\section{Separating contact interactions from exchange diagrams}\label{sec:reconstruction}

The disk amplitudes include processes that the lower interactions in the action already predict.
We isolate the new DBI coupling at each multiplicity by subtracting all such processes.
At five points, this will explain why the quartic interaction suffices at order $(\alpha')^2$ and what remains for $F^5$ at order $(\alpha')^3$.
At six points, two corrected vertices can occur in the same tree.

\subsection{The five-gluon subtraction}\label{sec:five-subtraction}

Let $U_4$ be a local gauge invariant interaction whose four-gluon vertex agrees on shell with $hK$ in~\eqref{eq:h}.
A gluon propagator can join this vertex to a Yang--Mills cubic vertex.
The nonlinear terms in $F$ and $D$ also allow $U_4$ to emit a fifth gluon directly.
We denote the sum of these contributions by $B_{54}U_4$.
Following Barreiro and Medina~\cite{Barreiro:2005hv}, we subtract this entire amplitude to isolate the contact
\begin{equation}
 C_5=\cA_5^{\disk}-Y_5-B_{54}U_4\,.
 \label{eq:fivecontact}
\end{equation}
We evaluate~\eqref{eq:fivecontact} at the first two orders at which the disk differs from Yang--Mills theory.

\paragraph{The disk contribution:}
We use $Y=Y_5$ and $Y'$ as in~\eqref{eq:strip-residue}.
For $w=2,3$, we strip off the common zeta value and write
\begin{equation}
 \frac{[\cA_5^{\disk}]_w}{\zeta(w)}
 =\begin{pmatrix}Y&Y'\end{pmatrix}\mathbf d_w\,,\qquad
 \mathbf d_w=\frac{1}{\zeta(w)}
 \left[\binom{F_{(2,3)}}{F_{(3,2)}}\right]_w\,.
 \label{eq:five-disk-coeff}
\end{equation}
At weight two, we already have~\eqref{eq:five-weight-two}.
At weight three, the words $001$, $010$, and $011$ in the second associator in~\eqref{eq:five-transfer} have periods $-\zeta(3)$, $2\zeta(3)$, and $\zeta(3)$, respectively.
Indeed, $Z(001)$ follows from~\eqref{eq:mzv}, and reflecting the integration interval gives $Z(011)=-Z(001)$.
Shuffling $0$ into $01$ gives $2Z(001)+Z(010)=0$.
The remaining words either have zero period or start with $1$ and vanish under the final projection.
Including the four-point boundary value gives
\begin{align}
 \mathbf d_2&=-\big[K_{12}K_{23}I_2+MN\big]\mathbf e_1\,,\nonumber\\
 \mathbf d_3&=\big[K_{12}K_{23}(K_{12}+K_{23})I_2-M^2N+2MNM+MN^2\big]\mathbf e_1\,.
 \label{eq:five-disk-orders}
\end{align}
In each line, the term proportional to $I_2$ comes from $V(-K_{12},-K_{23})$.
There is no cross term at weight three because neither associator has a term of weight one.

\paragraph{The sums over mass levels:}
Expanding~\eqref{eq:strip-sums} gives two distinct sums at weight three.
Let us keep them separate until we have expanded both disk functions,
\begin{equation}
 \Sigma_3=\sum_{m\geq1}\frac{1}{m^3}=-Z(001)
 \,,\qquad
 \Sigma_{2,1}=\sum_{m>n\geq1}\frac{1}{m^2n}=Z(011)\,.
 \label{eq:level-periods}
\end{equation}
At zero momentum, $B=1$, so $1/(1-ux)$ gives $\rho_{mn}=\delta_{mn}$ and $\mathcal I=\zeta(2)$, as in~\eqref{eq:five-direct}.
At first order in $\alpha'$, expanding the two propagators on this diagonal gives $-(K_{12}+K_{45})\Sigma_3$.
In the numerator, $\log(1-ux)/(1-ux)$ gives the diagonal coefficient $-\sum_{j=1}^{m-1}1/j$.
The other two logarithms couple unequal levels.
For instance, $\log(1-u)/(1-ux)$ gives $-1/(m-n)$ for $m>n$ and zero otherwise.
At fixed $m$, we can sum over $n$ by partial fractions,
\begin{equation}
 \sum_{m>n\geq1}\frac{1}{mn(m-n)}
 =\sum_{m\geq1}\frac{1}{m^2}\sum_{n=1}^{m-1}
 \left(\frac1n+\frac{1}{m-n}\right)
 =2\Sigma_{2,1}\,.
 \label{eq:unequal-levels}
\end{equation}
The term from $\log(1-x)$ gives the same sum with the roles of the levels reversed.
Thus,
\begin{equation}
 [\mathcal I]_1=-(K_{12}+K_{45})\Sigma_3
 -(2K_{23}+2K_{34}+K_{24})\Sigma_{2,1}\,.
 \label{eq:level-I}
\end{equation}

In $\mathcal J$, the terms with $m=0$ or $n=0$ give $V(-K_{12},-K_{23})+V(-K_{45},-K_{34})-1$, where we have counted the origin once.
In each four-point function, expanding the propagator gives $\Sigma_3$, while expanding its residue gives $\Sigma_{2,1}$, as we see from the pole expansion following~\eqref{eq:quartic-moment}.
For $m,n>0$, the first contribution comes from $\alpha'K_{24}\log(1-ux)$.
Its coefficient at $m=n$ is $-\alpha'K_{24}/m$.
Combining these contributions, we obtain
\begin{align}
 [\mathcal J]_3
 &=(K_{12}^2K_{23}+K_{45}^2K_{34}-K_{12}K_{45}K_{24})\Sigma_3\nonumber\\
 &\quad +(K_{12}K_{23}^2+K_{45}K_{34}^2)\Sigma_{2,1}\,.
 \label{eq:level-J}
\end{align}
The reflection of the integration interval that gave $Z(011)=-Z(001)$ now gives $\Sigma_{2,1}=\Sigma_3=\zeta(3)$.
Substitution in~\eqref{eq:strip-rows} reproduces both entries of $\mathbf d_3$ in~\eqref{eq:five-disk-orders}.
The Yang--Mills amplitudes multiplying these entries still contain massless poles.
To isolate the local coupling, we need the complete five-gluon amplitude of the quartic interaction.

\paragraph{What the quartic interaction predicts:}
To compute an exchange, we need the quartic vertex with one leg off shell.
For this example, we choose the following continuation of $s+t$ to four momenta $q_a$,
\begin{equation}
 Q(q_1,q_2,q_3,q_4)=-\sum_{a=1}^4 q_a\cdot q_{a+1}\,,\qquad q_5=q_1\,.
 \label{eq:five-Q}
\end{equation}
On shell, the four terms in the sum give $s/2$, $t/2$, $s/2$, and $t/2$, respectively.
Our quartic vertices at weights two and three, with the zeta values removed, are $K$ and $QK$.
To specify their higher vertices, we replace $f_a$ by $-\ii F_a$ and $q_a$ by $-\ii D_a$ acting on the same field strength.
We then multiply the four factors in color order and take $\tfrac14\operatorname{Re}\Tr_c$.
The four cyclic placements of the external waves cancel the factor of $1/4$.

Let us suppose legs 1 and 2 enter the same field strength.
With $P=p_1+p_2$, the Yang--Mills current including its propagator is
\begin{equation}
 J_{12}=\frac{(\epsilon_1\cdot\epsilon_2)(p_2-p_1)
 +2(p_1\cdot\epsilon_2)\epsilon_1-2(p_2\cdot\epsilon_1)\epsilon_2}{K_{12}}\,.
 \label{eq:five-current}
\end{equation}
The coefficient of the ordered pair in $-\ii F$ is
\begin{equation}
 f_{12}^{\rm pair}=
 \underbrace{P\wedge J_{12}}_{\text{exchange}}
 +\underbrace{\epsilon_1\wedge\epsilon_2}_{\text{direct emission}}\,.
 \label{eq:five-pair-field}
\end{equation}
The second term comes from the commutator in~\eqref{eq:conv}.
For a differentiated field strength, the connection gives two more terms,
\begin{equation}
 q_{1\mu}f_1\ \longmapsto\
 P_\mu f_{12}^{\rm pair}+\epsilon_{1\mu}f_2-\epsilon_{2\mu}f_1\,.
 \label{eq:vertices-pair}
\end{equation}
These are the two possible placements of the gluon from the connection relative to the linearized field strength.

\paragraph{Order \texorpdfstring{$(\alpha')^2$}{two}:}
We define $R_{12}=K(f_{12}^{\rm pair},f_3,f_4,f_5)$ and let $\sum_{\rm cyc}$ sum the five cyclic rotations of $12345$ without division.
Each adjacent pair can enter one of the four field strengths.
Substituting~\eqref{eq:five-pair-field} in $K$ gives
\begin{equation}
 \frac{[C_5]_2}{\zeta(2)}
 =\begin{pmatrix}Y&Y'\end{pmatrix}\mathbf d_2-\sum_{\rm cyc} R_{12}=0\,.
 \label{eq:five-sub-two}
\end{equation}
This cancellation requires the direct emission in~\eqref{eq:five-pair-field}.
The quartic interaction accounts for the entire string correction, including its regular part.
There are only three powers of momentum in the five-gluon amplitude at this order.
An independent $F^5$ interaction would require five, one for each linearized field strength.

\paragraph{Order \texorpdfstring{$(\alpha')^3$}{three}:}
At this order, we have the five powers of momentum needed for an $F^5$ contact.
First we must account for the two ways in which $Q$ changes the quartic contribution.
For the pair $12$, it weights $R_{12}$ by $Q(P,p_3,p_4,p_5)=(p_3+p_5)^2=K_{35}$.
The term $-q_1\cdot(q_2+q_4)$ in~\eqref{eq:five-Q} also places a covariant derivative on the first field strength.
Consequently, the connection in~\eqref{eq:vertices-pair} contributes
\begin{equation}
 \mathcal D_{12}=
 K\big((\epsilon_2\cdot(p_3+p_5))f_1
       -(\epsilon_1\cdot(p_3+p_5))f_2,f_3,f_4,f_5\big)\,.
 \label{eq:five-connection}
\end{equation}
To see how the result organizes into field strengths, we combine the two terms in~\eqref{eq:five-pair-field} using~\eqref{eq:five-current},
\begin{equation}
 \tfrac12 K_{12} f_{12}^{\rm pair}
 =(p_1\cdot\epsilon_2)f_1-(p_2\cdot\epsilon_1)f_2-[f_1,f_2]\,.
 \label{eq:five-bracket}
\end{equation}
Here, the commutator acts on Lorentz indices, $[f_i,f_j]^M{}_N=f_i{}^M{}_P f_j{}^P{}_N-f_j{}^M{}_P f_i{}^P{}_N$.
We sum over adjacent pairs and subtract both the weighted curvature terms and the connection terms from the disk.
Using~\eqref{eq:five-disk-orders}, we obtain
\begin{align}
 \frac{[C_5]_3}{\zeta(3)}
 &=\begin{pmatrix}Y&Y'\end{pmatrix}\mathbf d_3
   -\sum_{\rm cyc}\big(K_{35}R_{12}+\mathcal D_{12}\big)\nonumber\\
 &=\sum_{\rm cyc}\big[
 K([f_1,f_2],f_3,f_4,f_5)-K([f_1,f_3],f_2,f_4,f_5)\big]\,.
 \label{eq:five-sub-three}
\end{align}
All propagators have canceled, and each polarization occurs in a linearized field strength.
The two terms distinguish a pair of neighboring legs from a pair separated by one leg in the color trace.

We denote the last line of~\eqref{eq:five-sub-three} by $\mathcal Q_5(f_1,\ldots,f_5)$.
The corresponding term in $g^2\cL_{\rm eff}$ is
\begin{equation}
 (\alpha')^3\,\frac{\zeta(3)}{5}\operatorname{Re}\Tr_c
 \mathcal Q_5(-\ii F_1,\ldots,-\ii F_5)\,.
 \label{eq:five-density}
\end{equation}
The subscripts label copies of the same non-Abelian field strength, and the five cyclic placements cancel the factor of $1/5$.
In every contraction, we multiply the color matrices in the order $12345$, even when the Lorentz commutator pairs legs 1 and 3.
For this choice of quartic completion, the coefficient of $\mathcal Q_5$ has a simple spectral interpretation.
By~\eqref{eq:level-periods}, the contact in~\eqref{eq:five-sub-three} is
\begin{equation}
 (\alpha')^3[C_5]_3
 =\mathcal Q_5(f_1,\ldots,f_5)\sum_{m\geq1}\frac{1}{M_m^6}\,.
 \label{eq:five-moment}
\end{equation}
The equality of the two periods lets us write the result as a single sum even though the string can change its mass level.

\paragraph{Checking the subtraction:}
We can verify~\eqref{eq:five-sub-two} and~\eqref{eq:five-sub-three} for arbitrary polarizations by writing the two Yang--Mills amplitudes in terms of~\eqref{eq:five-current} and the quartic vertex.
We set $P_{ij}=p_i+p_j$ and form $J_{34}$ by relabeling $J_{12}$.
Summing the five trees built entirely from cubic vertices and the five with a quartic vertex gives
\begin{align}
 Y=\sum_{\rm cyc}\Big[&
 (J_{12}\cdot J_{34})(P_{34}-P_{12})\cdot\epsilon_5
 +2(P_{12}\cdot J_{34})(J_{12}\cdot\epsilon_5)
 -2(P_{34}\cdot J_{12})(J_{34}\cdot\epsilon_5)\nonumber\\
 &+2(J_{12}\cdot\epsilon_4)(\epsilon_3\cdot\epsilon_5)
 -(J_{12}\cdot\epsilon_3)(\epsilon_4\cdot\epsilon_5)
 -(J_{12}\cdot\epsilon_5)(\epsilon_3\cdot\epsilon_4)\Big]\,.
 \label{eq:five-ym}
\end{align}
Exchanging labels 2 and 3 gives $Y'$.
The second entry of each $\mathbf d_w$ contains $K_{13}K_{24}$, so multiplying by $\prod_{i=1}^5 K_{i,i+1}$ clears all remaining denominators, with indices cyclic modulo five.
We expand the traces using~\eqref{eq:t8} and eliminate nonadjacent momentum products by $K_{i,i+2}=K_{i+3,i+4}-K_{i,i+1}-K_{i+1,i+2}$.
Momentum conservation and transversality leave three independent $\epsilon_i\cdot p_j$ for each $i$.
We find agreement coefficient by coefficient in the five adjacent invariants, the fifteen remaining $\epsilon_i\cdot p_j$, and the ten $\epsilon_i\cdot\epsilon_j$ with $i<j$.

For a numerical example, we take one gluon and four scalars of the same flavor.
The momenta and the gluon polarization in a four-dimensional subspace are
\begin{align}
 p_1&=(1,1,0,0)\,,& \epsilon_1&=(0,0,1,0)\,,\nonumber\\
 p_2&=(-9/4,-1,-1,-7/4)\,,&p_3&=(1,0,0,1)\,,\nonumber\\
 p_4&=(-3/4,0,0,3/4)\,,&p_5&=(1,0,1,0)\,.
 \label{eq:fiveevent}
\end{align}
The other four polarizations $\epsilon_2,\ldots,\epsilon_5$ coincide with a unit vector orthogonal to this subspace.
Here, $(Y,Y')=(-18/5,1)$ and $(K_{12},K_{23},K_{34},K_{45},K_{24},K_{13})=(5/2,1,3,3/2,-6,-2)$.
At weight two, $\mathbf d_2=(8,12)^{\mathsf T}$.
At weight three, we can follow the two sums all the way to the disk entry in the table below.
Using~\eqref{eq:level-I} and~\eqref{eq:level-J} in~\eqref{eq:strip-rows} gives
\begin{align}
 \left[\binom{F_{(2,3)}}{F_{(3,2)}}\right]_3
 &=\binom{-49/2}{-48}\Sigma_3+\binom{-14}{-24}\Sigma_{2,1}
 =\binom{-77/2}{-72}\zeta(3)\,,\nonumber\\
 [\cA_5^{\disk}]_3
 &=\frac{201}{5}\Sigma_3+\frac{132}{5}\Sigma_{2,1}
 =\frac{333}{5}\zeta(3)\,.
 \label{eq:five-level-example}
\end{align}
For the pair $12$, the exchange and direct emission in $R_{12}$ give $36/5$ and $6$, respectively.
At weight three, we multiply both by $K_{35}=-2$ and add $\mathcal D_{12}=-21$.
Summing over all five pairs gives the following contributions, with $\zeta(w)$ removed from each row,
\begin{equation}
 \begin{array}{@{}c@{\quad}r@{\quad}r@{\quad}r@{\quad}r@{\quad}c@{}}
 \toprule
 &&\multicolumn{3}{c}{\text{Contributions from }U_4}&\\
 \cmidrule(lr){3-5}
 w & \text{Disk} & \text{Exchange} & \text{Nonlinear }F & \text{Connection in }D & \text{Contact}\\
 \midrule
 2 & -84/5 & -144/5 & 12 & 0 & 0\\
 3 & 333/5 & 918/5 & -48 & -42 & -27\\
 \bottomrule
 \end{array}\,.
 \label{eq:five-breakdown}
\end{equation}
Subtracting the exchange alone at weight two would leave $12$, precisely the direct emission from $F^4$.
At weight three, the exchange and the nonlinear curvature together give $678/5$.
The connection reduces this to $468/5$, leaving $333/5-468/5=-27$ for the contact.
We obtain the same number directly from the two cyclic sums in~\eqref{eq:five-sub-three}, which give $-51/2$ and $3/2$ before taking their difference.

\begin{samepage}
\paragraph{Dependence on the quartic completion:}
By~\eqref{eq:ddf}, commuting two covariant derivatives produces a field strength.
We can therefore move terms between $D^2F^4$ and $F^5$ by changing the quartic completion.
In Sections~\ref{sec:example} and~\ref{sec:vertices}, we use the compact operator $4L_3$ in~\eqref{eq:lthree}, with $\zeta(3)$ stripped off.
Its four-point vertex also reduces to $(s+t)K$ on shell.
Its five-gluon vertex includes the contribution of~\eqref{eq:five-density} and compensates for the change in the regular part of the exchange.
For the data in~\eqref{eq:fiveevent}, its exchange, nonlinear curvature, and connection terms give $218/5+75/2-29/2=333/5$.
Repeating the polynomial comparison using~\eqref{eq:five-ym} shows that a single insertion of $4L_3$ reproduces $[\cA_5^{\disk}]_3/\zeta(3)$ for general kinematics.

\end{samepage}

\subsection{Exchange at six points}

At six points, a gluon can propagate between two copies of $U_4$.
For a consecutive set $I$ of three legs, we write $P_I=\sum_{i\in I}p_i$.
We contract the quartic vertex with the three external waves and leave the index of the fourth gluon, of momentum $-P_I$, open.
The resulting current $J_I$ is transverse even for $P_I^2\ne0$, since the virtual gluon enters the four-point vertex through its linearized field strength.
For the ordering $(1,2,3,4,5,6)$, the three inequivalent partitions give
\begin{equation}
 E_{44}(U_4,U_4)=\sum_{I=123,234,345}\frac{J_I\cdot J_{\bar I}}{P_I^2}\,.
 \label{eq:exchange}
\end{equation}
Here, $\bar I$ denotes the complementary ordered set, and $J_{\bar I}$ carries the opposite internal momentum.
We use the symmetric bilinear extension of $E_{44}$ when its arguments differ.

The color sum uses the full $U(N)$ completeness relation $\sum_a\Tr_c(XT^a)\Tr_c(T^aY)=\Tr_c(XY)$ for $\Tr_c(T^aT^b)=\delta^{ab}$.
In particular, a quartic vertex can couple the central $U(1)$ to three traceless generators through their symmetrized trace.
At weight four this coupling contributes to the exchange for generic colors when $N\geq3$, while the symmetric cubic trace vanishes for $SU(2)$.
At weight five, the commutators in the quartic vertex of~\eqref{eq:lthree} kill a central leg, so the mixed exchange has no such contribution.
Restricting the internal sum to $SU(N)$ would introduce a second term $-\Tr_c(X)\Tr_c(Y)/N$.

\begin{figure}[!htbp]
\centering
\begin{tikzpicture}[x=1cm,y=1cm,thick,
  external/.style={draw=black!85,line width=.75pt},
  diskvertex/.style={circle,draw=MidnightBlue,fill=MidnightBlue!6,minimum size=8.5mm,inner sep=0pt,font=\small},
  reduced/.style={circle,draw=BrickRed,fill=BrickRed!5,minimum size=8.5mm,inner sep=0pt,font=\small},
  every node/.style={font=\small}]
 \foreach \offset in {0,6.65}{
   \begin{scope}[shift={(\offset,0)}]
    \foreach \h/\l/\r in {0.95/1/6,0/2/5,-0.95/3/4}{
      \draw[external] (-2.08,\h) node[left] {$\l$} -- (-.83,0);
      \draw[external] (2.08,\h) node[right] {$\r$} -- (.83,0);
    }
    \node[diskvertex] at (.83,0) {$J_{\bar I}$};
   \end{scope}
 }
 \draw[external] (-.4,0)--(.4,0) node[midway,above=2pt] {$\frac{1}{P_I^2}$};
 \node[diskvertex] at (-.83,0) {$J_I$};
 \node at (0,-1.44) {$\displaystyle\frac{J_I\cdot J_{\bar I}}{P_I^2}$};
 \node[font=\large] at (3.325,0) {$\longrightarrow$};
 \begin{scope}[shift={(6.65,0)}]
  \draw[external] (-.4,0)--(.4,0) node[midway,above=2pt] {$\frac{1}{P_I^2}$};
  \node[reduced] at (-.83,0) {$J'_I$};
  \node at (0,-1.44) {$\displaystyle\frac{J_I\cdot J_{\bar I}}{P_I^2}
     +\textcolor{BrickRed}{R_I\cdot J_{\bar I}}$};
 \end{scope}
\end{tikzpicture}
\caption{\textsf{The $123|456$ channel of the two-quartic exchange.
The shift $J'_I=J_I+P_I^2R_I$ preserves the pole residue and generates the local term shown in red.}}
\label{fig:exchange}
\end{figure}
Figure~\ref{fig:exchange} shows how the off-shell choice of $U_4$ enters the six-field contact.
The factor $P_I^2$ in the shift of the left current cancels the propagator.
To preserve the disk amplitude, we must subtract $R_I\cdot J_{\bar I}$ from the contact, together with any changes in the other diagrams.

\subsection{Matching at arbitrary multiplicity}

We call each occurrence of $F$ in an interaction a curvature slot.
Let $U_r$ denote the sum of interactions with $r$ slots before expansion in the gauge potential.
We fix the order of the derivatives when we assign the slots, since commuting two derivatives changes $r$ by~\eqref{eq:ddf}.
We write $L=g^2\cL$, $L_{\YM}=-\Tr_c(F_{MN}F^{MN})/4$, and $U_r=\sum_w(\alpha')^w U_{r,w}$.
After extracting the coupling, $A$ and $D$ have mass dimension one and $F$ has dimension two.
Consequently, the terms in $(\alpha')^w U_{r,w}$ take the schematic form
\begin{equation}
 (\alpha')^w D^{2(w+2-r)}F^r\,.
 \label{eq:grading}
\end{equation}
The momentum degree of an $n$-gluon tree at this weight, including its propagators, is $4-n+2w$.

We keep the kinetic term and three-gluon coupling of Yang--Mills theory.
Let $\cA_n[L]$ be the ordered tree amplitude of $L$ in the stripped convention of Section~\ref{sec:amplitudes}.
We seek an action of the form
\begin{equation}
 L=L_{\YM}+\sum_{w\geq 2}(\alpha')^w
                  \sum_{r=4}^{w+2} U_{r,w}\,,\qquad
 \cA_n[L]=\cA_n^{\disk}\,,\qquad n\geq 3\,.
 \label{eq:matching}
\end{equation}
To find $U_n$, we use the lower interactions in exactly the same way as in~\eqref{eq:fivecontact}.
Separating the Yang--Mills contribution on both sides, we write
\begin{align}
 a_n&=\cA_n^{\disk}-Y_n\,,\nonumber\\
 B_n(U)&=\cA_n\left[L_{\YM}+\sum_{4\leq j<n}U_j\right]-Y_n\,,\nonumber\\
 C_n&=a_n-B_n(U)\,.
 \label{eq:lower}
\end{align}
Thus, $C_n$ is the difference of two full amplitudes.
To see why only one new vertex can contribute, let $m_n U_n$ denote the leading on-shell $n$-gluon vertex of $U_n$.
For a connected tree with internal valences $d_v\geq 3$ and $n$ external legs,
\begin{equation}
 n-2=\sum_v(d_v-2)\,.
 \label{eq:valence}
\end{equation}
This follows by counting the two ends of each of the $|V|-1$ internal edges.
An $n$-slot vertex can therefore enter at $n$ points only once, with all its field strengths linearized and every covariant derivative replaced by an ordinary derivative.
An interaction with more than $n$ field strengths cannot contribute.
It follows that
\begin{equation}
 \cA_n[L]=Y_n+B_n(U)+m_n U_n\,.
 \label{eq:triangular}
\end{equation}
At fixed $n$, the map $B_n$ is polynomial in the lower interactions.
Its coefficients are multilinear operations on their symbols.
With $B_{nj}$ denoting one insertion of $U_j$, the first few cases are
\begin{equation}
 B_4=0\,,\qquad B_5=B_{54}U_4\,,\qquad
 B_6=B_{64}U_4+B_{65}U_5+E_{44}(U_4,U_4)\,.
 \label{eq:firsttrees}
\end{equation}
The last term is precisely~\eqref{eq:exchange}.
At seven points, a pair of quartics can be accompanied by a Yang--Mills cubic interaction, and one quartic and one quintic can already occur together.

To convert $C_n$ into an interaction, we seek a linear map $P_n$ such that, for every local contact $C$ with the symmetries of a gluon amplitude,
\begin{equation}
 m_nP_n C=C\,.
 \label{eq:sectionproperty}
\end{equation}
We will construct $P_n$ in Section~\ref{sec:section}.
It is useful to define it on all numerators after clearing the propagators, so that we can apply it to $a_n$ and $B_n$ separately.
Only their difference has to be a local contact.

The matching condition is now $U_n=P_n C_n$.
In terms of $H_n=P_n a_n$ and $N_n(U)=P_n B_n(U)$, it reads
\begin{equation}
 U+N(U)=H\,.
 \label{eq:constraint}
\end{equation}
Since $N_n$ depends only on $U_j$ with $j<n$, this fixes the action successively for any given choice of $P_n$.
Changing $P_n$ can change both the contact vertices and the exchanges in Figure~\ref{fig:exchange}.

\subsection{Summing the subtractions}

We can eliminate the lower interactions from the right hand side by repeated substitution.
For example, writing $N_{nj}=P_n B_{nj}$ and $N_{6;44}=P_6 E_{44}$ gives
\begin{align}
 U_4&=H_4\,,\qquad U_5=H_5-N_{54}H_4\,,\nonumber\\
 U_6&=H_6-N_{64}H_4-N_{65}H_5+N_{65}N_{54}H_4-N_{6;44}(H_4,H_4)\,.
 \label{eq:sixtrees}
\end{align}
The positive term restores the quartic contribution that was included in the subtraction through $H_5$.
The last term removes the diagram with two corrected quartic vertices.

Each insertion of a subtraction brings in one minus sign.
To keep track of the combinatorial factors when several corrected vertices occur in the same diagram, we expand $N_n$ in its arguments.
For positive $k$, we define the multilinear forms
\begin{equation}
 N_{n;k}(V_1,\ldots,V_k)=
 \left.\frac{1}{k!}\frac{\partial^k}{\partial t_1\cdots\partial t_k}
 N_n\left(\sum_{a=1}^k t_a V_a\right)\right|_{t=0}\,.
 \label{eq:taylorN}
\end{equation}
A label $j$ on a test interaction $V_a$ indicates that it occupies the position of $U_j$ in the lower action.
These operations use only Yang--Mills Feynman rules, the indicated test interactions, and the maps $P_n$.

Let $\mathcal T_n$ consist of plane rooted trees with root label $n$ and all labels at least four.
If a vertex of label $j$ has $k$ ordered children with labels $j_a$, we impose
\begin{equation}
 j_a<j\,,\qquad \sum_{a=1}^k(j_a-2)\leq j-2\,.
 \label{eq:treecond}
\end{equation}
We assign $H_j$ to a leaf and $N_{j;k}$ to an internal vertex of label $j$.
We write $W(T)$ for the contraction of the resulting multilinear maps along the edges, and $i(T)$ for the number of internal vertices.
Then
\begin{equation}
 \boxed{\displaystyle U_n=\sum_{T\in\mathcal T_n}(-1)^{i(T)}W(T)\,.}
 \label{eq:trees}
\end{equation}
The depth is at most $n-4$ edges, and the number of children of a vertex labeled $j$ is bounded by $\lfloor(j-2)/2\rfloor$.
Thus, the sum is finite at every $n$, even with the complete derivative series at the leaves.
The internal vertices describe substitutions of interactions into the lower action.
Each already contains a sum over Feynman trees.
Splitting the sum according to the children of the root recovers $U_n=H_n-N_n(U)$.
Plane order gives precisely the multiplicities of the Taylor expansion with the $1/k!$ in~\eqref{eq:taylorN}.

\section{Local gauge invariant interactions at arbitrary multiplicity}\label{sec:section}

The tree sum~\eqref{eq:trees} gives a prescription for subtracting amplitudes.
For it to define a local non-Abelian DBI action, the remainder must be a polynomial that we can write in terms of field strengths and covariant derivatives.
We establish these two facts at arbitrary multiplicity and then extract the six coefficients of the five-field interaction.

\subsection{Cancellation of the massless poles}

Let us suppose we have matched all amplitudes with fewer than $n$ external gluons.
We start at $n=4$, since the three-gluon amplitude on the disk is the Yang--Mills amplitude.
Let $L_{<n}=L_{\YM}+\sum_{4\leq j<n} U_j$.
At order $(\alpha')^w$, the quantity we need to understand is
\begin{equation}
 [C_n]_w=\big[\cA_n^{\disk}-\cA_n[L_{<n}]\big]_w\,.
 \label{eq:physical-subtraction}
\end{equation}
Let us consider a channel $d_I=P_I^2$ in the chosen color ordering.
In either theory, the residue is a sum over the physical polarizations $\lambda$ of the intermediate gluon,
\begin{equation}
 \underset{d_I=0}{\operatorname{Res}}\,[\cA_n]_w
 =\sum_{\lambda}\sum_{a+b=w}
 [\cA_L(I,-P_I^\lambda)]_a
 [\cA_R(P_I^\lambda,\bar I)]_b\,.
 \label{eq:factorize}
\end{equation}
We use the propagator convention of~\eqref{eq:exchange}.
Both amplitudes on the right have fewer than $n$ legs, even counting the intermediate state.
They therefore agree in the two theories for every allowed distribution of the powers of $\alpha'$.
At six points, for example, the exchange in Figure~\ref{fig:exchange} supplies the term with $(a,b)=(2,3)$ by sewing the $\zeta(2)$ and $\zeta(3)$ corrections in~\eqref{eq:h}.
Channels absent from the ordering cancel in the sum over the Yang--Mills basis in~\eqref{eq:disk}.

To see how the residues match, we consider the $12$ channel of the five-gluon amplitude.
At $K_{12}=0$, only $Y$ in~\eqref{eq:five-disk-coeff} has a pole, and the four-gluon amplitude on the other side of the propagator has $s=-K_{45}$ and $t=-K_{34}$.
We set $j_{12}=K_{12}J_{12}$ and $k_{12}=K(P\wedge j_{12},f_3,f_4,f_5)$, with $P=p_1+p_2$.
Since $K=-stY_4$, factorization gives
\begin{equation}
 \underset{K_{12}=0}{\operatorname{Res}}\,Y=-\frac{k_{12}}{K_{45}K_{34}}\,,
 \qquad
 \left.\big((\mathbf d_2)_1,(\mathbf d_3)_1\big)\right|_{K_{12}=0}
 =-K_{45}K_{34}\,(1,K_{35})\,.
 \label{eq:five-residues}
\end{equation}
The second equality follows from~\eqref{eq:five-disk-orders} using $K_{123}=K_{45}$ and $K_{35}=-K_{34}-K_{45}$ on the pole.
The two disk residues, with their zeta values removed, are therefore $k_{12}$ and $K_{35}k_{12}$.
These are precisely the residues of $R_{12}$ and $K_{35}R_{12}+\mathcal D_{12}$ in Section~\ref{sec:five-subtraction}.
Cyclic relabeling accounts for the other four channels.

The residues of~\eqref{eq:physical-subtraction} vanish at generic points of every channel.
We need a local polynomial even at special kinematics where several propagators go on shell together.
At a given weight, the disk form factors are polynomials, and a tree in Feynman gauge carries at most one factor $1/d_I$ for each channel.
Indeed, two distinct internal edges separate different subsets of legs because there are no two-point insertions.
We multiply~\eqref{eq:physical-subtraction} by the product $\Delta_n$ of the distinct $d_I$, identifying $I$ and $\bar I$.
The resulting polynomial vanishes wherever a single $d_I$ goes to zero with the others held away from zero.

To cancel each $d_I$, we have to account for the kinematic constraints.
In ten dimensions, the complex mass shell and each of its single cuts are irreducible, and the equations defining them generate prime ideals.
Appendix~\ref{app:shells} derives these facts directly in momentum and polarization components, including the loci at which a momentum vanishes.
On the mass shell, each $d_I$ therefore divides the numerator.
Since distinct channels give distinct prime factors, we can cancel them in succession.
The resulting polynomial extends~\eqref{eq:physical-subtraction} to all intersections of the channels.

\subsection{A field strength for each external gluon}

The two amplitudes in~\eqref{eq:physical-subtraction} obey the Ward identities separately.
Consequently, the contact vanishes if we replace any $\epsilon_i$ by $p_i$.
A familiar way to make this invariance manifest is to use a reference vector $r$ and write
\begin{equation}
 \epsilon_i^\nu=\frac{r_\mu f_i^{\mu\nu}}{r\cdot p_i}
               +p_i^\nu\,\frac{r\cdot\epsilon_i}{r\cdot p_i}\,,\qquad
 f_i^{\mu\nu}=p_i^\mu\epsilon_i^\nu-p_i^\nu\epsilon_i^\mu\,.
 \label{eq:ward-curvature}
\end{equation}
The Ward identity removes the second term.
The remaining factor $1/(r\cdot p_i)$ would introduce an inverse derivative in the action.

To obtain a polynomial expression, let us first consider a single leg whose momentum $p$ we can vary independently.
We write the contact as $\epsilon^\mu u_\mu(p)$, suppressing the other data.
The Ward identity on the null cone says that $p\cdot u=p^2 t$ for some polynomial $t$.
Replacing $u_\mu$ by $u'_\mu=u_\mu-p_\mu t$ leaves the physical amplitude unchanged and makes $p\cdot u'=0$ identically.
For a homogeneous piece of degree $b$ in $p$, differentiation of this last identity gives
\begin{equation}
 \epsilon^\nu u'_\nu
 =\frac{f^{\mu\nu}}{2(b+1)}
 \left(\frac{\partial u'_\nu}{\partial p^\mu}
      -\frac{\partial u'_\mu}{\partial p^\nu}\right)\,.
 \label{eq:one-leg-lift}
\end{equation}
To obtain~\eqref{eq:one-leg-lift}, we use $p^\mu\partial_\mu u'_\nu=b u'_\nu$ and $p^\mu\partial_\nu u'_\mu=-u'_\nu$, with $\partial_\mu$ here denoting differentiation with respect to $p^\mu$.
The only division is by a number.

In a scattering amplitude, the Ward identities hold at $\sum_i p_i=0$.
A derivative with respect to a single momentum can therefore act on a relation used in a different Ward identity.
In position space, the same issue arises because an integration by parts can move a derivative from one field to another.
Appendix~\ref{app:ward} shows how to add terms proportional to the total momentum until all the Ward identities hold for independent null momenta.
In brief, we take a representative of the contact before imposing momentum conservation.
Its gauge variation is proportional to the total momentum.
One can repeat the variation on the coefficient of this momentum, antisymmetrizing the successive variations.
For $n\geq4$, the only possible obstructions to undoing the variations are totally antisymmetric tensors of positive rank.
None can give a parity-even Lorentz scalar.
The argument uses all ten components of the vectors and so continues to hold when the external momenta satisfy Gram identities.

Related questions arise in the classification of higher spin vertices.
Joung and Taronna describe the dependence on curls for one massless field and then intersect the solution spaces for several fields~\cite{Joung:2019wbl}.
Fredenhagen, Kr\"uger, and Mkrtchyan allow division by Mandelstam invariants in expressing independent vertices in terms of linearized curvatures~\cite{Fredenhagen:2019lsz}.
For the derivative count below, we need a simultaneous polynomial representative for spin one, including the relations among scalar products in ten dimensions.

We can now use~\eqref{eq:one-leg-lift} on each leg.
At weight $w$, there are $4-n+2w$ powers of the momenta available to the contact.
Each field strength uses one of these, so the number of additional derivatives is
\begin{equation}
 n_D=(4-n+2w)-n=2(w+2-n)\,.
 \label{eq:extra-derivatives}
\end{equation}
Thus, the contact vanishes for $n>w+2$.
This explains why a finite number of disk amplitudes suffices at any given order in the low energy expansion.

At five points, we find from~\eqref{eq:extra-derivatives} that $n_D=-2$ at weight two and $n_D=0$ at weight three.
Once we know that the poles cancel, the Ward identities thus predict the vanishing of~\eqref{eq:five-sub-two} and restrict~\eqref{eq:five-sub-three} to contractions of five field strengths.
For example, we consider the two ways of contracting the first two polarizations with one another or with the opposite momenta.
Replacing $\epsilon_1$ by $p_1$ fixes the relative sign in
\begin{equation}
 (\epsilon_1\cdot p_2)(\epsilon_2\cdot p_1)
 -(p_1\cdot p_2)(\epsilon_1\cdot\epsilon_2)=\tfrac12\tr(f_1f_2)\,.
 \label{eq:five-two-trace}
\end{equation}
The same combination also satisfies the Ward identity on leg 2.
We will encounter it multiplied by $\tr(f_3f_4f_5)$ below.

\subsection{Choosing the local operator}

The contractions of the $f_i$ form closed Lorentz traces or open chains with a momentum at either end.
For example, at four points, the traces in~\eqref{eq:t8} suffice, and all the additional momentum dependence sits in $h$.
In general, we write
\begin{equation}
 [C_n]_w=\sum_\gamma x_\gamma(q)T_\gamma\,,\qquad
 q_j=p_{h_j}\cdot p_{l_j}\,.
 \label{eq:contact-tensors}
\end{equation}
Each $T_\gamma$ is a product of traces and chains of the form $p_i\cdot f_{a_1}\cdots f_{a_k}\cdot p_j$, with every field strength used once across the product.
We eliminate $p_n$ by momentum conservation and omit the pair $(n-2,n-1)$ among the $h_j<l_j<n$ by $p_n^2=0$.
We use the remaining $s=n(n-3)/2$ products as polynomial variables.

At fixed $w$, we expand both sides of~\eqref{eq:contact-tensors} in polarization products and solve linear equations for the coefficients of the allowed monomials in $q$.
The equations incorporate the relations among scalar products in ten dimensions.
For example, any determinant of pairings of two lists of eleven vectors vanishes.
Appendix~\ref{app:division} gives the system explicitly and shows how to solve it at all derivative orders with a common prescription.

To construct the interaction, we replace each linearized field strength by a full non-Abelian field strength and each remaining momentum by a covariant derivative.
We fix the order of $q_1,\ldots,q_s$ and then the order of the momenta at the ends of the open chains.
On a monomial, our prescription is
\begin{equation}
 q_1^{a_1}\cdots q_s^{a_s} T_\gamma
 \ \longmapsto\
 \mathcal D_1^{a_1}\cdots\mathcal D_s^{a_s}T_\gamma(-\ii D,-\ii F)\,,
 \qquad
 \mathcal D_j=(-\ii D_{h_j})\cdot(-\ii D_{l_j})\,.
 \label{eq:order}
\end{equation}
Subscripts on $D$ outside Lorentz expressions denote the slots on which the derivatives act.
The operator at the right acts first.
Only after differentiation do we multiply the slots in their fixed color order.
When we sew two such vertices we retain the virtuality and the full Lorentz index of each internal leg.
The $-\ii$ in a curvature slot ensures that linearizing on $A=\epsilon\,e^{\ii p\cdot x}$ gives $f=p\wedge\epsilon$.

After applying the ordering $\mathcal O$ in~\eqref{eq:order}, we average the decorated slots over cyclic relabelings and their reversals.
In this average, denoted by $\mathcal S_n$, each reversal carries a factor of $(-1)^n$.
The derivative order follows the relabeling of the slots.
We define
\begin{equation}
 P_n C=\frac1n\operatorname{Re}\Tr_c
 \left[\mathcal S_n\,\mathcal O\!\left(\sum_\gamma x_\gamma T_\gamma\right)\right]\,.
 \label{eq:cov}
\end{equation}
The real part selects the Hermitian action for real fields and real coefficients, and we use its linear extension for complex momenta.
The number of additional derivatives is even.
Hermitian conjugation therefore contributes the sign $(-1)^n$ from the Fourier phases and reverses the color word.
The disk and the lower actions have this reflection parity, equivalently the symmetry under $A\mapsto-A^{\mathsf T}$.
The $n$ possible cyclic placements cancel the prefactor $1/n$.
This gives the normalization in~\eqref{eq:sectionproperty}.
At higher valence, each differentiated curvature still transforms by conjugation, so the traced expression is gauge invariant.

For later use, we expand a field in ordered words $w$ of external waves and put $P_w=\sum_{i\in w}p_i$.
If $A_w$ is its gauge potential coefficient and $R_w$ an adjoint tensor coefficient, then
\begin{align}
 (-\ii F)_w&=P_w\wedge A_w+\sum_{w=uv} A_u\wedge A_v\,,\nonumber\\
 ((-\ii D_\mu)R)_w
 &=P_{w,\mu}R_w+\sum_{w=uv}
       \big(A_{u,\mu}R_v-R_u A_{v,\mu}\big)\,.
 \label{eq:slots}
\end{align}
The sums use all nonempty consecutive splits.
Elementary vertices have $A_w$ supported on individual letters.
For an insertion into Yang--Mills trees, one can use the corresponding ordered classical currents~\cite{Berends:1987me}.
For related recursions with higher derivative interactions, see~\cite{Garozzo:2018uzj}.
In either formulation, the second line includes the gluons emitted by the covariant derivatives.

\subsection{Six couplings at five points}\label{sec:five-project}

For the example in Section~\ref{sec:five-subtraction}, $P_5$ vanishes at weight two.
At weight three, it suffices to extract the coefficients of six Lorentz contractions.

We write $t_{i_1\cdots i_k}=\tr(f_{i_1}\cdots f_{i_k})$.
Contracting five antisymmetric tensors with the metric gives either a single trace of length five or a product of traces of lengths two and three.
Cyclicity of each Lorentz trace and $t_{i_k\cdots i_1}=(-1)^k t_{i_1\cdots i_k}$ leave twelve single traces and ten products.
Under cyclic relabeling of the external legs they fall into four and two orbits, respectively.
We take the six sums
\begin{equation}
 \boldsymbol{\tau}=\sum_{\rm cyc}
 \big(t_{12345},t_{12354},t_{12453},t_{13524},t_{12}t_{345},t_{13}t_{245}\big)^{\mathsf T}\,.
 \label{eq:five-traces}
\end{equation}
Each sum has five terms, including repetitions, and changes sign under reversal of the color ordering.
For each contraction, we keep the color matrices in the order $12345$.
The completion~\eqref{eq:cov} reduces to
\begin{equation}
 \mathcal O_a=\frac15\operatorname{Re}\Tr_c\,\tau_a(-\ii F_1,\ldots,-\ii F_5)\,,\qquad
 m_5\mathcal O_a=\tau_a\,.
 \label{eq:five-trace-ops}
\end{equation}

To isolate one coefficient at a time, we fix the momentum products in common units,
\begin{equation}
 K_{i,i+1}=1\,,\qquad K_{i,i+2}=-1\,,\qquad i=1,\ldots,5
\,.
 \label{eq:five-probe-k}
\end{equation}
Here, the indices are cyclic.
The momentum Gram matrix has rank four and annihilates $(1,1,1,1,1)^{\mathsf T}$.
On the complex mass shell, the products $\epsilon_i\cdot p_j$ fix the components in the momentum span.
The six transverse directions suffice to realize the remaining products of the five polarizations.

\begin{table}[htbp]
\centering
\begin{tabular}{@{}c@{\quad}ccccc@{\quad}r@{\qquad}rrr@{}}
\toprule
 $a$ & $\epsilon_1$ & $\epsilon_2$ & $\epsilon_3$ & $\epsilon_4$ & $\epsilon_5$ & $\nu_a$ & $\Lambda_{a1}$ & $\Lambda_{a2}$ & $\beta_a$\\
\midrule
 $1$ & $25$ & $13$ & $24$ & $35$ & $14$ & $-10$ & $0$ & $0$ & $-4$\\
 $2$ & $*$ & $*$ & $45$ & $51$ & $24$ & $1$ & $8$ & $0$ & $4$\\
 $3$ & $*$ & $31$ & $*$ & $12$ & $23$ & $1$ & $0$ & $-8$ & $28$\\
 $4$ & $34$ & $45$ & $15$ & $12$ & $23$ & $-10$ & $0$ & $0$ & $4$\\
 $5$ & $*$ & $*$ & $41$ & $53$ & $24$ & $-2$ & $-8$ & $4$ & $-14$\\
 $6$ & $*$ & $45$ & $*$ & $23$ & $12$ & $2$ & $-4$ & $0$ & $-2$\\
\bottomrule
\end{tabular}
\caption{\textsf{Six choices of polarizations at~\eqref{eq:five-probe-k}.
An entry $jk$ in column $\epsilon_i$ means $\epsilon_i\cdot p_j=1$ and $\epsilon_i\cdot p_k=-1$.
A pair of stars gives $\epsilon_i\cdot\epsilon_j=1$ for the two indicated legs.
All unlisted products involving polarizations vanish.
The last three columns give the two Yang--Mills amplitudes and the complete quartic insertion, each divided by $\nu_a$.}}
\label{tab:five-project}
\end{table}

We write $A|_a$ for evaluation on row $a$ of Table~\ref{tab:five-project}.
Substituting in~\eqref{eq:five-traces} gives $\tau_j|_a=\nu_a\delta_{aj}$.
The six nonzero diagonal entries establish independence and give the projection at weight three,
\begin{equation}
 \lambda_a(A)=\frac{A|_a}{\nu_a}\,,\qquad
 P_5 A=\sum_{a=1}^6\lambda_a(A)\mathcal O_a
\,.
 \label{eq:five-project}
\end{equation}
For a contact $A=\sum_a c_a\tau_a$, we recover every $c_a$.
We can also apply the same formula to the disk and the lower trees separately.
Indeed, evaluating their cleared numerators only requires division by the nonzero numbers $\Delta_5|_a$ and $\nu_a$.
The values obtained for an individual word can depend on this extension.
For the full contact, any six evaluations with an invertible matrix of trace values give the same coefficients after inversion.

For the quartic completion $QK$ in~\eqref{eq:five-Q}, we write
\begin{equation}
 \Lambda_{a1}=\lambda_a(Y)\,,\qquad \Lambda_{a2}=\lambda_a(Y')\,,\qquad
 \beta_a=\lambda_a\!\left(\sum_{\rm cyc}(K_{35}R_{12}+\mathcal D_{12})\right)\,.
 \label{eq:five-readout}
\end{equation}
The disk functions depend only on the momentum products and are common to all six rows.
Thus, $\Lambda$ projects the disk contribution onto the six couplings, and $\boldsymbol{\beta}$ gives the part induced by a unit quartic coupling.

Let us follow the fifth row through the subtraction.
Only $t_{34}t_{512}$ and $t_{45}t_{123}$ contribute to $\tau_5$.
We find $t_{34}=t_{45}=-2$ by~\eqref{eq:five-two-trace} and $t_{512}=t_{123}=1/2$, giving $\nu_5=-2$.
We find $Y=16$ and $Y'=-8$ from~\eqref{eq:five-ym}.
The exchange and the direct emission in~\eqref{eq:five-pair-field} contribute $24$ and $0$ to the cyclic sum in~\eqref{eq:five-readout}, and the connection in~\eqref{eq:five-connection} contributes $4$.
Dividing by $\nu_5=-2$ gives
\begin{equation}
 (\Lambda_{51},\Lambda_{52})=\frac{(16,-8)}{-2}=(-8,4)\,,\qquad
 \beta_5=\frac{24+0+4}{-2}=-14\,.
 \label{eq:five-fifth}
\end{equation}
At the momenta~\eqref{eq:five-probe-k}, the disk coefficients~\eqref{eq:five-disk-orders} are $\mathbf d_3=(0,-5)^{\mathsf T}$.
Hence, $c_5=(-8)(0)+4(-5)-(-14)=-6$.
Together the six rows give
\begin{equation}
 \mathbf c=\Lambda\binom{0}{-5}-\boldsymbol{\beta}
 =(4,-4,12,-4,-6,2)^{\mathsf T}\,,\qquad
 U_{5,3}=\zeta(3)\sum_{a=1}^6 c_a\mathcal O_a\,.
 \label{eq:five-couplings}
\end{equation}
Expanding the Lorentz commutators in~\eqref{eq:five-sub-three} gives the same $\mathcal Q_5=\mathbf c^{\mathsf T}\boldsymbol{\tau}$ for arbitrary momenta and polarizations.

\subsection{Closing the matching calculation}

At $n$ points, the only contribution of the new interaction is its leading vertex.
Taking $U_{n,w}=P_n[C_n]_w$ gives
\begin{equation}
 [\cA_n[L_{<n}]]_w+m_nU_{n,w}
 =[\cA_n[L_{<n}]]_w+[C_n]_w=[\cA_n^{\disk}]_w\,.
 \label{eq:induction}
\end{equation}
The completed interaction is gauge invariant, has no effect at lower multiplicity, and supplies all its higher gluon emissions through~\eqref{eq:slots}.
The resulting action therefore satisfies precisely the conditions used on both sides of the next factorization channel in~\eqref{eq:factorize}.
Starting with the three-gluon coupling, this establishes~\eqref{eq:matching} for arbitrary multiplicity.

At order $\alpha'^5$, the seven momenta of a seven-gluon contact can supply the seven field strengths of $F^7$.
At eight points, the difference of the amplitudes has degree six and must vanish by~\eqref{eq:extra-derivatives}.
The nonlinear vertices and exchange diagrams of the lower interactions thus predict the amplitude at eight points and beyond.

\section{From disk integrals to the action}\label{sec:operators}

We have obtained the local interactions from the disk by a succession of subtractions.
We now show how a single associator performs all of them and gives the non-Abelian action~\eqref{eq:answer}.
The key step is to let each letter act on the couplings as well as on the disk integrals.
At five points, a change in the quartic coupling changes the amount we must subtract from the disk.
At higher multiplicity, the same letter can act on any of several vertices in a tree.

Let us consider the exchange in Figure~\ref{fig:exchange} at order $\alpha'^5$.
The words $01$ and $001$ at opposite ends of the propagator have periods $-\zeta(2)$ and $-\zeta(3)$ by~\eqref{eq:mzv}.
Choosing two of the five positions for $01$ leaves three for $001$.
The $\binom{5}{2}=10$ interleavings give three distinct words, so~\eqref{eq:shuffle} yields
\begin{equation}
 \zeta(2)\zeta(3)=Z(01)Z(001)
 =Z(01001)+3Z(00101)+6Z(00011)\,.
 \label{eq:mixedshuffle}
\end{equation}
We must now distribute the letters among the vertices with the signs and off-shell currents prescribed by the tree sum.

\subsection{How a change in the disk changes the action}

Let us vary the disk integrals at fixed momenta and polarizations.
The resulting change in the quartic interaction affects both the emission of a fifth gluon and the six-gluon exchange.
In the latter, either vertex can vary,
\begin{equation}
 \delta E_{44}=\sum_I\frac{\delta J_I\cdot J_{\bar I}+J_I\cdot\delta J_{\bar I}}{P_I^2}\,.
 \label{eq:vary-exchange}
\end{equation}
There is a subtlety in making this variation one letter at a time.
For a single word, the difference between the disk and the lower trees can still have a pole.
At five points, for example, the residues in~\eqref{eq:five-word-pole} cancel only when we sum the words with their periods.
We therefore let the disk entries vary freely and adjust the couplings to preserve the \emph{projected} matching condition~\eqref{eq:constraint}.
The resulting sum with the disk periods has the required factorization poles.

Let us replace the associator at stage $j$ of~\eqref{eq:stages} by a matrix of variables $G_j$.
We write $G$ for the collection of these matrices, keeping separate variables $G_{n,j}$ for stages with different external data and suppressing $n$ when it is fixed.
With $m=n-3$, the source for the matching equation becomes
\begin{align}
 T_j(G)&=\pi_jG_ji_j\,,\qquad H_n(G)=P_n a_n(G)\,,\nonumber\\
 a_n(G)&=\sum_{\sigma\in S_m}
 \big[T_m(G)\cdots T_1(G)(1)\big]_\sigma\,Y(1,\sigma,n-1,n)-Y_n\,.
 \label{eq:auxiliary}
\end{align}
At $G_j=I$, the amplitude is Yang--Mills and $a_n(I)=0$.
Each $H_n$ is polynomial in the matrix entries.
As in Section~\ref{sec:reconstruction}, $P_n$ acts on the numerator after clearing the channel denominators.

A useful coordinate measures how far the couplings $U$ are from satisfying~\eqref{eq:constraint},
\begin{equation}
 \mathcal R=U+N(U)-H(G)\,.
 \label{eq:residual-coordinate}
\end{equation}
Given $G$ and $\mathcal R$, we first solve $U_4=H_4(G)+\mathcal R_4$.
At each subsequent multiplicity, we know all the interactions in $N_n(U)$, so we simply subtract it from $H_n(G)+\mathcal R_n$.
At finite multiplicity and weight, this gives a polynomial change of coordinates in both directions between $(G,U)$ and $(G,\mathcal R)$.

Each letter $b=0,1$ acts on the disk by left multiplication, $L_b(G)_j=X_{b,j}G_j$.
We extend this variation to the action by holding $\mathcal R$ fixed.
In the original variables, the resulting two derivations $\VV_b$ are
\begin{equation}
 \boxed{\displaystyle
 \VV_b G=L_b(G)\,,\qquad
 \VV_b U=(1+\mathrm dN_U)^{-1}\mathrm dH_G[L_b(G)]\,.}
 \label{eq:derivations}
\end{equation}
Here, $\mathrm dN_U$ varies one interaction at a time in the lower trees, as in~\eqref{eq:vary-exchange}.
Each application lowers the multiplicity of the interaction whose variation we still need.
In component $n$, the inverse is the finite sum $\sum_{j=0}^{n-4}(-\mathrm dN_U)^j$.

Writing a dot for either variation, we find
\begin{align}
 \dot U_4&=\dot H_4\,,\qquad
 \dot U_5=\dot H_5-P_5B_{54}\dot U_4\,,\nonumber\\
 \dot U_6&=\dot H_6-P_6\big[B_{64}\dot U_4+B_{65}\dot U_5
       +E_{44}(\dot U_4,U_4)+E_{44}(U_4,\dot U_4)\big]\,.
 \label{eq:mark}
\end{align}
The last two terms are the two ways of marking a vertex in Figure~\ref{fig:exchange}.
The propagator and the regular part of the diagram are both still present when we apply $P_6$.

\subsection{From the product rule to two matrices}

The variations~\eqref{eq:derivations} are nonlinear in the couplings.
We can represent them by matrices if we keep the products that occur in the trees as additional entries of a column.
For example, when a row contains a product $uv$ of two quartic couplings, its variation is $(\VV_b u)v+u(\VV_b v)$.
The entries needed on the right are again products of coordinates.
The weight of a term tells us how many of these entries to keep.

For each stage, we write $G_{j,0}=I$ and introduce coordinates for the polynomial coefficients of its weight-$d$ part $G_{j,d}$ for $d>0$.
The action of a letter on these coordinates is
\begin{equation}
 \VV_b G_{j,d}=X_{b,j}G_{j,d-1}\,,\qquad d\geq1\,.
 \label{eq:variation-grade}
\end{equation}
The matrix $X_{b,j}$ supplies one momentum product, leaving a coordinate of weight $d-1$ on the right.
We use the same grading for the couplings in~\eqref{eq:derivations}.
Since weights add in a tree and $P_n$ preserves weight, each variation lowers the weight of a coordinate monomial by one.
We suppress powers of $\alpha'$ in the coordinates and restore them when we evaluate the associator.

Let $\mathbf m$ be the column of commutative monomials in the positive-weight coordinates, including the constant $1$.
The matrices in~\eqref{eq:answer} are defined by
\begin{equation}
 \VV_b m_i=\sum_k(\XX_b)_{ik}m_k\,,\qquad
 \mathbf e_\varnothing=\mathbf m(I,0)\,.
 \label{eq:matrix}
\end{equation}
Only the constant entry of $\mathbf e_\varnothing$ is nonzero.
The projection $\Pi_U$ selects the rows for the individual couplings and restores the corresponding local operators.

For bounded weight and multiplicity, there are finitely many tensor contractions, momentum monomials, and products of coordinates.
Moreover, a row never needs a higher weight or multiplicity than its own, by~\eqref{eq:treecond} and~\eqref{eq:variation-grade}.
Increasing either bound therefore leaves the old rows unchanged.
This defines the two matrices order by order.
In a rational basis for the polynomial coefficients with rational choices of $P_n$, their entries are rational numbers.
For the action through weight $W$, only multiplicities through $W+2$ are needed by~\eqref{eq:extra-derivatives}.
In Section~\ref{sec:finite}, we will ask when we can dispense with the weight bound and still use finite matrices.

The four-point example~\eqref{eq:fourmat} explains why the column includes intermediate disk coordinates.
The first letter can produce a state of weight one, and the second can turn it into a physical correction at weight two.
A column containing only physical couplings would lose the intermediate state.

\subsection{The two matrices through five points}\label{sec:five-lift}

Let us construct the matrices in~\eqref{eq:matrix} for the four- and five-gluon amplitudes through weight three.
We keep the quartic completion of Section~\ref{sec:five-subtraction}.
Let $u_2$ and $u_3$ multiply the quartic operators with symbols $K$ and $QK$ at their respective weights, and let $\mathbf g$ denote the six couplings of~\eqref{eq:five-project} at weight three.
We will see how the subtraction in~\eqref{eq:five-sub-three} enters the last six rows of each matrix.

\paragraph{The disk columns:}
At four points, we take $v=(1,1)^{\mathsf T}$ and $r=(0,1)$.
We need only the column $x=G_4v$, since $rx$ gives the scalar function in~\eqref{eq:four-transfer}.
Here, $G_4$ denotes the single transport matrix at four points.
At five points, there are two transport matrices $G_{5,1}$ and $G_{5,2}$.
The product in~\eqref{eq:five-transfer} suggests keeping the eight components of
\begin{equation}
 z=(G_{5,1}v)\otimes(G_{5,2}v^{\prime})\,,\qquad
 v^{\prime}=\binom{\mathbf e_1}{\mathbf e_1}\,,\qquad
 E=r\otimes\begin{pmatrix}0&I_2\end{pmatrix}\,.
 \label{eq:five-z}
\end{equation}
Indeed, $Ez=(rG_{5,1}v)(0\ \ I_2)G_{5,2}v^{\prime}$ is precisely the column of disk functions.
In particular, $x_0=v$ and $z_0=v\otimes v^{\prime}$ at weight zero.

For the five-point momenta~\eqref{eq:five-probe-k}, the first integration uses $s=t=-1$.
We can use the same values for the separate four-point calculation.
In the sector proportional to $Y_4$, the four-point contacts at weights two and three are multiples of $K$ and $(s+t)K$, respectively.
Indeed, locality requires the polynomial multiplying $Y_4$ to contain $st$, and cyclic symmetry exchanges $s$ and $t$.
At $s=t=-1$, the two contacts are $-Y_4$ and $2Y_4$.
Thus, a linear choice of $P_4$ on this sector reads off $-rx_2$ and $rx_3/2$ from the two homogeneous parts of $x$.
As at five points, the evaluation fixes an extension to the individual words.

The four-point matrix and the first five-point matrix for letter $b$ are now both $\mathsf A_b$.
We write $\mathsf B_b$ for the second five-point matrix.
Substitution in~\eqref{eq:fourmat} and~\eqref{eq:five-pair} gives
\begin{align}
 \mathsf A_0&=\begin{pmatrix}1&0\\1&0\end{pmatrix}\,,\qquad
 \mathsf A_1=\begin{pmatrix}1&0\\0&0\end{pmatrix}\,,\nonumber\\
 \mathsf B_0&=\begin{pmatrix}M&0\\M&0\end{pmatrix}\,,\qquad
 \mathsf B_1=\begin{pmatrix}N&0\\0&0\end{pmatrix}\,,\qquad
 M=\begin{pmatrix}1&-1\\0&-1\end{pmatrix}\,,\qquad
 N=\begin{pmatrix}1&0\\1&1\end{pmatrix}\,.
 \label{eq:five-numbers}
\end{align}
The letter can act on either factor of $z$.
The product rule gives
\begin{equation}
 \mathsf C_b=\mathsf A_b\otimes I_4+I_2\otimes\mathsf B_b\,,\qquad
 \VV_b x_d=\mathsf A_b x_{d-1}\,,\qquad
 \VV_b z_d=\mathsf C_b z_{d-1}\,.
 \label{eq:five-tensor}
\end{equation}
Here, $z_d$ includes all products of total weight $d$ in the two factors.

\paragraph{The coupling rows:}
Table~\ref{tab:five-project} gives both terms in the variation of $U_5$ in~\eqref{eq:mark}.
At weight three, $P_5 B_{54}$ maps $u_3$ to $\boldsymbol{\beta}u_3$.
Hence, the residual~\eqref{eq:residual-coordinate} has three blocks,
\begin{equation}
 u_2+rx_2\,,\qquad
 u_3-\tfrac12 rx_3\,,\qquad
 \mathbf g+\boldsymbol{\beta}\,u_3-\Lambda E z_3\,.
 \label{eq:five-residual}
\end{equation}
Holding them fixed determines how each letter acts on the couplings,
\begin{align}
 \VV_b u_2&=-r\mathsf A_b x_1\,,\qquad
 \VV_b u_3=\tfrac12 r\mathsf A_b x_2\,,\nonumber\\
 \VV_b\mathbf g&=\Lambda E\mathsf C_b z_2-\boldsymbol{\beta}\,\VV_b u_3\,.
 \label{eq:five-variations}
\end{align}
The first term in the last line varies both integrations in~\eqref{eq:five-transfer}.
The second subtracts the exchange and direct emissions induced by $\VV_b u_3$.

For example, the fifth row of Table~\ref{tab:five-project} gives
\begin{equation}
 \VV_b g_5=(-8,4)E\mathsf C_b z_2+14\,\VV_b u_3\,.
 \label{eq:five-row}
\end{equation}
The factor $+14$ comes from subtracting the quartic contribution $\beta_5=-14$ in~\eqref{eq:five-fifth}.

Combining~\eqref{eq:five-tensor} and~\eqref{eq:five-variations} gives the two matrices by their action on an arbitrary column,
\begin{equation}
 \XX_b^{(5)}
 \begin{pmatrix}
 \eta\\x_1\\z_1\\x_2\\z_2\\u_2\\u_3\\\mathbf g
 \end{pmatrix}
 =
 \begin{pmatrix}
 0\\\eta\,\mathsf A_b v\\\eta\,\mathsf C_b z_0\\
 \mathsf A_b x_1\\\mathsf C_b z_1\\
 -r\mathsf A_b x_1\\
 \tfrac12 r\mathsf A_b x_2\\
 \Lambda E\mathsf C_b z_2-\tfrac12\boldsymbol{\beta}\,r\mathsf A_b x_2
 \end{pmatrix}\,,\qquad b=0,1\,.
 \label{eq:five-lifted}
\end{equation}
Each matrix has size $29\times29$.
We have used linear combinations of the monomials in~\eqref{eq:matrix} and kept only those needed for the eight outputs.
The last two blocks project $x_3$ and $z_3$ directly onto the couplings.
The first entry represents the constant monomial, the next twenty store the four- and five-point disk columns at weights one and two, and the last eight are the couplings.
The initial column has $\eta=1$ with all other entries zero.
Since $r\mathsf A_1=0$ and $E\mathsf C_1=0$, the letter $1$ acts only on intermediate entries.
Those entries contribute to a coupling when the letter $0$ acts next.

\paragraph{Following a word:}
For a word $w=w_1\cdots w_d$, we write $\mathsf C_w=\mathsf C_{w_1}\cdots\mathsf C_{w_d}$, and similarly for the other matrices.
For the word $01$, we act on the initial column $\mathbf e_\varnothing$ with $\XX_1^{(5)}$ and then $\XX_0^{(5)}$.
The first step fills $x_1$ and $z_1$, and the second fills $x_2$ and $z_2$,
\begin{align}
 x_1^{\mathsf T}&=(1,0)\,,& z_1^{\mathsf T}&=(2,1,1,0,1,1,0,0)\,,\nonumber\\
 x_2^{\mathsf T}&=(1,1)\,,& z_2^{\mathsf T}&=(3,0,2,-1,2,0,1,-1)\,.
 \label{eq:five-intermediate}
\end{align}
The second step also gives $u_2(01)=-r\mathsf A_0 x_1=-1$.
Multiplying by $Z(01)=-\zeta(2)$ gives the quartic coupling $\zeta(2)$.
Likewise $Ez_2=(1,-1)^{\mathsf T}$ gives $\mathbf d_2=(-1,1)^{\mathsf T}$ after including the sign of the period.
The cancellation in~\eqref{eq:five-sub-two} explains why we need no quintic coupling at this weight.

Applying $\XX_0^{(5)}$ once more gives the word $001$.
The quartic row gives $u_3(001)=r\mathsf A_0 x_2/2=1/2$ and the disk contributes $E\mathsf C_0 z_2=(4,-1)^{\mathsf T}$.
For the fifth coupling,~\eqref{eq:five-row} gives $g_5(001)=-8(4)+4(-1)+14/2=-29$.

We can now see why the cross terms from~\eqref{eq:five-tensor} cancel at weight three in~\eqref{eq:five-disk-orders}.
For the word $001$, we find
\begin{equation}
 E\mathsf C_{001}z_0
 =\mathbf e_1+M^2N\mathbf e_1
 +2(MN+M)\mathbf e_1\,.
 \label{eq:five-mixed}
\end{equation}
The first two terms put all three letters on one factor or the other.
The last term distributes the letters between the factors.
Either $0$ can act alone on one factor while $01$ acts on the other.
For $010$, only the last $0$ can act alone, since the projected word $10$ vanishes.
For $011$, there is no such contribution.
Thus, the mixed terms have coefficient $2Z(001)+Z(010)=0$, as required by~\eqref{eq:five-disk-orders}.

The three words that contribute at weight three give
\begin{equation}
 \begin{array}{c|r|c|c|rrrrrr}
 w&Z(w)/\zeta(3)&(E\mathsf C_w z_0)^{\mathsf T}&u_3(w)&
 g_1(w)&g_2(w)&g_3(w)&g_4(w)&g_5(w)&g_6(w)\\ \hline
 001&-1&(4,-1)&1/2&2&30&-6&-2&-29&-15\\
 010& 2&(2,-2)&1/2&2&14& 2&-2&-17&-7\\
 011& 1&(0,-2)&1/2&2&-2& 2&-2&-1&1
 \end{array}\,.
 \label{eq:five-words}
\end{equation}
For the fifth coupling, the period sum gives $-(-29)+2(-17)-1=-6$ in units of $\zeta(3)$, precisely the coefficient in~\eqref{eq:five-couplings}.
All eight rows together give
\begin{equation}
 \left.\Phi(\alpha'\XX_0^{(5)},\alpha'\XX_1^{(5)})\mathbf e_\varnothing
 \right|_{\rm couplings}
 =
 \begin{pmatrix}
 (\alpha')^2\zeta(2)\\
 (\alpha')^3\zeta(3)\\
 (\alpha')^3\zeta(3)\,\mathbf c
 \end{pmatrix}\,.
 \label{eq:five-result}
\end{equation}
The six entries in the last block multiply the operators $\mathcal O_a$.
This recovers the full interaction~\eqref{eq:five-density} for arbitrary external states.

\subsection{The period sum and factorization}

For any polynomial $f$ in the coordinates, we start at the Yang--Mills point $(G,U)=(I,0)$ and set
\begin{equation}
 [f]_*=\sum_v(\alpha')^{|v|}Z(v)
    \big(\VV_{v_{|v|}}\cdots\VV_{v_1}f\big)(I,0)\,.
 \label{eq:endpoint}
\end{equation}
The variation $\VV_{v_1}$ acts first on $f$.
For a row $m_i$ in~\eqref{eq:matrix}, the successive variations therefore give the matrix product $\XX_{v_1}\cdots\XX_{v_{|v|}}$.
For example, a row reads $\XX_0\XX_1$ from left to right, whereas $\XX_1$ acts first on the initial column, as in~\eqref{eq:five-intermediate}.
For a product $fg$, each variation acts either on $f$ or on $g$.
Let us fix the two words that reach these factors.
Summing over their possible placements gives the product of their periods by~\eqref{eq:shuffle}, just as in~\eqref{eq:mixedshuffle}.
Consequently, $[fg]_*=[f]_*[g]_*$.
In matrix language, this is the group-like property of the associator~\cite{Drummond:2013vz},
\begin{equation}
 \Phi(X_0\otimes I+I\otimes Y_0,X_1\otimes I+I\otimes Y_1)
 =\Phi(X_0,X_1)\otimes\Phi(Y_0,Y_1)\,,
 \label{eq:group}
\end{equation}
where $Y_0,Y_1$ are a second pair of matrices.

We can now evaluate the two sides of the matching equation.
On the disk side, $[G_j]_*=\Phi(\alpha' X_{0,j},\alpha' X_{1,j})$.
Multiplicativity then gives $[H_n(G)]_*=P_n(\cA_n^{\disk}-Y_n)$.
On the action side, $\mathcal R$ vanishes at the seed and every nonempty word annihilates it since
\begin{equation}
 \VV_b\mathcal R=(1+\mathrm dN_U)\VV_b U-\mathrm dH_G[L_b(G)]=0\,.
 \label{eq:invariant}
\end{equation}
Thus, $[\mathcal R]_*=0$.
Writing $U_*=[U]_*$, we obtain $U_*+N(U_*)=P(\cA^{\disk}-Y)$.
The unique solution for the chosen $P_n$ is the tree sum~\eqref{eq:trees},
\begin{equation}
 \Pi_U\Phi(\alpha'\XX_0,\alpha'\XX_1)\,\mathbf e_\varnothing
 =\sum_{n\geq4}\sum_{T\in\mathcal T_n}(-1)^{i(T)}W(T)\,.
 \label{eq:physical-action}
\end{equation}
Together with the Yang--Mills term, this gives~\eqref{eq:answer}.

Any periods obeying the shuffle identity with $Z(\varnothing)=1$ preserve the projected matching equation for their source.
For the disk, factorization ensures that $m_nP_n$ acts as the identity on the local contact~\eqref{eq:physical-subtraction}.

For example, before multiplying by its period, the word $00$ in~\eqref{eq:fourmat} gives
\begin{equation}
 s^2Y_4=-\frac{s}{t}K\,.
 \label{eq:word-pole}
\end{equation}
This term obeys the Ward identities, yet its pole at $t=0$ is incompatible with the uncorrected three-gluon coupling.
Its period $Z(00)$ vanishes.

At five points, the cancellation can involve words with nonzero periods.
Let us consider $001$ before specializing the momenta to~\eqref{eq:five-probe-k}.
Every nonempty word surviving the first integration begins with $0$ and supplies a factor of $K_{12}$.
At $K_{12}=0$, only the second integration contributes, with $(M^2N)_{11}=K_{45}^2K_{34}$ multiplying $Y$.
The disk residue is $-K_{45}k_{12}$ by~\eqref{eq:five-residues}, while $u_3(001)=1/2$ in~\eqref{eq:five-words} gives a quartic insertion with residue $K_{35}k_{12}/2$.
Denoting the difference for word $w$ by $r_w$, we find
\begin{equation}
 r_{001}=r_{010}=-r_{011}=\tfrac12(K_{34}-K_{45})k_{12}\,.
 \label{eq:five-word-pole}
\end{equation}
Indeed, $MNM$ gives the same first entry as $M^2N$ on the pole, whereas $MN^2$ exchanges $K_{34}$ and $K_{45}$ in that entry.
The period sum cancels the pole since $-r_{001}+2r_{010}+r_{011}=0$.
This explains why Appendix~\ref{app:division} defines $P_n$ on numerators before the poles cancel.

\section{The DBI action on a stack of D-branes}\label{sec:reduction}

The Born--Infeld determinant is implicit in the associator formula~\eqref{eq:answer}.
We now separate the determinant from the remaining interactions and reduce both parts of the action to the brane worldvolume.
The determinant gives the flat space Myers action.
The five-point example shows how the first correction couples the gauge field to transverse motion and changes the potential for static matrices.

\subsection{Separating the determinant from the string corrections}

We write $U_n$ for the part of $\Pi_U\Phi(\alpha'\XX_0,\alpha'\XX_1)\mathbf e_\varnothing$ with $n$ field strengths, as in~\eqref{eq:physical-action}.
To identify the part already contained in the determinant, we expand it in the same way,
\begin{equation}
 L_{\mathrm{ref}}=-\ell^{-2}\STr_c\sqrt{-\det(\eta+\ell F)}
 =-\frac{N}{\ell^2}+L_{\YM}+\sum_{n\geq4}R_n\,.
 \label{eq:ref}
\end{equation}
Here, $R_n$ includes its power of $\ell$.
We expand the Lorentz determinant with commuting entries and then symmetrize the color factors.
Only even powers of $F$ occur.
For example, $R_4$ accounts for the entire weight-two interaction in~\eqref{eq:h}, and $R_5=0$.
Thus, the first terms left over are the $D^2F^4$ and $F^5$ interactions of Section~\ref{sec:five-subtraction}.

We can make this separation directly in the matching calculation.
Let us start with $L_{\mathrm{ref}}$ in place of $L_{\YM}$ and call the remaining interactions $\widehat U_n$.
We keep the maps $P_n$ fixed and replace the source and the lower trees in~\eqref{eq:constraint} by
\begin{align}
 \widehat H_n&=P_n\big(\cA_n^{\disk}-\cA_n[L_{\mathrm{ref}}]\big)\,,\nonumber\\
 \widehat N_n(V)&=P_n\left(\cA_n\left[L_{\mathrm{ref}}
                   +\sum_{4\leq j<n}V_j\right]-\cA_n[L_{\mathrm{ref}}]\right)\,.
 \label{eq:hat}
\end{align}
The determinant has the Yang--Mills propagator and cubic vertex.
The same tree expansion therefore solves $\widehat U+\widehat N(\widehat U)=\widehat H$, with $\widehat W(T)$ denoting the contraction of $T$ using~\eqref{eq:hat}.

We restore the vacuum term omitted in~\eqref{eq:answer} by setting $\cL_{\rm stack}=\cL_{\rm eff}-N/(g^2\ell^2)$.
The two ways of writing the action are
\begin{equation}
 \boxed{\begin{aligned}
 g^2\cL_{\rm stack}
 &=-\frac{N}{\ell^2}-\frac14\Tr_c F_{MN}F^{MN}
   +\Pi_U\,\Phi(\alpha'\XX_0,\alpha'\XX_1)\,\mathbf e_\varnothing\\
 &=-\ell^{-2}\STr_c\sqrt{-\det(\eta+\ell F)}
   +\sum_{n\geq4}\sum_{T\in\mathcal T_n}(-1)^{i(T)}\widehat W(T)\,.
 \end{aligned}}
 \label{eq:dbi}
\end{equation}
At each $n$, the trees in the second line give precisely $\widehat U_n=U_n-R_n$.
In particular, adding the determinant to the full associator contribution would count $R_4$ twice.

To verify the equality off shell, we consider arbitrary lower corrections $V_j$ in~\eqref{eq:hat}.
By~\eqref{eq:valence}, $R_n$ can enter an $n$-gluon amplitude only through its leading vertex $m_nR_n$.
All other terms beyond Yang--Mills come from the lower interactions $R_j+V_j$.
Subtracting the two lines of~\eqref{eq:hat} therefore gives
\begin{equation}
 \widehat H_n-\widehat N_n(V)
 =H_n-N_n(R+V)-P_n m_n R_n\,.
 \label{eq:reference-difference}
\end{equation}
For even $n$, the weight of $R_n$ is $n-2$, so~\eqref{eq:extra-derivatives} leaves no derivatives in $P_n m_n R_n$.
The two algebraic tensors $P_n m_n R_n$ and $R_n$ agree on conserved gluon waves by~\eqref{eq:sectionproperty}.
Appendix~\ref{app:injective} shows that these waves determine every independent contraction in ten dimensions.
Thus, $P_n m_n R_n=R_n$, which also holds trivially for odd $n$.
Setting $V=\widehat U$ in~\eqref{eq:reference-difference} gives the original matching equation for $R+\widehat U$.
Its unique solution for the chosen $P_n$ is $U$.

The correction also admits the finite matrix description of Section~\ref{sec:finite}.
Each power of $\ell^2$ supplies $24(\alpha')^2\zeta(2)$, so~\eqref{eq:group} combines the reference terms with the disk periods using $-Z(01)=\zeta(2)$.
If we implement~\eqref{eq:hat} letter by letter, the reference terms must vary along with the disk integrals.

\subsection{What the constant field result implies}

For a constant Abelian field, we use the usual disk normalization and background calculation~\cite{Fradkin:1985qd,Abouelsaood:1986gd,Leigh:1989jq}.
In a linear gauge potential, the boundary interaction is quadratic in worldsheet fields.
Each pair of oscillator modes contributes a determinant involving $\eta+\ell F$.
The regularized product, normalized at zero field, gives the Born--Infeld square root.
For a connection in a fixed Cartan subalgebra with $D_PF_{MN}=0$, the endpoint color is conserved and the trace sums this answer over the branes.
We use this derivative-free Abelian action in the usual background field variables as input, together with the brane tension that fixes the vacuum energy.

To check that matching the disk preserves these constant field terms, we first sum the orderings with their Chan--Paton traces.
We then take the external color generators in a common Cartan subalgebra, keeping the momenta nonzero.
An individual ordered amplitude still contains Yang--Mills exchanges.
In the sum, the color commutators vanish, so diagonal legs source only diagonal currents, $F$ is linear, and the connection in $D$ drops out of every tree.
If an interaction contains $r_v$ curvatures and $d_v$ explicit derivatives, its weight is $r_v-2+d_v/2$.
Using~\eqref{eq:valence}, a tree has
\begin{equation}
 w=n-2+\frac12\sum_v d_v\,.
 \label{eq:cartan}
\end{equation}
At $w=n-2$, only algebraic vertices can contribute.
The four-point result follows from~\eqref{eq:h} with the normalization of Appendix~\ref{app:lower}.
Let us suppose the lower algebraic vertices agree with the constant field disk result.
Their trees cancel in the difference of the two amplitudes, leaving an algebraic $n$-linear tensor on two-forms that vanishes on all conserved null waves.
By Appendix~\ref{app:injective}, these waves determine every independent contraction of the two-forms.
Thus, the derivative-free part of the correction in~\eqref{eq:dbi} vanishes on the Cartan subalgebra at every order.

Covariant constancy is essential here.
For example, we let $\sigma_i$ be the Pauli matrices and take the only nonzero components of a $U(2)$ connection to be $A_1=a\sigma_1$ and $A_2=a\sigma_2$, with $a$ constant.
Equation~\eqref{eq:conv} gives
\begin{equation}
 F_{12}=-2a^2\sigma_3\,,\qquad
 D_1F_{12}=-4a^3\sigma_2\,,\qquad D_2F_{12}=4a^3\sigma_1\,.
 \label{eq:pauli-field}
\end{equation}
The curvature components commute and are independent of position.
Their nonzero covariant derivatives give the following correction to $g^2\cL$ from~\eqref{eq:fourth},
\begin{equation}
 \ell^4(L_{4,2}+L_{4,4})
 =\ell^4a^{12}\left(-\frac{64}{9}+\frac{256}{15}\right)
 =\frac{448}{45}\ell^4a^{12}\,.
 \label{eq:pauli-correction}
\end{equation}
This off-shell calculation uses the fundamental trace and the field variables of Appendix~\ref{app:lower}.

A word differs from its symmetrization by a sum of adjacent commutators.
By~\eqref{eq:ddf}, we can assign these commutators to the derivative sector.

On a single brane, photon scattering probes derivative corrections to the constant field result.
Summing~\eqref{eq:h} over the three inequivalent pairs of channels and both orientations cancels the weight-three term and the $\zeta(5)$ part at weight five by $s+t+u=0$.
The surviving weight-five term is
\begin{equation}
 [\cA_4^{U(1)}]_5=6\zeta(2)\zeta(3)\,stu\,K\,.
 \label{eq:photons}
\end{equation}

\subsection{Dimensional reduction}

We take $a,b=0,\ldots,p$, let $i,j$ denote the transverse coordinates, and set $\partial_i=0$ in the entire answer.
For $A_i=\phi^i=X^i/\ell$, the substitutions are
\begin{equation}
 F_{ai}=D_a\phi^i\,,\qquad F_{ij}=\ii[\phi^i,\phi^j]\,,\qquad
 D_i R=\ii[\phi^i,R]\,,\qquad g^{-2}=T_p\ell^2\,.
 \label{eq:reduction}
\end{equation}
The last relation defines the reduced coupling in terms of the brane tension.
The commutator in $D_i R$ contributes even for static matrices.
Transverse polarizations in the disk amplitudes give the same substitutions.
Since we have already carried out the polynomial divisions in ten dimensions, the local identities hold upon reduction even at exceptional kinematics.

Within the symmetrized prescription, we set $Q^i{}_j=\delta^i{}_j+\ii\ell[\phi^i,\phi^j]$.
Each commutator inherited from $F_{ij}$ counts as one entry.
Taking the Schur complement in~\eqref{eq:ref} gives the flat space part of the Myers determinant~\cite{Myers:1999ps},
\begin{equation}
 \frac{L_{\mathrm{ref}}}{g^2}=
 -T_p\STr_c\sqrt{\det Q\,
 \big[-\det\!\left(\eta_{ab}+\ell F_{ab}+
       \ell^2 D_a\phi^i(Q^{-1})_{ij}D_b\phi^j\right)\big]}\,.
 \label{eq:myers}
\end{equation}
For a single brane, $Q=1$ and this reduces to~\eqref{eq:leigh}.
At lowest order, the full answer, including its vacuum term, is
\begin{equation}
 \cL=-NT_p+\frac1{g^2}\Tr_c\!\left(
 -\tfrac14 F_{ab}F^{ab}-\tfrac12D_a\phi^iD^a\phi^i
 +\tfrac14[\phi^i,\phi^j][\phi^i,\phi^j]\right)+O\big((\alpha')^2/g^2\big)\,.
\end{equation}
The scalar potential above the vacuum is nonnegative for Hermitian matrices.

\subsection{The first correction to the Myers action}\label{sec:five-reduced}

Let $\cL_{\rm Myers}$ denote the right hand side of~\eqref{eq:myers}.
We keep the quartic completion~\eqref{eq:five-Q} used in the five-gluon subtraction.
To reduce all the contractions at once, we split the indices of $-\ii F^M{}_N$ into worldvolume and transverse directions,
\begin{equation}
 \mathsf f=\begin{pmatrix}
 B^a{}_b & v^{aj}\\
 -v_b{}^i & C^{ij}
 \end{pmatrix}\,,\qquad
 B_{ab}=-\ii F_{ab}\,,\quad
 v_a{}^i=-\ii D_a\phi^i\,,\quad
 C^{ij}=[\phi^i,\phi^j]\,.
 \label{eq:reduced-block}
\end{equation}
A subscript on $\mathsf f$ labels a slot in the color trace.
We write $\nabla_M=(D_a,\ii[\phi^i,\,\cdot\,])$ for the reduced covariant derivative.
At fixed $A_a$ and $\phi^i$, the second line of~\eqref{eq:dbi} gives
\begin{align}
 g^2(\cL_{\rm stack}-\cL_{\rm Myers})
 &=(\alpha')^3\zeta(3)\big(\mathcal K_{4,p}+\mathcal Q_{5,p}\big)+O\big((\alpha')^4\big)\,,\nonumber\\
 \mathcal K_{4,p}
 &=\operatorname{Re}\Tr_c K(\nabla_M\mathsf f_1,\nabla^M\mathsf f_2,\mathsf f_3,\mathsf f_4)\,,\nonumber\\
 \mathcal Q_{5,p}
 &=\frac15\operatorname{Re}\Tr_c\,\mathcal Q_5(\mathsf f_1,\mathsf f_2,\mathsf f_3,\mathsf f_4,\mathsf f_5)\,.
 \label{eq:reduced-weight-three}
\end{align}
In the quartic term, the four adjacent pairs in~\eqref{eq:five-Q} give equal contributions by cyclicity, canceling the factor of $1/4$.
The minus sign in $Q$ cancels the two factors of $-\ii$ from the momentum substitutions.
In the quintic term, $\mathcal Q_5=\mathbf c^{\mathsf T}\boldsymbol{\tau}$ with exactly the six coefficients obtained from the associator in~\eqref{eq:five-result}.
We keep color order $12345$ in every Lorentz contraction.

\paragraph{One gluon and four transverse scalars:}
Let us turn on one transverse scalar $\phi$ and suppress its flavor index.
Then $C=0$.
To isolate the term linear in $B$ and quartic in $v$, we put $B$ in slot 1.
The five choices of its position cancel the factor of $1/5$.
For distinct $i,j\in\{2,3,4,5\}$, we denote the remaining slots by $k,l$ and write
\begin{equation}
 X_{ij}=(v_i\cdot B_1\cdot v_j)(v_k\cdot v_l)\,,\qquad
 X_{34}=B_{ab}v_c v^a v^b v^c\,.
 \label{eq:reduced-x}
\end{equation}
The example $X_{34}$ shows the color order after contraction.
We denote the off-diagonal part of~\eqref{eq:reduced-block} in slot $i$ by $S_i$ and extend $B_1$ by zero in the transverse direction.
The worldvolume block of $S_i S_j$ is $-v_i v_j^{\mathsf T}$, with the transpose taken using the worldvolume metric.
Thus, the two kinds of Lorentz trace in~\eqref{eq:five-traces} give
\begin{equation}
 \tr(B_1S_i S_j S_k S_l)=-X_{il}\,,\qquad
 \tr(B_1 S_i S_j)\tr(S_k S_l)=-2X_{ij}\,.
 \label{eq:reduced-traces}
\end{equation}
Inserting these two identities in the six cyclic sums with coefficients~\eqref{eq:five-couplings} gives
\begin{equation}
 \left.\mathcal Q_{5,p}\right|_{Bv^4}
 =4\operatorname{Re}\Tr_c\!
 \left[7X_{34}-X_{23}-X_{25}-X_{45}-3(X_{24}+X_{35})\right]\,.
 \label{eq:reduced-mixed}
\end{equation}
For commuting fields, every $X_{ij}$ vanishes by antisymmetry of $B_{ab}$.
The symmetrized determinant contains only even powers of the ten-dimensional curvature and therefore misses this coupling.

For the ordered vertex, we take $B_1=f_1$ and $v_i=p_i$ for the four scalar legs.
At the momenta in~\eqref{eq:fiveevent}, we find
\begin{equation}
 (X_{23},X_{24},X_{25},X_{34},X_{35},X_{45})
 =\left(-\tfrac34,-\tfrac34,\tfrac38,0,3,\tfrac38\right)\,.
 \label{eq:reduced-numbers}
\end{equation}
Equation~\eqref{eq:reduced-mixed} gives $-27$, precisely the contact in~\eqref{eq:five-breakdown}.
Adding the $468/5$ from the quartic insertion gives the disk coefficient $333/5$ in units of $\zeta(3)$.

\paragraph{Static matrices:}
The same interaction also changes the scalar potential.
On two D$0$-branes, we take $A_0=0$ and three constant scalars $\phi^i=aT_i$, where $T_i=\sigma_i/2$ and the $\sigma_i$ are Pauli matrices.
All other scalars vanish.
Only the commutator block of~\eqref{eq:reduced-block} survives, giving
\begin{equation}
 C=\ii a^2 J_i T_i\,,\qquad
 (J_i)_{jk}=\epsilon_{jki}\,,\qquad
 \nabla_i=\ii a[T_i,\,\cdot\,]\,.
 \label{eq:reduced-pauli}
\end{equation}
The Lorentz matrices obey $[J_i,J_j]=-\epsilon_{ijk}J_k$.
From~\eqref{eq:t8},
\begin{equation}
 K_{ijkl}\equiv K(J_i,J_j,J_k,J_l)
 =4(\delta_{ij}\delta_{kl}+\delta_{ik}\delta_{jl}+\delta_{il}\delta_{jk})\,,\qquad
 K_{iikk}=60\,.
 \label{eq:reduced-k}
\end{equation}
To evaluate the two Lorentz commutators in~\eqref{eq:five-sub-three}, we use the Pauli algebra in the color trace,
\begin{equation}
 \epsilon_{ijm}T_iT_j=\ii T_m\,,\qquad
 \epsilon_{ijm}T_iT_kT_j=-\tfrac{\ii}{4}\delta_{mk}\mathbf 1\,.
 \label{eq:reduced-pauli-products}
\end{equation}
The first identity applies to adjacent slots and the second to slots separated by one generator.
For the differentiated slots, we use $\sum_r[T_r,T_i][T_r,T_j]=T_jT_i-\tfrac34\delta_{ij}\mathbf 1$.
The two contributions are
\begin{align}
 \mathcal Q_{5,0}&=a^{10}\left[\tfrac18 K_{iikk}-\left(-\tfrac18 K_{iikk}\right)\right]=15a^{10}\,,\nonumber\\
 \mathcal K_{4,0}&=-a^{10}K_{ijkl}\Tr_c\!\left([T_r,T_i][T_r,T_j]T_kT_l\right)
 =\tfrac14 a^{10}K_{iikk}=15a^{10}\,.
 \label{eq:reduced-static-terms}
\end{align}
Since $V=-\cL$ for static fields, the correction to the potential is
\begin{equation}
 g^2(V_{\rm stack}-V_{\rm Myers})
 =-30(\alpha')^3\zeta(3)a^{10}+O\big((\alpha')^4\big)\,.
 \label{eq:reduced-potential}
\end{equation}
The determinant alone has no term of order $a^{10}$.
In this off-shell comparison, made in the field variables of Section~\ref{sec:five-subtraction}, half the correction comes from transverse covariant derivatives.

The same static configuration illustrates why the choice of fields matters.
Let us evaluate the compact interaction $4L_3$ of~\eqref{eq:lthree} on these matrices.
We have $F_{ij}=-a^2\epsilon_{ijk}T_k$ and $D_i F_{jk}=a^3(\delta_{ik}T_j-\delta_{ij}T_k)$.
The two terms in this derivative give $6a^{10}$ and $3a^{10}$ in $L_3$, so the compact interaction gives $36a^{10}$ in place of the $30a^{10}$ in~\eqref{eq:reduced-static-terms}.
The corresponding coefficient in the potential changes from $-30$ to $-36$.
Since $g^2 V_{\YM}=3a^4/4$, evaluating the compact potential at $a+2(\alpha')^3\zeta(3)a^7$ adds $6(\alpha')^3\zeta(3)a^{10}$ to $g^2V$ and recovers~\eqref{eq:reduced-potential} through this order.
This change of variable applies along the one-parameter family~\eqref{eq:reduced-pauli}.

\subsection{Scattering transverse fluctuations}

On a single brane, the quintic term vanishes, but a varying transverse displacement can still probe derivative corrections.
Let us consider four quanta of a single transverse scalar.
We choose all four ten-dimensional polarizations equal to a spacelike unit vector in the transverse direction.
Each $p_i$ is tangent to the brane.
The two trace contractions give $\tr(f_i f_j)=-2p_i\cdot p_j$ and
\begin{equation}
 \tr(f_i f_j f_k f_l)
 =(p_i\cdot p_j)(p_k\cdot p_l)+(p_i\cdot p_l)(p_j\cdot p_k)\,.
\end{equation}
Substitution into~\eqref{eq:t8} yields $K=s^2+t^2+u^2$.
The six cyclically inequivalent orderings in the Abelian amplitude give
\begin{align}
 \cA_4(\phi,\phi,\phi,\phi)
 &=2K\big[h(s,t)+h(t,u)+h(u,s)\big]\nonumber\\
 &=\frac{\ell^2}{4}K
 +\frac{15}{4}\zeta(4)(\alpha')^4 K^2
 +6\zeta(2)\zeta(3)(\alpha')^5 stu\,K
 +O\big((\alpha')^6\big)\,.
 \label{eq:scalar-test}
\end{align}
For comparison, we set $X=\ell\phi$ in~\eqref{eq:leigh}.
The induced metric differs from the flat metric by a matrix of rank one, so
\begin{equation}
 -\frac{1}{\ell^2}\sqrt{1+\ell^2(\partial\phi)^2}
 =-\frac{1}{\ell^2}-\frac12(\partial\phi)^2
  +\frac{\ell^2}{8}\big((\partial\phi)^2\big)^2+\cdots\,.
 \label{eq:scalar-dbi}
\end{equation}
The four derivatives in the last displayed term give eight assignments for each pairing of external momenta.
The resulting contact is $\ell^2 K/4$, in agreement with the leading term in~\eqref{eq:scalar-test}.
The higher powers of momentum in~\eqref{eq:scalar-test} measure the response to a varying slope and vanish for any uniform tilt in static gauge.

\section{Six-gluon exchange to all orders in the momenta}\label{sec:example}

At five points, we saw how a single quartic interaction contributes to the scattering of a gluon and four transverse scalars.
At six points, a gluon can propagate between two corrected quartic vertices.
This is the first time that matching the non-Abelian DBI action to the disk requires us to multiply two string corrections.
We will sew the vertices at the first nonzero order and then see how one associator generates the exchange to all orders in the momenta.
For this calculation and for Section~\ref{sec:vertices}, we use the lower action of Appendix~\ref{app:lower}, in which $4\zeta(3)L_3$ incorporates the five-field contribution at weight three.

\subsection{From one quartic vertex to two}

Let us return to the pair of legs 1 and 2 in Section~\ref{sec:five-subtraction}.
With $P=p_1+p_2$ and $j_{12}=P^2J_{12}$, the two terms in~\eqref{eq:five-pair-field} give
\begin{equation}
 R_{12}=
 \frac{K(P\wedge j_{12},f_3,f_4,f_5)}{P^2}
 +K(\epsilon_1\wedge\epsilon_2,f_3,f_4,f_5)\,.
 \label{eq:sew-five}
\end{equation}
In the first term, the Yang--Mills cubic vertex produces a gluon that enters the quartic vertex with momentum $P$.
In the second term, both legs come directly from the commutator in one field strength.
For the momenta in~\eqref{eq:fiveevent}, the two terms give $36/5$ and $6$, respectively.
Both carry a single factor of $(\alpha')^2\zeta(2)$.

In the exchange term, we can replace the cubic vertex by a second quartic vertex, as in Figure~\ref{fig:sew}.
There are now three external legs on either side of the propagator.
Each vertex supplies a factor of $(\alpha')^2\zeta(2)$ at leading order, so the new diagram first appears at weight four.
By~\eqref{eq:valence}, both quartic interactions must enter through their four-gluon vertices.
Direct emissions at six points belong to the single insertions in~\eqref{eq:firsttrees}.

\begin{figure}[htbp]
\centering
\begin{tikzpicture}[x=1cm,y=1cm,
 edge/.style={draw=black!85,line width=.7pt},
 dot/.style={circle,draw=black!65,fill=black!4,minimum size=8mm,inner sep=0pt},
 leftv/.style={dot,draw=MidnightBlue,fill=MidnightBlue!6,text=MidnightBlue},
 rightv/.style={dot,draw=BrickRed,fill=BrickRed!5,text=BrickRed},
 every node/.style={font=\small}]
 \foreach \shift in {0,6.8}{
  \begin{scope}[shift={(\shift,0)}]
   \draw[edge] (-1,0)--(1,0);
   \draw[->,thin] (-.51,.30)--(.51,.30) node[midway,above] {$P$};
   \node[below] at (0,-.06) {$1/P^2$};
   \foreach \y in {-0.94,0,0.94} {\draw[edge] (1,0)--(2.31,\y);}
   \node[rightv] at (1,0) {$K$};
  \end{scope}
 }
 \foreach \y/\i in {.74/1,-.74/2}{\draw[edge] (-1,0)--(-2.31,\y) node[left] {$\i$};}
 \foreach \y/\i in {.94/5,0/4,-.94/3}{\node[right] at (2.31,\y) {$\i$};}
 \node[dot,font=\scriptsize] at (-1,0) {$\YM$};
 \node at (0,-1.38) {$P=p_1+p_2$};
 \node[font=\large] at (3.4,0) {$\longrightarrow$};
 \begin{scope}[shift={(6.8,0)}]
  \foreach \y/\i/\j in {.94/1/6,0/2/5,-.94/3/4}{
    \draw[edge] (-1,0)--(-2.31,\y) node[left] {$\i$};
    \node[right] at (2.31,\y) {$\j$};
  }
  \node[leftv] at (-1,0) {$K$};
  \node at (0,-1.38) {$P=p_1+p_2+p_3$};
 \end{scope}
\end{tikzpicture}
\caption{\textsf{The exchange part of~\eqref{eq:sew-five} and its six-gluon counterpart.
All external momenta are incoming.
The internal leg enters the left vertex with momentum $-P$ and the right vertex with $P$.
Each $K$ carries the leading quartic correction.}}
\label{fig:sew}
\end{figure}

Let us work through the $123|456$ channel.
With $P=p_1+p_2+p_3=-(p_4+p_5+p_6)$, we introduce a test polarization $e$ for the virtual gluon.
The coefficient of $e$ at each vertex defines a current with the coupling and propagator stripped off,
\begin{align}
 e\cdot J_{2,123}&=K(f_1,f_2,f_3,(-P)\wedge e)\,,\nonumber\\
 e\cdot J_{2,456}&=K(f_4,f_5,f_6,P\wedge e)\,.
 \label{eq:sew-pair}
\end{align}
The first subscript gives the weight of the vertex.
Setting $e=P$ gives zero on both lines even when $P^2\ne0$.
Consequently, any longitudinal part of the propagator drops out.
Contracting the two free indices with the metric and inserting one propagator gives
\begin{equation}
 e_{22}(123)=J_{2,123}^{M}\frac{\eta_{MN}}{P^2}J_{2,456}^{N}\,,\qquad
 [E_{44}]_4=\zeta(2)^2\sum_{I=123,234,345} e_{22}(I)\,.
 \label{eq:sew-leading}
\end{equation}
We count each partition once, since exchanging the ends gives the same diagram.

For a numerical example, we take the following incoming momenta and polarizations, with six vanishing components understood,
\begin{equation}
 \begin{array}{c|rr}
 i & p_i & \epsilon_i \\ \hline
 1 & (3,3,0,0) & (0,0,1,0) \\
 2 & (3,-1,2,2) & (0,0,1,-1) \\
 3 & (-1,0,0,-1) & (0,1,0,0) \\
 4 & (-1,0,1,0) & (0,0,0,1) \\
 5 & (-1,0,-1,0) & (0,0,0,1) \\
 6 & (-3,-2,-2,-1) & (0,1,-1,0)
 \end{array}\,.
 \label{eq:six-data}
\end{equation}
All two- and three-particle invariants are nonzero.
For the $123|456$ channel, substituting the four coordinate vectors for $e$ in~\eqref{eq:sew-pair} and raising the index gives
\begin{align}
 P&=(5,2,2,1)\,,\qquad P^2=-16\,,\nonumber\\
 J_{2,123}&=(-120,72,-288,-168)\,,\qquad
 J_{2,456}=(48,8,104,16)\,.
 \label{eq:sew-components}
\end{align}
For example, taking $e=(1,0,0,0)$ gives $120$ and $-48$ in~\eqref{eq:sew-pair}, the negatives of the time components in~\eqref{eq:sew-components}.
The mostly plus metric gives $J_{2,123}\cdot J_{2,456}=-26\,304$.
Repeating the contraction for the other two channels gives
\begin{equation}
 \begin{array}{c|r|r|r}
 I\,|\,\bar I & P_I^2 & J_{2,I}\cdot J_{2,\bar I} & e_{22}(I)\\ \hline
 123\,|\,456 & -16 & -26\,304 & 1\,644\\
 234\,|\,561 &  10 & -2\,496 & -1\,248/5\\
 345\,|\,612 &  -8 &  2\,880 & -360
 \end{array}
 \,,\qquad \sum_I e_{22}(I)=\frac{5\,172}{5}\,.
 \label{eq:sew-channels}
\end{equation}
This exchange enters the amplitude with a plus sign.
When we solve for the new six-field interaction, we subtract it together with the single insertions, as in~\eqref{eq:sixtrees}.

\subsection{One associator for the two ends of the propagator}

The kinematic contraction in~\eqref{eq:sew-leading} leaves us with the product of two periods.
We can see how a single associator produces this product by following the letters of the word $01$.
By~\eqref{eq:period01}, $Z(01)=-\zeta(2)$, and the coefficient of $01$ in the quartic correction is $-K$.
The two minus signs at each end give the required positive coupling.

In the product of the two iterated integrals, the $0$ at either end must precede the $1$ at that same end.
The relative order of letters at opposite ends is free.
Of the four positions in the combined word, we can choose any two for the left vertex.
The remaining two go to the right vertex.
The six choices give just two words,
\begin{equation}
 \begin{array}{c|c|c}
 \text{Positions at the left vertex} & \text{Word} & \text{Multiplicity}\\ \hline
 (1,2),\ (3,4) & 0101 & 2\\
 (1,3),\ (1,4),\ (2,3),\ (2,4) & 0011 & 4
 \end{array}\,.
 \label{eq:sew-placements}
\end{equation}
For instance, choosing positions $(1,3)$ interleaves $\textcolor{MidnightBlue}{01}$ on the left with $\textcolor{BrickRed}{01}$ on the right to give $\textcolor{MidnightBlue}{0}\textcolor{BrickRed}{0}\textcolor{MidnightBlue}{1}\textcolor{BrickRed}{1}$.
The shuffle identity therefore gives
\begin{equation}
 Z(01)^2=2Z(0101)+4Z(0011)=\tfrac52\zeta(4)\,.
 \label{eq:quarticshuffle}
\end{equation}
Multiplying by the sum in~\eqref{eq:sew-channels} gives $[E_{44}]_4=2\,586\,\zeta(4)$.
Keeping only the concatenation $0101$ would give $Z(0101)=3\zeta(4)/4$ and hence just $3\,879\,\zeta(4)/5$ for the exchange.

The same counting works for any pair of currents.
We represent each letter by a matrix and read the word $w=w_1\cdots w_d$ from left to right.
With an initial row $\rho$ and a column $\mathbf R_I^M$ for each Lorentz component, the coefficient of $w$ and the full current are
\begin{equation}
 J_I^M[w]=\rho\,A_{w_1,I}\cdots A_{w_d,I}\,\mathbf R_I^M\,,\qquad
 J_I^M=\rho\,\Phi(\alpha' A_{0,I},\alpha' A_{1,I})\,\mathbf R_I^M\,.
 \label{eq:sew-single}
\end{equation}
Here, the second expression multiplies each coefficient by $(\alpha')^dZ(w)$ and sums over words.
We construct the matrices below.
A letter $b$ in the exchange can act on either current, just as it could act on either disk integral in~\eqref{eq:five-tensor}.
Its matrix is therefore
\begin{equation}
 \mathsf C_{b,I}=A_{b,I}\otimes\mathbf 1+\mathbf 1\otimes A_{b,\bar I}\,,\qquad b=0,1\,.
 \label{eq:sew-letters}
\end{equation}
Expanding a product of these matrices assigns a subset $S$ of the letter positions to the left vertex.
Writing $w|_S$ for the letters in those positions in their original order, the coefficient of $w$ in this channel is
\begin{equation}
 E_I[w]=\frac1{P_I^2}\sum_{S\subseteq\{1,\ldots,d\}}
 J_I[w|_S]\cdot J_{\bar I}[w|_{S^c}]\,.
 \label{eq:sew-subsets}
\end{equation}
At weight four, each current needs two letters, and only $01$ contributes.
For example, in $\mathsf C_{0,I}^2\mathsf C_{1,I}^2$, either $0$ and either $1$ can go to the left.
The four terms that survive the projection onto the currents all contain $A_{0,I}A_{1,I}\otimes A_{0,\bar I}A_{1,\bar I}$.
Since $J_I[01]=-J_{2,I}$, we obtain $E_I[0011]=4e_{22}(I)$.
For $0101$, only two assignments survive, giving $E_I[0101]=2e_{22}(I)$ as in~\eqref{eq:sew-placements}.
Summing over $w$ gives the complete exchange,
\begin{equation}
 E_{44}(U_4,U_4)=
 \sum_{I=123,234,345}(\rho\otimes\rho)\,
 \Phi(\alpha'\mathsf C_{0,I},\alpha'\mathsf C_{1,I})\,
 \frac{\eta_{MN}\,\mathbf R_I^M\otimes \mathbf R_{\bar I}^N}{P_I^2}\,.
 \label{eq:sew-associator}
\end{equation}
Equation~\eqref{eq:group} turns the associator in this expression into a product of two associators and recovers~\eqref{eq:exchange}.
At weight five, either vertex can supply the weight-three correction.
Writing $J_{3,I}$ for the current with $(\alpha')^3\zeta(3)$ removed, we find
\begin{equation}
 [E_{44}]_5=\zeta(2)\zeta(3)\sum_I
 \frac{J_{2,I}\cdot J_{3,\bar I}+J_{3,I}\cdot J_{2,\bar I}}{P_I^2}\,.
 \label{eq:sew-next}
\end{equation}
For the same external waves, the sum is $172\,752/5$.

\subsection{Constructing the current to all orders}\label{sec:quartic-current}

It remains to construct the two matrices $A_{0,I}$ and $A_{1,I}$ for a single end of the propagator.
Their task is to reproduce the quartic vertex for every word, including its dependence on the virtual momentum.

\paragraph{The off-shell vertex:}
We write $V_a$ for the four-gluon vertex of~\eqref{eq:lower-density} with $(\alpha')^a\zeta(a)$ removed at weights $a=2,3,4$.
The coefficient of the virtual polarization in $V_a$ is $J_{a,I}$.
We have already used $V_2=K$ in~\eqref{eq:sew-pair}.
The off-shell expressions for $V_3$ and $V_4$ appear in~\eqref{eq:six-vthree} and~\eqref{eq:six-vfour}.

At higher weights, we need a prescription for continuing the function $h(s,t)$ in~\eqref{eq:h} off shell.
Let us label the four incoming momenta at one vertex by $p_1,\ldots,p_4$, with $p_4=-P_I$, and write
\begin{equation}
 u_i=-2p_i\cdot p_{i+1}\,,\qquad
 S=\tfrac12(u_1+u_3)\,,\qquad T=\tfrac12(u_2+u_4)\,,
 \label{eq:quarticvars}
\end{equation}
with labels cyclic modulo four.
On shell, $u_1=u_3=s$ and $u_2=u_4=t$.
Off shell, the opposite pairs can differ, and the choice of continuation fixes the regular part of the exchange in Figure~\ref{fig:exchange}.

For example, at weight five, the symmetric pair $(s^2t+st^2)K$ continues to $(u_1u_3T+u_2u_4S)K$.
More generally, in the terms $s^it^jK$ with $i+j\geq3$, we keep those with $i\geq2$ and make the replacement
\begin{equation}
 s^it^jK\ \longmapsto\
 K\,\frac{u_1u_3 S^{i-2}T^j+u_2u_4 T^{i-2}S^j}
              {1+\mathbf1_{j\geq2}}\,.
 \label{eq:quarticlift}
\end{equation}
By symmetry of $h$, keeping one monomial suffices to recover its partner.
When both exponents are at least two, both monomials survive and the denominator prevents double counting.

\paragraph{Reading the words:}
For a word beginning with $0$ and containing $i+1$ zeros and $j+1$ ones,~\eqref{eq:fourmat} gives $(-s)^{i+1}(-t)^{j+1}$ in $V$.
Forming $h=(1-V)/(st)$ leaves $(-1)^{i+j+3}s^it^j$ before multiplication by the period.
Words beginning with $1$ vanish under the final projection, and words consisting entirely of zeros have zero period at positive weight.

Through weight four, the coefficient of $s^{w-2}$ in $[h]_w$ is $\zeta(w)$ by~\eqref{eq:log}.
Thus, we can keep just this coefficient and replace $s^{w-2}K$ by $V_w$.
For example, at weight three, $001$ and $010$ each give $V_3$, while $011$ gives zero.
The sum is $[Z(001)+Z(010)]V_3=\zeta(3)V_3$.
In Section~\ref{sec:five-lift}, we used $s=t=-1$ to extract the coefficient of $(s+t)K$ and obtained $1/2$ from each word.
The two prescriptions agree after the period sum.

At weight four, the word $0011$ alone gives $-stK$.
We can see why the prescription discards it at a single vertex by considering a general contact at this weight.
With $W=STK$, an off-shell lift is
\begin{equation}
 \big[a(s^2+t^2)+b\,st\big]K
 \ \longmapsto\ aV_4+\big(b-\tfrac14 a\big)W\,.
 \label{eq:quartic-section}
\end{equation}
Indeed, $V_4$ reduces to $(s^2+t^2+st/4)K$ by~\eqref{eq:six-vfour}.
For the disk, $b=a/4$, so only $aV_4$ remains.
By~\eqref{eq:group}, we can make this simplification independently at each end of the propagator, since the sum over shuffles multiplies the two period sums.
In the exchange, the word $0011$ still contributes through the four ways of sending $01$ to each end in~\eqref{eq:sew-placements}.

\paragraph{Two finite matrices:}
To implement~\eqref{eq:quarticlift}, we need to remember only the first few zeros and ones.
The first three zeros account for the power stripped off in forming $h$ and the two powers replaced by $u_1u_3$.
Each further zero supplies $S$.
The first one accounts for the other power stripped off in $h$, and each further one supplies $T$.
By the third one, we know whether to divide by two.

We use one copy of the following construction for each term in the numerator of~\eqref{eq:quarticlift}, with parameters
\begin{equation}
 (x,y,A)=(S,T,u_1u_3)\,,\qquad (T,S,u_2u_4)\,.
\end{equation}
Each copy has a start state $(0,0)$ and 16 states $(a,b)$ with $1\leq a\leq4$ and $0\leq b\leq3$.
The row $\rho$ in~\eqref{eq:sew-single} has a one at each start and zeros elsewhere.
The following transitions give the only nonzero entries of the two matrices, with the factors evaluated before the step,
\begin{equation}
 \begin{array}{c|c|c|c}
 \text{Letter}&\text{New state}&\text{Factor}&\text{Condition}\\ \hline
 0&(\min(a+1,4),b)&-1&a<3\\
 0&(\min(a+1,4),b)&-x&a\geq3\\
 1&(a,1)&-1&a>0\,,\ b=0\\
 1&(a,\min(b+1,3))&-y&b>0
 \end{array}\,.
 \label{eq:sew-transitions}
\end{equation}
At the end of the word, the state selects a four-gluon vertex,
\begin{equation}
 \mathbf R_{ab}=
 \begin{cases}
 -V_{a+1} & 1\leq a\leq3\,,\ b=1\ \text{in the first copy}\,,\\
 -A K/(1+\mathbf1_{b=3}) & a=4\,,\ b\geq1\ \text{or}\ a=3\,,\ b\geq2\,,\\
 0 & \text{otherwise}\,.
 \end{cases}
 \label{eq:states}
\end{equation}
The coefficient of the virtual polarization in each entry gives the column $\mathbf R_I^M$ in~\eqref{eq:sew-single}.
For instance, $01$ takes each copy from $(0,0)$ through $(1,0)$ to $(1,1)$ with total factor $+1$.
Only the first copy contributes there, giving $-V_2=-K$ as required.
For $00011$, both copies reach $(3,2)$ with factor $-y$, so together they give $(u_1u_3T+u_2u_4S)K$.

The two copies give 34 states for a current and hence $34^2$ states per channel in~\eqref{eq:sew-associator}, independent of the derivative order.
For~\eqref{eq:six-data}, we checked all 511 words through length eight, including the empty word, against the direct sum over subsets in~\eqref{eq:sew-subsets}.
Before the off-shell substitution, we also checked all 70 scalar monomials at weights four through eight against the product of the two gamma expansions.
The accompanying note combines this exchange with the single insertions to evaluate the weight-six contact for the same waves.

\subsection{Changing the ordering of derivatives}

In the exchange we have just computed, every covariant derivative acts on a single wave and supplies an ordinary momentum.
The order of the derivatives first matters when the connection in one of them emits a fifth gluon.
Let us see how changing this order shifts the five-point subtraction.
In one slot, we write the momentum dependence of a product of pair factors as $\prod_{r=1}^d y_r(p)$ with $y_r=c_r+L_r\cdot p$.
An insertion of a gluon $(q,e)$ from the connection is given, for one choice of commutator sign, by the upper right entry of the ordered product of
\begin{equation}
 \begin{pmatrix}
 y_r(p+q)&L_r\cdot e\\
 0&y_r(p)
 \end{pmatrix}\,.
 \label{eq:upper}
\end{equation}
Weyl ordering averages over all permutations of these factors on the affected slot.
For two factors, the upper right entry is $y_1(p+q)(L_2\cdot e)+(L_1\cdot e)y_2(p)$.
Subtracting the average of the two orders removes all dependence on $p$ and leaves half the commutator,
\begin{align}
 &\tfrac12\big[(L_1\cdot q)(L_2\cdot e)-(L_1\cdot e)(L_2\cdot q)\big]
 =\tfrac12 L_1\cdot f_q\cdot L_2\,,\qquad f_q=q\wedge e\,.\nonumber
\intertext{The extra gluon thus enters through a field strength.
For any number of factors, we expand $y_r(p+q)=y_r(p)+L_r\cdot q$ and let $B$ collect the factors that supply either the insertion or a shift.
In the ordered product, $m=\max B$ supplies the insertion, whereas in the average, each member of $B$ supplies it with probability $1/|B|$.
The difference is}
 &\sum_{|B|\geq2}\frac{\prod_{r\notin B}y_r(p)}{|B|}
 \sum_{j\in B\setminus\{m\}}
 (L_j\cdot f_q\cdot L_m)
 \prod_{r\in B\setminus\{j,m\}}(L_r\cdot q)\,.
 \label{eq:transfer}
\end{align}
Multiplication by $K$ and the sum over signed adjacent placements give a five-curvature symbol.
Thus, the change of the single quartic insertion can be subtracted directly from the quintic vertex.

For the gluon and four scalars in~\eqref{eq:fiveevent}, let us change from Weyl ordering to the dihedral average of the order $u_1,u_3,u_2,u_4$.
At weight six, the shifts in the coefficients of $(\zeta(6),\zeta(3)^2)$ cancel,
\begin{equation}
 \delta[B_{54}U_4]_6=(-1071/128,\,21/4)=-\delta[m_5U_5]_6\,.
\end{equation}
The accompanying note uses Weyl ordering for both interactions.

\section{Interactions through order \texorpdfstring{$\alpha'^5$}{five}}\label{sec:vertices}

At order $(\alpha')^5$, the non-Abelian DBI action contains four types of interaction, $D^6F^4$, $D^4F^5$, $D^2F^6$, and $F^7$.
Each additional field strength takes the place of two derivatives.
Starting with the known four-point result, we will determine the other three interactions in turn and collect them in~\eqref{eq:vertices-action}.
We evaluate~\eqref{eq:trees} by subtracting the amplitudes of the lower action directly from the disk amplitudes.
The four- and five-field results of~\cite{Chandia:2003sh,Barreiro:2005hv} fix the same on-shell amplitudes.
To compare the quintic contacts, one must first match the off-shell continuation of the quartic vertex.

Let us return to the gluon and four transverse scalars of Section~\ref{sec:five-subtraction}.
At weight three, the subtraction in~\eqref{eq:five-breakdown} left an $F^5$ contact.
At weight five, the same subtraction leaves four additional powers of momentum.
We will determine how these momenta contract with the five field strengths and follow the resulting vertex into the six-point subtraction.

\subsection{The five-point subtraction at weight five}

\paragraph{The disk:}
The four-gluon result in~\eqref{eq:h} contains two periods at weight five.
In each row of the calculation, we keep their coefficients separate and write
\begin{equation}
 [a,b]_5=a\,\zeta(5)+b\,\zeta(2)\zeta(3)\,.
 \label{eq:vertices-periods}
\end{equation}
In~\eqref{eq:five-transfer}, the weight five can come entirely from either integration or be shared between them.
If $\mathbf u$ denotes the column multiplying $V$, then
\begin{equation}
 \left[\mathbf u V\right]_5
 =[\mathbf u]_5+\mathbf e_1[V]_5
 +[\mathbf u]_2[V]_3+[\mathbf u]_3[V]_2\,.
 \label{eq:five-weight-five-factors}
\end{equation}
The last two terms are new compared with~\eqref{eq:five-disk-orders}.
Both contribute to the second column.
For the external waves in~\eqref{eq:fiveevent}, the four-point boundary values are $[V]_2=-5\zeta(2)/2$ and $[V]_3=35\zeta(3)/4$.
Subtracting their contributions from~\eqref{eq:five-disk-orders} gives $[\mathbf u]_2=\zeta(2)(21/2,12)^{\mathsf T}$ and $[\mathbf u]_3=\zeta(3)(-189/4,-72)^{\mathsf T}$.
The two cross terms therefore sum to $\zeta(2)\zeta(3)(210,285)^{\mathsf T}$.
Including the weight-five words in each associator gives
\begin{align}
 [F_{(2,3)}]_5&=[-10\,941/8,367]_5\,,\qquad
 [F_{(3,2)}]_5=[-2\,250,582]_5\,,\nonumber\\
 [\cA_5^{\disk}]_5
 &=-\tfrac{18}{5}[F_{(2,3)}]_5+[F_{(3,2)}]_5
 =[53\,469/20,-3\,696/5]_5\,.
 \label{eq:five-weight-five-disk}
\end{align}
Here, $Y=-18/5$ and $Y'=1$ as in Section~\ref{sec:five-subtraction}.

\paragraph{The quartic insertion:}
At five points, the only string correction we need to subtract at this order is $D^6F^4$.
We use the continuation of the four-gluon vertex in~\eqref{eq:quarticlift}.
With $u_i$, $S$, and $T$ as in~\eqref{eq:quarticvars}, we set $A=u_1u_3$ and $B=u_2u_4$ and write the quartic symbol as
\begin{equation}
 \mathcal H_4=h_5 K(f_1,f_2,f_3,f_4)\,,\qquad
 h_5=[AS+BT+2AT+2BS,-AT-BS]_5\,.
 \label{eq:vertices-h4}
\end{equation}
On shell, $A=s^2$ and $B=t^2$, so the two entries reduce to $(s+t)(s^2+st+t^2)$ and $-st(s+t)$ in~\eqref{eq:h}.

To turn a symbol with $r$ curvatures into an interaction, we use the map $\mathcal W_r$.
As in Section~\ref{sec:five-subtraction}, we replace each $f_i$ by $-\ii F_i$ and each explicit $p_i$ by $-\ii D_i$ acting on that curvature.
We use Weyl ordering for the derivatives on each curvature, multiply the color matrices in the order $1\cdots r$, and take $r^{-1}\operatorname{Re}\Tr_c$.
The change from the ordering in~\eqref{eq:order} fixes which higher vertices to include in every subsequent subtraction.
In the leading vertex, the $r$ cyclic placements cancel the factor $1/r$.
Taking the real part pairs the two orientations.
Thus, $m_r\mathcal W_r$ averages the symbol over the $2r$ dihedral images, counting repetitions and multiplying each reflection by $(-1)^r$.

Let us follow the pair $12$ through $U_{4,5}=\mathcal W_4\mathcal H_4$.
For brevity, we write $h_5(q)=h_5(q,p_3,p_4,p_5)$ and $K_i=K(f_i,f_3,f_4,f_5)$.
The exchange and the direct emission from the field strength in~\eqref{eq:sew-five} both carry $h_5(P)$, where $P=p_1+p_2$.
The connection in a derivative can supply leg 1 or leg 2.
If it supplies leg 1, the other derivative in a twice differentiated slot acts either on leg 2 or on the pair.
Weyl ordering gives these two possibilities equal weight.
Since $h_5(q)$ is at most quadratic in $q$, the average amounts to evaluating its gradient at the midpoint.
Including both placements, the contribution of the pair is
\begin{equation}
 h_5(P)R_{12}
 +K_2\,\epsilon_1\cdot\partial_q h_5\big|_{q=(P+p_2)/2}
 -K_1\,\epsilon_2\cdot\partial_q h_5\big|_{q=(P+p_1)/2}\,.
 \label{eq:five-weight-five-pair}
\end{equation}
For our waves, $h_5(P)=[9/4,-9/4]_5$ multiplies the two numbers $36/5$ and $6$ in~\eqref{eq:sew-five}.
The connection gives $21[-27,9/2]_5$ since $K_2=21$ and $K_1=0$.

We can now extend the calculation in~\eqref{eq:five-breakdown} to weight five.
The three middle rows collect the contributions from all five adjacent pairs,
\begin{equation}
 \begin{array}{@{}l@{\qquad}r@{\qquad}r@{}}
 \toprule
 \text{Contribution} & \zeta(5) & \zeta(2)\zeta(3)\\
 \midrule
 \text{Disk} & 53\,469/20 & -3\,696/5\\
 \midrule
 \text{Exchange} & 61\,677/10 & -8\,856/5\\
 \text{Nonlinear part of }F & -1\,773/2 & 477/2\\
 \text{Connection in }D & -3\,465/2 & 693/2\\
 \midrule
 \text{Five-field contact} & -3\,501/4 & 447\\
 \bottomrule
 \end{array}\,.
 \label{eq:five-weight-five-rows}
\end{equation}
The middle three rows sum to $B_{54}U_{4,5}=[35\,487/10,-5\,931/5]_5$.
Subtracting this pair from the disk gives the last row, $[C_5]_5$.

\subsection{From the contact to the five-field interaction}

The last row of~\eqref{eq:five-weight-five-rows} measures one linear combination of couplings.
To separate them, we keep the momenta and polarizations arbitrary, just as we did for the six couplings in~\eqref{eq:five-couplings}.
Of the nine powers of momentum in $[C_5]_5$, five supply the linearized field strengths.
The other four can form two Mandelstam invariants multiplying a Lorentz trace structure $T_a$.
We also allow two momenta to contract with a curvature and the other two to form a Mandelstam invariant.

With $s_{ij}=-2p_i\cdot p_j$ and $s_i=s_{i,i+1}$ cyclically modulo five, the latter contractions use
\begin{equation}
 P_{ij}=(p_i\cdot f_1\cdot p_j)\,K(f_2,f_3,f_4,f_5)\,.
 \label{eq:chain-five}
\end{equation}
The following ansatz suffices for the disk contact in our field variables,
\begin{equation}
 \mathcal H_5=\sum_{\mathrm{cyc}}\Pi\left(
 \sum_{r=0}^2\sum_{a=1}^{22} c_{ra}\,s_1s_{1+r}T_a
 +\sum_{b=1}^3\sum_{l=1}^5 d_{bl}\,s_l P_{I_b}\right)\,.
 \label{eq:vertices-h5}
\end{equation}
Here, $I_1=(2,3)$, $I_2=(2,4)$, and $I_3=(3,4)$.
The map $\Pi$ specifies the derivative assignment below and acts as the identity on shell.
We sum the five rotations without division.
Table~\ref{tab:five-symbols} gives the ordering of the contractions.
For the first block, holding 1 fixed leaves $4!$ orders, and reversal pairs them into twelve choices.
For the second block, a pair fixes the complementary triple, giving $\binom52=10$ choices.

\begin{table}[htbp]
 \centering
 \begin{tabular}{@{}lll@{}}
 \toprule
 Coefficient & Contraction & Ordering within each block\\
 \midrule
 $c_{ra}\,,\ 1\leq a\leq12$ & $\tr(f_1 f_i f_j f_k f_l)$ & $(i,j,k,l)$ with $i<l$\\
 $c_{ra}\,,\ 13\leq a\leq22$ & $\tr(f_i f_j)\tr(f_k f_l f_m)$ & $(i,j)$ with $i<j$ and $k<l<m$\\
 $d_{bl}\,,\ 1\leq l\leq5$ & $P_{I_b}$ & $I_b=(2,3),(2,4),(3,4)$\\
 \bottomrule
 \end{tabular}
 \caption{\textsf{The five-field contractions in~\eqref{eq:vertices-h5}.
 Each curvature label occurs once.
 The first two blocks list $T_a$ in lexicographic order within each block.}}
 \label{tab:five-symbols}
\end{table}

\paragraph{Solving for the coefficients:}
There are $3\times22=66$ trace sums and $3\times5=15$ chain sums.
Each gives a column when we expand it in monomials in the scalar products.
For the five momenta, we use the adjacent invariants $s_i$.
We write $z_{ij}=\epsilon_i\cdot p_j$ and $e_{ij}=\epsilon_i\cdot\epsilon_j$.
Transversality sets $z_{ii}=0$, and momentum conservation eliminates $z_{i,i-1}$.
This leaves fifteen mixed products $z_{ij}$ and ten polarization pairs $e_{ij}$ with $i<j$.
We expand the contact in the same monomials, keeping the two periods separate.
The resulting two linear systems share a matrix with 81 columns and rank 76.
The trace sums and the ten chains with $b=1,2$ form a basis, so we set $d_{3l}=0$ for all $l$.

Let us extract one coupling explicitly.
With $\Delta=\prod_{i=1}^5 s_i$, we clear the poles on both sides of~\eqref{eq:fivecontact} and compare the coefficients of
\begin{equation}
 \Delta\,s_1^2s_3\,z_{25}z_{45}z_{52}e_{13}\,.
 \label{eq:weight-five-monomial}
\end{equation}
Expanding the wedges in~\eqref{eq:vertices-h5} gives $c_{0,6}+d_{3,2}-d_{3,5}$ for this coefficient.
Only $c_{0,6}$ remains in our basis, multiplying the cyclic sum of $s_1^2\tr(f_1 f_2 f_5 f_4 f_3)$.
On the amplitude side, the disk gives zero.
The three terms in the quartic insertion give
\begin{equation}
 c_{0,6}=0-\underbrace{[-12,4]_5}_{\text{exchange}}
           -\underbrace{[16,-4]_5}_{\text{nonlinear }F}
           -\underbrace{[18,-2]_5}_{\text{connection}}
         =[-22,2]_5\,.
 \label{eq:weight-five-pivot}
\end{equation}
Solving the remaining rows gives a cyclic representative that is odd under reflection on shell.
Imposing the signed reflection average on every column at the outset would give rank 48.
We compare this with the full space of contacts in Section~\ref{sec:weight-check}.
Our choice fixes the representative before we distribute the derivatives.

Let us check the solution on the waves in~\eqref{eq:fiveevent}.
For instance, $T_1=-3/8$ and $\sum_i s_i^2=45/2$, so the first column has value $-135/16$.
It contributes $(-135/16)[38,-18]_5$.
The trace and chain sums together give
\begin{equation}
 \underbrace{[-2\,115/4,-873/40]_5}_{\text{traces}}
 +\underbrace{[-693/2,18\,753/40]_5}_{\text{chains}}
 =[-3\,501/4,447]_5\,,
\end{equation}
in agreement with~\eqref{eq:five-weight-five-rows}.

\paragraph{Distributing the derivatives:}
For example, $c_{01}=[38,-18]_5$ multiplies $s_1^2T_1$.
We use the on-shell identity
\begin{equation}
 s_1^2T_1=-s_1(s_{13}+s_{14}+s_{15})T_1
 \label{eq:pi-example}
\end{equation}
to put derivatives on three different curvatures without changing the five-gluon amplitude.
In general, $\Pi$ replaces one factor $s_i$ in $s_i^2$ and the factor $s_i$ in $s_iP_{i,i+1}$ by $-\sum_{j\ne i,i+1}s_{ij}$.
It leaves the other monomials unchanged.
Each term in~\eqref{eq:vertices-h5} then differentiates at least three curvatures.

To test the effect of the derivative assignment, we add the following expression to the coefficient of $\zeta(5)$ inside the parentheses in~\eqref{eq:vertices-h5},
\begin{align}
 \Delta_5 &=(s_2-s_4-s_5)P_{23}+(s_1+s_2-s_4)P_{24}+s_1 P_{34}\nonumber\\
          &=s_{14}P_{23}-s_{13}P_{24}+s_{12}P_{34}=0\,,\qquad\text{on shell}\,.
 \label{eq:quintic-zero}
\end{align}
Five-point momentum conservation gives the second line, and the final equality follows by contracting $p_1\wedge f_1=0$ with $p_2$, $p_3$, and $p_4$.
To form the interaction, we apply $\Pi$ to the first line before the cyclic sum.
It acts on $s_2P_{23}$ and leaves $s_2P_{24}$ alone.

\subsection{The six-point subtraction}

At six points, the quartic can emit two extra gluons and the quintic can emit one.
We also encounter the exchange computed in Section~\ref{sec:example}.
Since the first correction has weight two, the only way to distribute weight five between two corrected vertices is $2+3$.
The two ends of the propagator therefore carry the quartic vertices of $\zeta(2)\mathcal W_4 K$ and $4\zeta(3)L_3$~\cite{Koerber:2002zb,Sevrin:2003vs}.
Taking the weight-five part of~\eqref{eq:firsttrees} gives
\begin{equation}
 [C_6]_5=[\cA_6^{\disk}]_5-B_{64}U_{4,5}-B_{65}U_{5,5}-[E_{44}]_5\,,
 \qquad U_{5,5}=\mathcal W_5\mathcal H_5\,.
 \label{eq:weight-five-six}
\end{equation}
The exchange carries the period $\zeta(2)\zeta(3)$ and therefore affects only the second column.

\paragraph{Six transverse scalars:}
Let us take the incoming momenta
\begin{equation}
 p_{1,2}=(5,0,0,\pm5)\,,\qquad
 p_{3,4}=(-2,\pm2,0,0)\,,\qquad
 p_{5,6}=(-3,0,\pm3,0)\,,
 \label{eq:six-scalar-event}
\end{equation}
and the polarizations $AABCCB$, where $A$, $B$, and $C$ are mutually orthogonal unit vectors transverse to these momenta.
Table~\ref{tab:six-subtraction} gives each term in~\eqref{eq:weight-five-six} with its amplitude sign.

\begin{table}[htbp]
 \centering
 \begin{tabular}{@{}lrr@{}}
 \toprule
 Ordered contribution & $\zeta(5)$ & $\zeta(2)\zeta(3)$\\
 \midrule
 Disk & $-181\,073\,104$ & $-299\,327\,840/3$\\
 \midrule
 Quartic insertion $B_{64}U_{4,5}$ & $-39\,353\,104$ & $-123\,131\,840/3$\\
 Quintic insertion $B_{65}U_{5,5}$ & $-174\,768\,000$ & $-46\,699\,360$\\
 Mixed exchange $[E_{44}]_5$ & $0$ & $-3\,168\,000$\\
 \midrule
 Six-field contact $[C_6]_5$ & $33\,048\,000$ & $-8\,864\,640$\\
 \midrule
 \quad Commutator terms $\mathcal H_6$ & $33\,048\,000$ & $-19\,261\,440$\\
 \quad Additional term $\mathcal G_6$ & $0$ & $10\,396\,800$\\
 \bottomrule
 \end{tabular}
 \caption{\textsf{Six scalars in the order $AABCCB$ with momenta~\eqref{eq:six-scalar-event}.
 Subtracting the quartic and quintic insertions and the mixed exchange from the disk gives the six-field contact.
 The two indented rows add up to that contact.}}
 \label{tab:six-subtraction}
\end{table}

\paragraph{The disk and the single insertions:}
The first row follows from the same multiplication as in~\eqref{eq:five-weight-five-disk}.
There are now six orderings of legs $2,3,4$ between $1$ and $5,6$.
In lexicographic order, their Yang--Mills amplitudes are $(-1/12,1/12,1/285,2/19,-1/15,0)$.
For example, the first term in the sum is $(-1/12)[2\,962\,406\,208,1\,546\,905\,472]_5$, with the pair obtained from~\eqref{eq:stages}.

For one insertion of an $r$-field interaction, we cut the cyclic sequence of $n$ legs at $r$ of its $n$ gaps.
Each of the $\binom nr$ choices assigns a nonempty consecutive word to every curvature, up to cyclic rotation.
We evaluate each slot using~\eqref{eq:slots} with the Yang--Mills currents, including the commutators in both $F$ and $D$.
For the quartic vertex, we can put three legs in one slot, as in $123|4|5|6$, or two legs in each of two slots, as in $12|34|5|6$.
The corresponding contributions to Table~\ref{tab:six-subtraction} are
\begin{equation}
 B_{64}U_{4,5}=
 \underbrace{[-26\,418\,352,-110\,670\,272/3]_5}_{\text{6 choices of a triple}}
 +\underbrace{[-12\,934\,752,-4\,153\,856]_5}_{\text{9 choices of two pairs}}\,.
 \label{eq:six-cuts}
\end{equation}
For the quintic vertex, we choose one adjacent pair in six ways.
For instance, $1|2|34|5|6$ gives $[-73\,368\,000,-27\,277\,920]_5$.

The quintic row lets us test the effect of the change in~\eqref{eq:quintic-zero}.
Although $\Delta_5$ vanishes for five free waves, a sixth leg can enter through the connection in a covariant derivative.
The pairs $23$ and $61$ contribute $86\,400$ and $14\,400$ to the first column, respectively.
The quintic entry increases by $100\,800$ to $-174\,667\,200$, so the six-field contact must decrease by $100\,800$ to keep the disk amplitude fixed.
In what follows, we use the original quintic vertex.

\paragraph{The mixed exchange:}
For $123|456$, the repeated scalar flavors on each side leave both currents along $B$.
In the notation of~\eqref{eq:sew-next}, we find
\begin{align}
 J_{2,123}&=-800B\,,& J_{2,456}&=-864B\,,\nonumber\\
 J_{3,123}&=-64\,000B\,,& J_{3,456}&=-41\,472B\,.
\end{align}
Dividing the two cross contractions by $P_{123}^2=-60$ gives $-552\,960$ and $-921\,600$.
For $234|561$, the three flavors on each side are distinct and the currents vanish.
The two assignments for $345|612$ give $-1\,209\,600$ and $-483\,840$.
Together these give $-3\,168\,000$ in the second column of Table~\ref{tab:six-subtraction}.

\subsection{Determining the six-field interaction}

We now know the contact for one set of waves.
To reconstruct $D^2F^6$, we need to separate the possible contractions of six curvatures and two momenta.
A useful distinction comes from expanding about a covariantly constant Cartan background.
A differentiated curvature vanishes on this background, as does a commutator of two curvatures.
Terms with two differentiated curvatures and a commutator of two others start at cubic order in fluctuations.
Let us first determine how much of the contact we can account for with these terms.

\paragraph{Counting the commutators:}
The two momenta either contract with one another or end a chain of curvatures.
We write $M(w)=f_{w_1}\cdots f_{w_m}$ for an ordered list $w$, with $M(\varnothing)=1$.
A general contraction is
\begin{equation}
 W(i,w,j,L_1,\ldots,L_h)
   =(p_i\cdot M(w)\cdot p_j)\prod_{b=1}^{h}\tr M(L_b)\,,
 \label{eq:vertices-w}
\end{equation}
where the lists $w,L_1,\ldots,L_h$ together use each of the six curvature labels once.
We take $i\ne j$ by momentum conservation.
Transversality kills a chain beginning with $i$ or ending with $j$.
To make a commutator, we interchange the Lorentz assignments of two cyclically adjacent slots distinct from $i,j$ while keeping the color order fixed.
We then subtract the permuted contraction from the original one.

After cyclicity and reversal of the Lorentz traces and the dihedral average of the color word, we obtain $1\,633$ candidate contractions and $1\,783$ differences up to sign and scale.
A single contraction can contribute several differences since there can be several eligible adjacent pairs.
Expanding each contraction in independent scalar products gives a column of a matrix $M_{\mathrm{all}}$.
The corresponding matrix of differences will be denoted by $M_{\mathrm{diff}}$.
We find
\begin{equation}
 \rank M_{\mathrm{all}}=378\,,\qquad \rank M_{\mathrm{diff}}=358\,.
 \label{eq:vertices-ranks}
\end{equation}
Requiring the two derivatives to act on distinct curvatures and taking a commutator of two other, adjacent curvatures therefore excludes twenty independent on-shell directions.
The distinction matters because eliminating $i=j$ by momentum conservation can move a derivative onto the commutator.
To choose a basis, we sort the differences first by the length of the open chain and then by the number of Lorentz traces.
The accompanying six-field table~\cite{Jejjala:2026dbidata} fixes the order within each block.
We retain successive independent columns of $M_{\mathrm{diff}}$ and write
\begin{equation}
 \mathcal H_6=\sum_{r=1}^{358}[a_r,b_r]_5\,(1-\tau_r)W_r\,.
 \label{eq:vertices-h6}
\end{equation}
Here, $\tau_r$ exchanges the two adjacent undifferentiated slots in the $r$th difference.

\paragraph{The component outside this subspace:}
Only the coefficient of $\zeta(2)\zeta(3)$ needs a term outside the span of the differences.
The weight-three interaction $L_3$ in~\eqref{eq:lthree} already contains the required two derivatives.
We insert two undifferentiated curvatures into its Lorentz contractions and retain both antisymmetrizations.

Let us start with the four-curvature chain
\begin{equation}
 U_{abcd}=p_b\cdot f_c f_a f_d f_b\cdot(p_c+p_d)\,.
\end{equation}
There are five gaps, including the two ends, in the ordered product $f_c f_a f_d f_b$.
Let $I_{uv} U_{abcd}$ be the sum of the five chains obtained by inserting $f_u f_v+f_v f_u$ in one gap at a time.
In the color word, the two additional curvatures can sit together on either side of the first commutator, or one on each side.
For a cyclic ordering $(i,j,h,l,m,n)$, the three assignments are
\begin{equation}
 \mathcal P(i,j,h,l,m,n)=
 \{(i,j,h,l,m,n),(i,j,m,n,h,l),(i,j,l,m,h,n)\}\,.
 \label{eq:metric-placements}
\end{equation}
With $\operatorname{Alt}_{ab}=1-(ab)$, we define the insertion with unit weight for each placement,
\begin{equation}
 \mathcal I_6=\sum_{(i,j,h,l,m,n)\in\mathrm{cyc}(123456)}
 \ \sum_{(a,b,c,d,u,v)\in\mathcal P(i,j,h,l,m,n)}
 \operatorname{Alt}_{ab}\operatorname{Alt}_{cd}\,I_{uv}U_{abcd}\,.
 \label{eq:vertices-insertion}
\end{equation}

\paragraph{Fixing the normalization:}
We can isolate the coefficient of $\mathcal I_6$ before solving for any of the 358 pairs in~\eqref{eq:vertices-h6}.
At six points, we eliminate $z_{i,i+3}$ by momentum conservation and use $q_i=p_i\cdot p_{i+1}$ and $t_i=(p_i+p_{i+1}+p_{i+2})^2/2$, with $t_{i+3}=t_i$.
Each of the following monomials contains two polarization pairs and two mixed products, leaving degree three in $q_i$ and $t_i$.
Writing $g_6=m_6\mathcal W_6\mathcal I_6$, we find
\begin{equation}
 \begin{array}{@{}c@{\quad}l@{\qquad}r@{\qquad}r@{\qquad}r@{}}
 &\text{Monomial}&\multicolumn{2}{c}{[C_6]_5}&g_6\\
 \cmidrule(lr){3-4}
 &&\zeta(5)&\zeta(2)\zeta(3)&\\ \midrule
 1&q_1q_3t_3\,z_{15}z_{53}e_{23}e_{46}&16&-48&0\\
 2&q_1^2q_3\,z_{45}z_{53}e_{16}e_{23}&224&-704/5&0\\
 3&q_1q_3t_3\,z_{53}z_{65}e_{14}e_{23}&208&-784/5&-4
 \end{array}\,.
 \label{eq:six-projection}
\end{equation}
For example, to obtain the first row, we keep the coefficient of $z_{15}z_{53}e_{23}e_{46}$ in~\eqref{eq:weight-five-six}.
Taking one forward difference of unit step in each of $q_1$, $q_3$, and $t_3$ annihilates every cubic monomial except $q_1q_3t_3$ and sends this one to unity.
For row 2, we take two differences in $q_1$ and one in $q_3$, dividing by $2!$.

Expanding the wedges in~\eqref{eq:vertices-w}, we find that row 2 minus rows 1 and 3 vanishes on every column of $M_{\mathrm{diff}}$.
The same combination gives $[0,64]_5$ on the contact and $4$ on $g_6$.
Thus, the extra column is independent and its coefficient is $[0,64/4]_5=[0,16]_5$,
\begin{equation}
 \rank[\,M_{\mathrm{diff}}\mid g_6\,]=359\,,\qquad
 \mathcal G_6=16\,\mathcal I_6\,.
 \label{eq:vertices-g}
\end{equation}
Adding any combination of the differences to $\mathcal I_6$ leaves this projection unchanged.

If we also allow both derivatives to act on one curvature outside the commutator, the rank increases from 358 to 365~\cite{Jejjala:2026dbidata}.
This larger space already contains $g_6$.
Indeed, in each placement in~\eqref{eq:vertices-insertion}, we can replace $p_c+p_d$ by $-(p_a+p_b+p_u+p_v)$ before antisymmetrizing.
The slots $c,d$ are then adjacent and undifferentiated, while the term with $-p_b$ puts both derivatives on slot $b$.
This identity concerns the leading six-gluon vertex.
We keep~\eqref{eq:vertices-insertion} for the seven-gluon subtraction.

The 358 differences together with $g_6$ span 359 of the 378 directions in~\eqref{eq:vertices-ranks}.
Fitting the contact in this space determines a candidate interaction.
In Section~\ref{sec:weight-check}, we test the full polynomial difference between the two amplitudes to exclude contributions along the remaining 19 directions.

\paragraph{The open string metric:}
The normalization in~\eqref{eq:vertices-g} has a straightforward interpretation.
For a constant Abelian field, the symmetric part of $(\eta+\ell F)^{-1}$ gives the inverse open string metric~\cite{Seiberg:1999vs}.
Its first correction is $\ell^2 F^M{}_{P}F^{PN}$.
Inserting this correction into each of the five inverse metrics of $L_3$ in~\eqref{eq:lthree} gives the five gaps in the Lorentz chain.

For the color trace, let us keep the two blocks $[F,DF]$ and $D[F,F]$ intact and symmetrize them with the two additional curvatures.
Fixing the first block by cyclicity leaves six orderings.
They give the three placements in~\eqref{eq:metric-placements} with the two orders of $f_u$ and $f_v$ in each.
The coefficient of the sum at weight five is then $4\zeta(3)(2\pi)^2/6=16\zeta(2)\zeta(3)$.

The disk tests this choice of color ordering.
In the order of~\eqref{eq:metric-placements}, the three contributions to $g_6$ give $2,2,0$ under the row combination in~\eqref{eq:six-projection}.
Adjoining the three columns separately to $M_{\mathrm{diff}}$ gives rank 360~\cite{Jejjala:2026dbidata}.
In particular, the full subtraction tests the coefficient of the separated pair, which the three rows alone do not fix.
The analogous insertions from the determinant factor, with $\tr(f_u f_v)$ multiplying $U_{abcd}$, all lie in the original 358-dimensional space at six points.

\paragraph{The remaining coefficients:}
For each set of external waves, we now have one linear equation for each period.
The entries on the left are the values of the 358 differences and $g_6$ on those waves.
The right side is the pair obtained by the subtraction in~\eqref{eq:weight-five-six}.
We use 359 configurations away from all poles.
The square matrix of vertices has full rank modulo $1\,000\,003$ and hence over $\Q$.
Solving over $\Q$ reproduces $[0,16]_5$ in the last row of the solution and gives all the pairs $(a_r,b_r)$ in~\eqref{eq:vertices-h6}.
The resulting interaction obeys
\begin{equation}
 U_{6,5}=\mathcal W_6\big(\mathcal H_6+\zeta(2)\zeta(3)\mathcal G_6\big)\,,\qquad
 m_6U_{6,5}=[C_6]_5\,.
 \label{eq:vertices-dictionary}
\end{equation}
A further 41 configurations give the same result.

For example, $W_1=(p_1\cdot p_2)\tr(f_1 f_2 f_3 f_4 f_5 f_6)$ and $\tau_1=(34)$.
The first pair $[-1\,323,171]_5$ therefore gives the interaction
\begin{equation}
 \frac{[-1\,323,171]_5}{6}\,
 \operatorname{Re}\Tr_c\!
 \left(D_P F_M{}^N D^P F_N{}^Q
 [F_Q{}^R,F_R{}^S] F_S{}^T F_T{}^M\right)\,.
 \label{eq:vertices-first}
\end{equation}
The six curvatures and two derivatives give $(-\ii)^8=1$.

\paragraph{Returning to the six scalars:}
For $AABCCB$, the three color placements in~\eqref{eq:vertices-insertion} give $301\,500$, $301\,500$, and $46\,800$, including the cyclic sum.
Hence, the entry for $\mathcal G_6$ in Table~\ref{tab:six-subtraction} is $16\times649\,800=10\,396\,800$.
The second entry for $\mathcal H_6$ is therefore $-8\,864\,640-10\,396\,800=-19\,261\,440$.
Evaluating the 358 differences directly gives the same result.

Even within the commutator sector, the Lorentz contractions matter.
As an example, let us consider a single color trace of
\begin{equation}
 [D_P F_{MN},F_{RS}]\,[D^P F^{MN},F_{TU}]\,[F^{RS},F^{TU}]\,.
\end{equation}
For the ordering $AABCCB$, one commutator must contain both $A$'s or both $C$'s.
Each curvature contracts with one in a different commutator, so this vertex contributes zero to the $\mathcal H_6$ row of Table~\ref{tab:six-subtraction} for any momenta transverse to the three flavors.

\subsection{The seven-point subtraction and the last interaction}

At seven points, both parts of $U_{6,5}$ can emit an extra gluon.
We again subtract all lower trees,
\begin{equation}
 [C_7]_5=[\cA_7^{\disk}]_5
 -B_{74}U_{4,5}-B_{75}U_{5,5}-B_{76}U_{6,5}
 -\zeta(2)\zeta(3)\,E_7\,,
 \label{eq:weight-five-seven}
\end{equation}
where $E_7$ collects the trees with one vertex of weight two and one of weight three.
Let us evaluate this expression for one gluon and six scalars.
With $u_a$ the unit coordinate vectors of $\mathbb R^4$, our momenta are
\begin{align}
 p_{1,2}&=(3,0,0,0,0,\pm3)\,,&
 p_{a+2}&=(-1,u_a,0)\,,\quad (1\leq a\leq4)\,,\nonumber\\
 p_7&=(-2,-1,-1,-1,-1,0)\,.
 \label{eq:seven-scalar-event}
\end{align}
We pad the momenta with zeros and choose polarizations $XAABBCC$, where $X$ points along the first spatial axis and $A$, $B$, and $C$ along axes $6$, $7$, and $8$, respectively.

\paragraph{Reading the seven-point amplitude:}
The disk row in Table~\ref{tab:seven-subtraction} sums over the 24 permutations of $2,3,4,5$.
For example, the identity permutation gives $(-1/45)[16\,053\,792,9\,113\,696]_5$.
The same partition rule as in~\eqref{eq:six-cuts} gives $35$, $21$, and $7$ choices for the quartic, quintic, and six-field insertions, respectively.
In the last case, the extra gluon enters through~\eqref{eq:five-pair-field} and~\eqref{eq:vertices-pair}.
For instance, the three contributions to the $\mathcal G_6$ row are
\begin{equation}
 -\underbrace{1\,984}_{\text{exchange}}
 -\underbrace{2\,464}_{\text{nonlinear }F}
 -\underbrace{288}_{\text{connection}}
 =-4\,736\,.
 \label{eq:seven-emission}
\end{equation}

\paragraph{The mixed trees:}
In the six-point exchange, both corrected vertices were quartic.
The seventh gluon can now enter either corrected vertex or couple through a Yang--Mills cubic vertex.
To count each tree once, let us start at its unique weight-three vertex.
We denote the four- and five-gluon vertices of $4L_3$ by $V^{(3)}_4$ and $V^{(3)}_5$.
One leg carries a current $J^{(2)}_w$ containing a single insertion of $\mathcal W_4 K$, including the outgoing propagator.
For three legs, $J^{(2)}_{123}=J_{2,123}/P_{123}^2$ in the notation of~\eqref{eq:sew-pair}.
For four legs, we also include the nonlinear curvature and every way of attaching a Yang--Mills cubic, including on the internal line.

The other legs enter separately or as an ordinary two-gluon current $J_{ab}$.
Writing a single label for its external wave, we find the following contributions after summing over cyclic rotations,
\begin{equation}
 \begin{array}{@{}l@{\quad}r@{}}
 \text{Assignment at the weight-three vertex}&\text{Cyclic sum}\\ \hline
 V^{(3)}_4(J^{(2)}_{1234},5,6,7)&321\,312/35\\
 V^{(3)}_5(J^{(2)}_{123},4,5,6,7)&736/7\\
 V^{(3)}_4(J^{(2)}_{123},J_{45},6,7)
 \ \text{and the two other pairings}&253\,184/35
 \end{array}\,.
 \label{eq:seven-mixed}
\end{equation}
The last row also includes the placements with $J_{56}$ and $J_{67}$ in place of $J_{45}$.
Their sum $E_7=578\,176/35$ enters the second column of Table~\ref{tab:seven-subtraction}.

\begin{table}[htbp]
 \centering
 \begin{tabular}{@{}lrr@{}}
 \toprule
 Ordered contribution & $\zeta(5)$ & $\zeta(2)\zeta(3)$\\
 \midrule
 Disk & $61\,893\,712/105$ & $102\,899\,456/315$\\
 \midrule
 Quartic insertion & $39\,793\,696/105$ & $49\,687\,964/315$\\
 Quintic insertion & $10\,482\,162/35$ & $3\,285\,144/35$\\
 Six-field insertion $\mathcal H_6$ & $-126\,427$ & $209\,349/5$\\
 Six-field insertion $\mathcal G_6$ & $0$ & $-4\,736$\\
 Mixed trees & $0$ & $578\,176/35$\\
 \midrule
 Seven-field contact $\mathcal H_7$ & $37\,413$ & $21\,411$\\
 \bottomrule
 \end{tabular}
 \caption{\textsf{One gluon and six scalars with momenta~\eqref{eq:seven-scalar-event}.
 Each insertion includes the associated Yang--Mills trees and nonlinear emissions.
 Subtracting the five middle rows from the disk gives the last row, which also follows from~\eqref{eq:vertices-h7}.}}
 \label{tab:seven-subtraction}
\end{table}

\paragraph{Determining the seven-field couplings:}
The last row of Table~\ref{tab:seven-subtraction} gives $[C_7]_5$ on one configuration.
For general waves, the momentum degree $14-n$ is now seven.
The Ward identities require one in each linearized curvature.
With no explicit derivatives left, the contractions are Lorentz cycles of lengths $7$, $5+2$, $4+3$, or $3+2+2$.
Reversing a Lorentz cycle of length $k$ gives a sign $(-1)^k$, and reversing the color word gives a minus sign.
Identifying contractions related by these reversals and by cyclicity, and discarding any contraction equal to its negative, leaves $39$, $24$, $12$, and $12$ representatives, respectively.
For each class, we choose the lexicographically least list of cycles.
Each $\mathcal T_r$ contracts the Lorentz indices along those cycles while keeping the color word $1234567$ fixed.
The interaction is
\begin{equation}
 \mathcal W_7\mathcal H_7=\frac17\sum_{r=1}^{87}[a'_r,b'_r]_5\,
 \operatorname{Re}\!\left(\ii\Tr_c\,\mathcal T_r(F)\right)\,.
 \label{eq:vertices-h7}
\end{equation}
The phase $(-\ii)^7=\ii$ gives the negative sign of the reflected terms.
For commuting Hermitian curvatures, the trace is real and the entire $F^7$ interaction vanishes.

We determine the 87 pairs by evaluating the cycles and the subtraction in~\eqref{eq:weight-five-seven} on 87 configurations.
To see how one coupling can be read off directly, let us isolate the cycle $(1234567)$.
In the contact polynomial, we retain only terms with no polarization pairs and set
\begin{equation}
 z_{ij}=\delta_{j,i+1}-\delta_{j,i-1}\,,\qquad i,j\ \text{cyclic modulo seven}\,.
 \label{eq:seven-projection}
\end{equation}
This is a projection on coefficients, as in Appendix~\ref{app:injective}.
The only nonzero mixed products join neighbors on a heptagon.
A cycle can go out and back along one edge or traverse the entire heptagon.
Since seven is odd, two-cycles alone cannot cover all the labels.
Thus, only $(1234567)$ survives, and its two orientations give $1-(-1)^7=2$.
With the momentum products in~\eqref{eq:seven-scalar-event}, the projection gives zero on the disk and the mixed trees.
The single insertions sum to $[-1\,351,-33\,509/5]_5$, leaving $[1\,351,33\,509/5]_5$ for the contact.
Dividing by two fixes the first coefficient to $[1\,351/2,33\,509/10]_5$.
With the polarizations $XAABBCC$, the same cycle has value $18$ and contributes $[12\,159,301\,581/5]_5$.
Adding the other 19 nonzero contributions reproduces $[37\,413,21\,411]_5$ in Table~\ref{tab:seven-subtraction}.

\paragraph{The result at weight five:}
Each step from four through seven points has traded two derivatives for one field strength.
Collecting the four interactions, we obtain the weight-five part of~\eqref{eq:answer},
\begin{equation}
 \boxed{\displaystyle
 [g^2\cL_{\mathrm{eff}}]_5=
 \sum_{r=4}^7\mathcal W_r\mathcal H_r+\zeta(2)\zeta(3)\,\mathcal W_6\mathcal G_6\,.}
 \label{eq:vertices-action}
\end{equation}
To obtain $g^2\cL_{\mathrm{eff}}$ through this order, we add $(\alpha')^5$ times~\eqref{eq:vertices-action} to $L_{\leq4}$ in~\eqref{eq:lower-density}--\eqref{eq:fourth}.
In particular, the weight-three term is $4\zeta(3)L_3$.
Using the split in~\eqref{eq:reduced-weight-three} would require us to carry the change of fields through the higher orders.
The three tables in version~1.2.0 of the accompanying data~\cite{Jejjala:2026dbidata} specify all 526 coefficient pairs in $\mathcal H_5$, $\mathcal H_6$, and $\mathcal H_7$.
Section~\ref{sec:finite} explains how to retain these vertices when summing the derivative expansion.

On a single brane, the real part of the trace removes the odd-field terms, and the commutators in both six-field terms vanish.
Thus, at weight five we are left with $D^6F^4$, whose four-photon amplitude is~\eqref{eq:photons}.
This agrees with the removal of two-derivative corrections to the Abelian Born--Infeld action by a field redefinition~\cite{Wyllard:2000qe}.

\subsection{Why the matching holds for general kinematics}\label{sec:weight-check}

To verify the ansatz for general kinematics, we bound the degree of the difference between the two amplitudes.
This bound tells us how many independent evaluations determine the polynomial.

Let $\delta_n$ be the disk amplitude minus the amplitude of the proposed action at weight five, now including the new $n$-field vertex.
Once the lower amplitudes agree, factorization cancels all the massless residues of $\delta_n$.
Section~\ref{sec:section} then makes $\delta_n$ a polynomial of momentum degree $14-n$.
A term containing $j$ pairs of polarizations has $n-2j$ products of a polarization with a momentum.
The degree left in the Mandelstam invariants is therefore
\begin{equation}
 d=\tfrac12\big[14-n-(n-2j)\big]=7-n+j\,.
 \label{eq:interpolation-degree}
\end{equation}
We use pole cancellation and the degree bound only for the physical combination of periods.
At each test point, we check that both rational entries in~\eqref{eq:vertices-periods} vanish, which suffices regardless of any rational relation between the periods.

\paragraph{Five and six gluons:}
We check the full polynomial in the polarizations on 25 five-point configurations and 23 six-point configurations.
Cyclic relabeling leaves both amplitudes unchanged, and reversing the order multiplies each by $(-1)^n$.
The vanishing of the difference for all polarizations therefore extends to the full dihedral orbit of the momenta without further amplitude evaluations.

At five points, we also check the weight-two and weight-three amplitudes that enter seven-gluon cuts.
Their Mandelstam degrees are $j-1$ and $j$, with negative degree giving zero.
Including the dihedral images gives $25\times10=250$ rows in each evaluation matrix, with ranks $1$, $5$, $15$, $35$, and $70$ for degrees zero through four, respectively.

At six points, the independent momentum invariants are the six $q_i$ and three $t_i$ of~\eqref{eq:six-projection}.
In the projection, we eliminated $z_{i,i+3}$, whereas in the interpolation, we eliminate $z_{i,i-1}$.
Momentum conservation gives $\sum_j z_{ij}=0$ for each $i$, so the two choices are related by an invertible linear substitution.
The interpolation also rescales the invariants to $-2q_i$ and $-2t_i$, which preserves the ranks.

In either basis, the 24 remaining mixed products and 15 polarization pairs are independent in the multilinear sector.
Indeed, the momenta generically span a nondegenerate five-plane.
In the complementary five-plane, we can realize generic mutual polarization products by adjusting the unconstrained norms.
For~\eqref{eq:vertices-ranks}, we use the projection basis, expand the $2^6$ terms in the six wedges, and group monomials into dihedral orbits.
The resulting matrix $M_{\mathrm{all}}$ has $23\,073$ nonzero rows.

For degrees one through three in~\eqref{eq:interpolation-degree}, the 23 six-point configurations and their dihedral images give matrices with $23\times12=276$ rows and ranks $9$, $45$, and $165$, respectively.
Degree four occurs only when all six polarizations are paired.
For this degree, we supplement the original 23 configurations with 45 more, setting the mixed products to zero on these additional configurations.
The degree-four matrix has $(23+45)\times12=816$ rows and rank $495$.
In every case, the rank modulo $1\,000\,003$ equals the number of homogeneous monomials.
A maximal minor nonzero modulo this prime is nonzero over $\Q$ and hence over $\mathbb C$.
The two rational entries vanish at every test point, so $\delta_5$ and $\delta_6$ vanish identically.

\paragraph{Counting the five-gluon contacts:}
Let us compare the rank of~\eqref{eq:vertices-h5} with the dimension of the full contact space.
We can do this directly in the polarization variables, before choosing contractions of field strengths.
At five points we have four independent momenta and five polarizations, so there are no ten-dimensional Gram relations.
For each polarization not paired with another, we use the three mixed products $z_{i,i+1}$, $z_{i,i-1}$, and $z_{i,i+2}-z_{i,i-2}$.
Cyclic relabeling and reflection permute these variables up to sign.

At momentum degree nine, a monomial with $j$ polarization pairs has $5-2j$ mixed products and degree $2+j$ in the five adjacent invariants by~\eqref{eq:interpolation-degree}.
Summing over rotations and taking the difference of the two orientations gives $378$, $954$, and $324$ independent orbit sums for $j=0,1,2$, respectively.
By cyclicity, it suffices to impose the Ward identity on leg~1.
Replacing $\epsilon_1$ by $p_1$ and collecting coefficients gives a matrix of rank $1\,530$ over $\Q$~\cite{Jejjala:2026dbidata}.
The dimension of the contact space is therefore
\begin{equation}
 378+954+324-1\,530=126\,.
 \label{eq:five-count}
\end{equation}
The reflection-even sector contributes another $1\,593-1\,503=90$ solutions, giving 216 contacts with cyclicity alone.

For example, let $\mathcal R$ reverse the five labels.
The contact
\begin{equation}
 (1-\mathcal R)\sum_{\mathrm{cyc}}
 s_1(p_2\cdot f_1\cdot p_3)\tr(f_2 f_3 f_4 f_5)
 \label{eq:five-outside}
\end{equation}
raises the rank of the columns of~\eqref{eq:vertices-h5} after the signed reflection average from 48 to 49.
As a separate check, evaluating products of traces and open chains on 235 configurations gives ranks 126 with signed reflection and 216 with cyclicity alone modulo $1\,000\,003$.
These lower bounds saturate the counts from the Ward identities.
Thus, the disk contact lies in a proper subspace of the allowed contacts.
The interpolation above tests the full difference $\delta_5$, including the directions outside this subspace.

\paragraph{Seven gluons:}
Here, the cycle list exhausts the possible contractions by the Ward argument.
The evaluation matrix on 87 regular configurations is invertible over $\Q$.
Consequently, a contact in this space that vanishes on these configurations vanishes identically.
Its inverse determines both columns of couplings and hence their physical combination.
A further 41 configurations give the same answer.
For $n>7$, the momentum degree $14-n$ is less than $n$, so the discrepancy vanishes by~\eqref{eq:extra-derivatives}.

\paragraph{Comparison with disk integrals:}
As a separate check of the disk input, we use the \href{https://wwwth.mpp.mpg.de/members/stieberg/mzv/}{published disk matrices} of Broedel, Schlotterer, and Stieberger~\cite{Schlotterer:2012ny,Broedel:2013tta}.
In their notation, the weight-five matrices multiplying $\zeta(5)$ and $\zeta(2)\zeta(3)$ are $M_5$ and $P_2 M_3$, respectively.
Here, $P_2$ denotes a disk matrix, unrelated to our prescription for lifting contacts.
In evaluating the published matrices, we use $2p_i\cdot p_j$ for their two-particle invariants, the negative of our $s_{ij}$.
We compared the first rows at five points with $(s_1,\ldots,s_5)=(36,-9,6,18,-15)$ and at six and seven points with the momenta in~\eqref{eq:six-scalar-event} and~\eqref{eq:seven-scalar-event}.
For each of $P_2$, $M_3$, $M_5$, and $P_2M_3$, the $2+6+24$ entries agree exactly.
Contracting them with the same Yang--Mills amplitudes reproduces the disk entries in Tables~\ref{tab:six-subtraction} and~\ref{tab:seven-subtraction}.

\subsection{Fluctuations about a magnetic background}\label{sec:magnetic}

We can test the relative coefficients of the interactions in~\eqref{eq:vertices-action} without computing another scattering amplitude.
Let us turn on a covariantly constant magnetic field in the Cartan subalgebra and consider a string stretched between two branes.
We denote the background curvatures on these branes by $A$ and $B$, regarded as Lorentz matrices, and take their magnetic fields to lie in common orthogonal planes, so $AB=BA$.
In a plane with fields $a$ and $b$, T-duality gives a relative angle $\arctan(\ell a)-\arctan(\ell b)$.
The squared masses of the light open strings depend on the angles divided by $\ell$~\cite{Hashimoto:1997gm,Denef:2000rj,Koerber:2001hk,Sevrin:2003vs}.
Since
\begin{equation}
 \frac{\arctan(\ell a)-\arctan(\ell b)}{\ell}
 =a-b-\frac{\ell^2}{3}(a^3-b^3)+\frac{\ell^4}{5}(a^5-b^5)+O(\ell^6)\,,
 \label{eq:mag-angle}
\end{equation}
there should be no shift at weight five.
As observed in~\cite{Sevrin:2003vs}, a change of fields at weight three acts on the weight-two terms at precisely this order.

We first determine which terms in~\eqref{eq:vertices-action} enter the quadratic action.
Every monomial in~\eqref{eq:vertices-h4} contains $u_1u_3$ or $u_2u_4$, so all four curvatures carry derivatives.
The prescription $\Pi$ following~\eqref{eq:pi-example} differentiates at least three curvatures in $\mathcal H_5$.
In $\mathcal H_6$, the two differentiated curvatures and the commutator of two others all vanish on the background.
Consequently, only $\mathcal H_7$ and $\mathcal G_6$ can enter at quadratic order.

\paragraph{The seven-field term:}
Write $H=A-B$ and $C=A+B$.
Let $x$ and $y$ denote conjugate off-diagonal gauge fluctuations, with background derivatives $D$ and $\bar D$ of opposite charges.
In an orthonormal frame, we have
\begin{align}
 [D_m,D_n]&=\ii H_{mn}\,,\qquad
 X_{mn}=D_m x_n-D_n x_m\,,\qquad
 Y_{mn}=\bar D_m y_n-\bar D_n y_m\,,\nonumber\\
 E_a&=D^e X_{ea}-\ii H_{ea}x^e\,,
 \label{eq:mag-waves}
\end{align}
where $E_a=0$ is the linearized Yang--Mills equation for $x$.
We suppress the spacetime measure and discard integrated boundary terms.

A second-order variation of a single curvature in~\eqref{eq:vertices-h7} gives a real color trace and drops out after multiplication by $\ii$.
For two first-order variations, each cyclic color word has the form $X B^k Y A^{5-k}$.
We sum over the $7\cdot6$ choices of their positions, keeping the Lorentz contractions of each row of the seven-field table.
Using cyclicity, reversal of the Lorentz traces, and $AB=BA$, the quadratic term in~\eqref{eq:vertices-h7} reduces to $\ii\tr(MXY)$.
With $J(U,V)=\tr(HU)V-\tr(HV)U$, all 87 rows combine to give~\cite{Jejjala:2026dbidata}
\begin{align}
 32 M={}&[2\,399,-9\,487]_5\,J(H^3,H)
       +[1\,445,27\,639/5]_5\,J(H,C^2H)\nonumber\\
       &+[1\,610,74\,734/5]_5\,J(C,CH^2)
       +[923,-18\,951/5]_5\,\tr(CH)J(C,H)\,.
 \label{eq:mag-seven}
\end{align}
The factor $32$ comes from the five background slots upon substituting $2A=C+H$ and $2B=C-H$.
For instance, at $B=-A$ only the first pair survives and $M=[2\,399,-9\,487]_5\big(\tr(A^4)A-\tr(A^2)A^3\big)$.

Each term in~\eqref{eq:mag-seven} is skew, commutes with $H$, and satisfies $\tr(MH)=0$.
To see why these properties suffice, take $\bar D\cdot y=0$ and integrate the derivative in $Y$ by parts.
Commuting derivatives using~\eqref{eq:mag-waves} gives
\begin{equation}
 \int\tr(MXY)=
 \int\left(y\cdot M E+\ii y\cdot[H,M]x
    -\tfrac{\ii}{2}\tr(MH)\,y\cdot x\right)\,.
 \label{eq:mag-ibp}
\end{equation}
Thus, the seven-field term vanishes between any two physical Yang--Mills modes, including modes in a degenerate eigenspace.

\paragraph{Mixing of weights two and three:}
We now show that $\mathcal G_6$ changes the metric in the quadratic part of $L_3$ in precisely the same way as $L_2$ changes it in the Yang--Mills action.
Define
\begin{equation}
 S=\int_0^1\dd t\,(B+tH)^2=\tfrac13(A^2+AB+B^2)\,,\qquad
 \gamma^{mn}=\eta^{mn}+\ell^2 S^{mn}\,,\qquad
 \rho=1-\tfrac{\ell^2}{4}\tr S\,.
 \label{eq:mag-metric}
\end{equation}
Through weight two the quadratic action is $\rho$ times the Yang--Mills quadratic action with inverse metric $\gamma^{mn}$.

To verify this, let $Z=B+tH$.
In a symmetrized trace with two off-diagonal variations, the two background slots can both be on either brane or one on each.
Averaging these placements is equivalent to integrating the Abelian second variation at $Z$ over $0\leq t\leq1$.
For $L_2$ of Appendix~\ref{app:lower}, this variation is
\begin{align}
 \delta^2 L_2(Z)[X,Y]={}&
 \tfrac12\tr\big((Z^2 X+X Z^2)Y\big)-\tfrac18\tr(Z^2)\tr(XY)\nonumber\\
 &+\tfrac12\tr(ZXZY)-\tfrac14\tr(ZX)\tr(ZY)\,.
 \label{eq:mag-bilinear}
\end{align}
The first line gives the variations of the inverse metric and the density in~\eqref{eq:mag-metric}.
The second line contracts $X$ and $Y$ with a totally antisymmetric four-tensor.
It gives zero in the two-derivative part of the fluctuation operator since the two derivatives there carry the same momentum.
After integration by parts, commuting two derivatives leaves only an algebraic term.
Terms in which one curvature varies twice are also algebraic.
Both actions are stationary on the background, so their quadratic operators annihilate $x=D\lambda$.
An algebraic difference must therefore vanish since $D\lambda$ can be arbitrary at a point.

In $L_3$ of~\eqref{eq:lthree}, both $[F,DF]$ and $D[F,F]$ vanish on the background.
Each must fluctuate once, leaving the two additional curvatures of~\eqref{eq:vertices-insertion} at their background values.
In any one of the five gaps the three placements then supply $2A^2$, $2B^2$, and $AB+BA$.
Their sum is $6S$.
Since $16\zeta(2)\cdot6=4(2\pi)^2$, the quadratic part of the weight-five insertion in~\eqref{eq:vertices-g} is exactly the order-$\ell^2$ change of $4(\alpha')^3\zeta(3)L_3$ under~\eqref{eq:mag-metric}.

It remains to check the quadratic part of $L_3$ in this metric.
The following argument works in any constant metric, which we use to raise and contract indices.
The variation of $D_dF_{ea}$ in the $x$ direction is $Q_{d,ea}=D_d X_{ea}-\ii H_{ea}x_d$.
In~\eqref{eq:lthree}, we integrate $D^e$ by parts.
Up to the conjugate contribution, the two factors that contract in the resulting expression are
\begin{align}
 D^e Q_{d,ea}&=D_d E_a+\ii[X,H]_{da}\,,\nonumber\\
 H_{cb}(H_{dc}Y_{ab}-H_{ab}Y_{dc})&=[Y,H^2]_{da}\,,
 \label{eq:mag-three}
\end{align}
where repeated frame indices in the second line are contracted with the frame metric.
The second factor is symmetric in $d,a$, so the skew commutator in the first line drops out.
After one more integration by parts the remaining term is proportional to $E_a$.

We can therefore remove this quadratic interaction by a local change of the fluctuation variables, using the equation of motion in the metric~\eqref{eq:mag-metric} and absorbing the constant factor $\rho^{-1}$ in the change of variables.
Expanding this change through weight five includes the mixing of weights two and three.
Together with~\eqref{eq:mag-ibp}, this gives the vanishing mass shift required by~\eqref{eq:mag-angle}.
The spectrum for commuting $A$ and $B$ tests the combinations of coefficients entering the quadratic action and cannot fix all the table entries individually.

\section{All derivative orders at fixed curvature number}\label{sec:finite}

At fixed multiplicity, the number of external gluons limits how often a covariant derivative can emit a gluon.
For example, when a quartic vertex supplies five external gluons, at most one derivative can supply a connection, however many derivatives the interaction contains.
Every remaining derivative multiplies a current by the total momentum of the legs it carries.
This is why we can keep track of all the emissions with a finite set of matrices.

We now fix the number $r$ of field strengths in the non-Abelian DBI action and sum the derivative corrections, as $h(s,t)$ does for the quartic vertex in~\eqref{eq:h}.
The matrices in~\eqref{eq:matrix} grow as we raise the weight bound.
For each tensor at fixed $r$, we will construct a pair whose size is independent of that bound.
We use the same polynomial division and derivative ordering~\eqref{eq:order} at every weight.
The momentum series converges near the origin for each $r$, while the sum over $r$ remains formal.

Let us consider the interaction $U_r$ with $r$ curvatures.
Before covariantization, it is a sum of the finitely many tensors $T_\gamma$ in~\eqref{eq:contact-tensors}, each multiplied by a scalar function of the momentum products $q_j$.
If $T_\gamma$ contains $a_\gamma$ open chains, it already carries $r+2a_\gamma$ powers of the momenta.
The remaining momentum dependence at weight $w$ is a homogeneous polynomial in the $q_j$ of degree
\begin{equation}
 w+\delta_\gamma\,,\qquad \delta_\gamma=2-r-a_\gamma\,,
 \label{eq:finite-degree}
\end{equation}
since the full vertex has momentum degree $4-r+2w$.
A negative degree means that the coefficient vanishes.

For the derivative ordering in~\eqref{eq:order} and the choice of $P_r$ described below, the scalar function multiplying $T_\gamma$ takes the form
\begin{equation}
 \sum_v (\alpha')^{|v|} Z(v) A_\gamma(v)
 =l_\gamma\,\Phi(\alpha' X_{0,\gamma},\alpha' X_{1,\gamma})\,c_\gamma\,.
 \label{eq:finite-associator}
\end{equation}
The row, column, and two finite matrices have entries in $R_r=\mathbb Q[q_1,\ldots,q_{s_r}]$ with $s_r=r(r-3)/2$.
The matrix sizes depend on $r$ and the tensor, and increasing the derivative order simply requires reading longer words in the associator.

\subsection{Contact terms without kinematic denominators}

For a word $v$ of length $w$, we suppress the tensor label and write its coefficient as
\begin{equation}
 A(v)=l X_v c\,,\qquad X_v=X_{v_1}\cdots X_{v_w}\,,\qquad X_\varnothing=I\,.
 \label{eq:finite-recognition}
\end{equation}
Such families of coefficients are called recognizable~\cite{Berstel:2011}.
The disk form factors already have this form by Appendix~\ref{app:disk} and the tensor sum in~\eqref{eq:group}.
A sum of contributions uses a direct sum of matrices, and multiplication by a fixed polynomial changes only an end vector.
We can also replace each $q_j$ by a finite matrix with polynomial entries, provided the replacements commute.
This substitution respects polynomial multiplication, so we can make it separately in $l$, $c$, and the two letter matrices.
Every entry of the result still has the form~\eqref{eq:finite-recognition}.

The division by $st$ in $h=(1-V)/(st)$ illustrates why matrix substitution is useful.
Let us set $t=x$, $s=x-y$, and $p=st=x^2-yx$.
We write a numerator as $g=p u+v_0+v_1x$.
Multiplication by $x$ changes the quotient to $xu+v_1$ and the remainder to $(v_0+yv_1)x$.
On the remainder alone and on the full column $(u,v_0,v_1)^{\mathsf T}$, the respective matrices are
\begin{equation}
 C_p=\begin{pmatrix}0&0\\1&y\end{pmatrix}\,,\qquad
 \mathsf T_p=\begin{pmatrix}x&0&1\\0&0&0\\0&1&y\end{pmatrix}\,.
\end{equation}
Starting with the constant polynomial $1$ gives $g(\mathsf T_p,yI)(0,1,0)^{\mathsf T}=(u,v_0,v_1)^{\mathsf T}$.
For instance, $x^3=(x+y)p+y^2x$, and $\mathsf T_p^3(0,1,0)^{\mathsf T}=(x+y,0,y^2)^{\mathsf T}$.

Let $e_1,e_2,e_3$ be the coordinate columns for the quotient and the two remainder coefficients, in that order.
In the two-dimensional matrices of~\eqref{eq:fourmat}, we set $\widehat X_b=X_{b,1}(\mathsf T_p-yI_3,\mathsf T_p)$.
Since the quotient of $1$ by $p$ is zero,~\eqref{eq:four-transfer} gives
\begin{equation}
 h=\frac{1-V}{st}
 =-\big((0,1)\otimes e_1^{\mathsf T}\big)
 \Phi(\alpha'\widehat X_0,\alpha'\widehat X_1)
 \left(\binom{1}{1}\otimes e_2\right)\,.
 \label{eq:six-state}
\end{equation}
Thus, six states suffice for the on-shell scalar $h$ at all derivative orders.
The 34 states in Section~\ref{sec:quartic-current} implement the off-shell current.

We can now follow the pole in~\eqref{eq:word-pole} through the division.
In~\eqref{eq:fourmat}, the words $00$ and $01$ contribute $-s^2$ and $-st$ to $1-V$ before period evaluation.
Both quotients are $-1$.
The first numerator also leaves the remainder $yx-y^2$.
Since $Z(00)=0$ and $Z(01)=-\zeta(2)$, we recover $[h]_2=\zeta(2)$.
Equation~\eqref{eq:log} guarantees divisibility of the full numerator by $st$ at every weight.

At higher multiplicity, we must solve the coupled polynomial system~\eqref{eq:section-map}.
Appendix~\ref{app:division} reduces this system to finitely many divisions of the type just illustrated, including the ten-dimensional relations in $J_r$.
This linear prescription preserves~\eqref{eq:finite-recognition} on each cleared numerator.
We apply it separately to the disk and the lower trees, whose difference after the period sum gives the physical contact.
Appendix~\ref{app:division} gives a recursive bound~\eqref{eq:division-size} on the matrix size for this division, which depends on the polynomial presentation and the pivots.
We have not tabulated the all-orders pairs for $r\geq5$.

\subsection{Emitting and exchanging gluons}\label{sec:finite-emissions}

At fixed multiplicity $n$, a curvature slot can carry only finitely many consecutive words in the ordered external waves, regardless of the number of covariant derivatives.
Each application of~\eqref{eq:slots} either multiplies the slot by its total momentum or adds gauge fields through a commutator.
For an elementary vertex, we take the gauge potential to be a sum of individual waves and keep the full nonlinear curvature.
On the tensor product $\mathcal V$ of the slot spaces, each derivative pair $\mathcal D_j$ in~\eqref{eq:order} is then a finite matrix.

The matrices $\mathcal D_j$ need not commute.
For example, $D_1\cdot D_2$ and $D_1\cdot D_3$ share a derivative slot.
To preserve the order in~\eqref{eq:order}, we give each momentum product its own copy of $\mathcal V$ and substitute
\begin{equation}
 q_j\longmapsto I^{\otimes(j-1)}\otimes\mathcal D_j\otimes I^{\otimes(s_r-j)}\,.
\end{equation}
These substitutions commute.
Only after evaluating the full word in~\eqref{eq:finite-recognition} do we apply the linear map
\begin{equation}
 B_1\otimes\cdots\otimes B_s\longmapsto B_1\cdots B_s\,.
\end{equation}
Thus, $\prod_j q_j^{m_j}$ gives $\mathcal D_1^{m_1}\cdots\mathcal D_s^{m_s}$ independently of how the polynomial was factored.

At four points, $\Delta_4$ clears the Yang--Mills poles.
At $n$ points, we use the preceding substitutions to expand each lower interaction to the valence required in a tree.
We assign internal momenta by conservation and sew with the metric propagator numerator.
There are at most $n-3$ internal lines in each tree, and the same $\Delta_n$ clears all channel denominators, including those of the disk basis.
For each product of vertices,~\eqref{eq:group} distributes the letters among the vertices.

We use a separate auxiliary polarization at each end of an internal line.
At each step of the multiplication, we retain terms of degree at most one in each external or auxiliary polarization.
The allowed polarization monomials in the formal scalar products span a finite free module over $R_n$ before imposing Gram identities.
We then extract the multilinear coefficient, contract the paired auxiliary labels, and replace every closed metric loop by ten.
These contractions are $R_n$-linear and the ordering symmetries require only finitely many relabelings.
The cleared difference in~\eqref{eq:lower} therefore has the form~\eqref{eq:finite-recognition} in each row of~\eqref{eq:pres}.
Applying the division prescription and keeping the curvature coefficients gives~\eqref{eq:finite-associator} at $n$ points.

We can retain a finite set of previously matched vertices in their original ordering whenever their coefficients are rational combinations of word periods of the corresponding weight.
For a finite list of words, we use one state for each distinct prefix and assign the coefficients to the terminal column.
This includes the Yang--Mills vertices at the empty word and, at any fixed valence, the determinant vertices of Section~\ref{sec:reduction}, since $(2\pi)^2=24\zeta(2)$.
To retain the Weyl prescription of Section~\ref{sec:vertices}, we use this construction to subtract the ordered vertices through weight five and insert the chosen ones before forming any higher tree.
For example, the quintic emission in Table~\ref{tab:six-subtraction} then follows the prescription in~\eqref{eq:vertices-h5}.
What we fix in this replacement is the vertex after the period sum.
Different assignments to individual words can give the same vertex because the periods obey relations such as $2Z(001)+Z(010)=0$.

\subsection{Convergence near zero momentum}

The small parameter for a fixed number of curvatures is $|\alpha'|\max_j|q_j|$.
To see this directly in the matrices, we arrange that every auxiliary state carries a definite momentum degree shift.
For a fixed $\gamma$, we consider the rows $lX_u$ reached by reading prefixes $u$ in~\eqref{eq:finite-recognition}.
Their span over $R_r$ lies in a finite free module over a Noetherian ring and is therefore finitely generated.
Starting with $u_1=\varnothing$, we adjoin rows until the span is stable under both letters.
We denote the generating words by $u_i$ and their lengths by $d_i$.
Expressing $lX_{u_i}X_b$ in the generating rows and multiplying by $X_v c$ gives
\begin{equation}
 A(u_i b v)=\sum_j L_{b,ij}\,A(u_j v)\,.
\end{equation}
By~\eqref{eq:finite-degree}, the left side has degree $d_i+1+|v|+\delta_\gamma$.
Projecting onto this degree selects the part of $L_{b,ij}$ of degree $1+d_i-d_j$, independently of $v$.
We then use these homogeneous entries as the new $X_b$, with the initial row selecting $u_1$ and the terminal column given by $A(u_i)$.
Every nonzero $(i,j)$ entry of $X_v$ now has degree $|v|+d_i-d_j$.
The shifts are therefore bounded even for arbitrarily long words.

We take the sum of the absolute values of the coefficients as the norm of a polynomial and use the induced column sum norm for matrices.
If $R\geq1$ bounds both letter norms, then $\|X_v\|\leq R^{|v|}$.
The regularized periods obey $|Z(v)|\leq 3^{|v|}\zeta(2)$ for nonempty $v$.
To obtain this estimate, let us form the sum of shuffles
\begin{equation}
 \sum_{\substack{v=1^a u0^b\\a,b\geq0}}(-1)^{a+b}\sum_{w\in\operatorname{Sh}(1^a,u,0^b)} w\,.
\end{equation}
Its period is $Z(v)$ by~\eqref{eq:shuffle} since nonempty pure powers have zero period.
Deleting an initial $1$ acts as a derivation of the shuffle product and cancels adjacent values of $a$ in this sum.
Deleting a final $0$ similarly cancels adjacent values of $b$.
Only convergent words remain, with total absolute coefficient at most $3^{|v|}$ by the multinomial expansion.
At depth $k$, termwise comparison in~\eqref{eq:mzv} bounds the absolute period by $\zeta(2,1^{k-1})=\zeta(k+1)\leq\zeta(2)$.
The equality follows by reversing the integration simplex and sending $x\mapsto1-x$.

For $\max_j|q_j|\leq\rho$ with $\rho>0$, we put $\theta=6R|\alpha'|\rho$.
There are $2^w$ words of length $w$, and homogeneity supplies a factor $\rho^{w+d_i-d_j}$ in each nonzero matrix entry.
For $\theta<1$, the absolute error after truncation at weight $W\geq0$ is bounded by
\begin{equation}
 \sum_{|v|>W}|(\alpha')^{|v|} Z(v)(X_v)_{ij}(q)|
 \leq \zeta(2)\,\rho^{d_i-d_j}\,
       \frac{\theta^{W+1}}{1-\theta}\,.
 \label{eq:finite-tail}
\end{equation}
For the scalar coefficient in~\eqref{eq:finite-associator}, the same bound holds with $\rho^{d_i-d_j}$ replaced by $\|l_\gamma\|\,\|c_\gamma\|\rho^{\delta_\gamma}$.
At fixed $r$, there are finitely many tensors, so the momentum series for their scalar coefficients converge in a common neighborhood of the origin before covariantization.
The size of this neighborhood can depend on $r$.

\section{Discussion}\label{sec:outlook}

We have constructed a non-Abelian DBI action for the gauge fields and transverse scalars on coincident D-branes in flat space.
On the worldsheet, we integrate the positions of the open string vertex operators along the boundary of a disk in a fixed cyclic order.
In spacetime, we sum the connected tree diagrams generated by~\eqref{eq:answer} with the same ordering.
At every multiplicity, this sum reproduces the low energy expansion of the disk amplitude to all orders in $\alpha'$.
To recover the full amplitude, we sum over inequivalent cyclic orderings, weighting each by its Chan--Paton trace.

At four points, the coefficient of $F^4$ measures an inverse moment of the massive open string spectrum.
At five points, we can also probe transitions between levels.
In~\eqref{eq:strip-residue}, gluon 3 connects the second massive level to the first.
In the low energy expansion, transitions between unequal levels contribute the nested sum $\Sigma_{2,1}$ in~\eqref{eq:unequal-levels}.
The identity $Z(011)=-Z(001)$ of the associator explains why this sum gives the same $\zeta(3)$ as the first derivative correction to $F^4$.
After the quartic subtraction, the same inverse moment of the spectrum appears in the $F^5$ coupling in~\eqref{eq:five-moment}.

The six-gluon exchange in Figure~\ref{fig:sew} illustrates how two spacetime vertices arise from a single disk.
In the $123|456$ channel, the disk develops a long strip separating the first three insertions from the last three.
A gluon propagating along the strip gives the pole at $(p_1+p_2+p_3)^2=0$.
Its residue is a product of four-point amplitudes summed over the intermediate polarizations, as in~\eqref{eq:factorize}.

The two factors of $\zeta(2)$ in~\eqref{eq:sew-leading} now have a straightforward interpretation.
At each end of the strip, the four-gluon interaction contains an independent sum over massive open strings, as in~\eqref{eq:quartic-moment}.
The massless gluon still propagates explicitly between the two interactions.
The shuffle identity~\eqref{eq:quarticshuffle} allows a single associator to generate the product of the two independent sums.
Away from the pole, the same product rule acts on the full currents of the chosen action, so the subtraction also accounts for the regular part of the exchange.

More generally, sewing disks along boundary intervals in a tree gives a single disk.
At the next order in $g_s$, matching to the annulus would require including one-loop diagrams of the massless fields.

At disk order, we can already sum over arbitrarily many insertions of a background gauge field on the boundary.
On a stack of branes with covariantly constant Cartan field strengths, the action~\eqref{eq:dbi} reduces to a sum of Born--Infeld determinants, one for each brane.
The field strengths commute and $D_PF_{MN}=0$.
For a stack of static D$0$-branes, time independence alone leaves room for derivative corrections.
With $A_0=0$, a transverse covariant derivative acts by commutation with $\ii\phi^i$, and a transverse field strength is quadratic in the matrices $\phi^i$.

Under $\phi^i\mapsto\lambda\phi^i$, every surviving term $D^{2k}F^r$ at order $(\alpha')^w$ therefore scales as $\lambda^{2k+2r}=\lambda^{2w+4}$ by~\eqref{eq:extra-derivatives}.
This explains why $D^2F^4$ and $F^5$ both contribute at order $a^{10}$ in~\eqref{eq:reduced-potential}.
For a second example, the connection in~\eqref{eq:pauli-field} reduces to $\phi^1=a\sigma_1$ and $\phi^2=a\sigma_2$.
In the field variables of Appendix~\ref{app:lower}, the derivative terms in~\eqref{eq:pauli-correction} and the $F^6$ term in the Myers determinant both contribute to the static potential at order $a^{12}$.

The division of the potential into these contributions depends on the choice of fields.
At five points, a change in the quartic vertex can move the entire $F^5$ contact into the covariant completion of $D^2F^4$ while leaving the amplitude unchanged.
At any fixed order in $\alpha'$, we can compare two actions by a finite set of scattering calculations.
Let us suppose the amplitudes agree through this order for fewer than $n$ external gluons.
At $n$ points, the poles cancel in the difference by the factorization argument of Section~\ref{sec:section}.
The degree of the remaining polynomial bounds the number of independent kinematic tests needed to determine it, as in Section~\ref{sec:vertices}.
At order $(\alpha')^w$, the comparison ends at $n=w+2$.

Scattering also probes interactions that drop out of the spectrum of small fluctuations about a covariantly constant Cartan background.
The commutator terms in~\eqref{eq:vertices-h6}, for example, contribute to both columns of the six-scalar amplitude in Table~\ref{tab:six-subtraction}.
In Section~\ref{sec:magnetic}, the remaining terms give no mass shift at weight five, even with several independent magnetic fields in common planes.
It would be useful to extend the matrix calculation of Section~\ref{sec:example} to the full six-field vertex at general momenta.

For the two matrices $\phi^1=a\sigma_1$ and $\phi^2=a\sigma_2$, subtracting the brane tension and factoring out $a^4/g^2$ leaves a series in $\alpha'a^2$.
It would be interesting to determine its radius of convergence.
One approach is to track how the bound in~\eqref{eq:finite-tail} depends on the number of field strengths and to estimate the contractions of the corresponding tensors with the background.

Two extensions involve changing the external states on the disk.
For amplitudes with external fermions, the task is to complete the local contacts to supermultiplets.
To study Myers's dielectric effect, we can scatter open strings polarized transverse to the branes with a single Ramond--Ramond insertion on the disk.
Subtracting the exchange diagrams in these amplitudes would isolate the couplings to the background flux and their string corrections.

An interesting historical parallel is Strominger's proposal to construct a closed string field theory action from the associator of the open string field product~\cite{Strominger:1987ad}.
In that construction, the associator measures an anomaly in the associativity of the product.
Here, the two ways of grouping the boundary operators in Figure~\ref{fig:assoc} give equivalent descriptions of the same scattering process.
The Drinfeld associator relates the corresponding expansions of the disk integrals.
By letting it act on the couplings in~\eqref{eq:answer}, we can follow the effects of the massive open strings into the local interactions of the massless fields on the brane.

\paragraph{Data and code availability:}
The Zenodo archive~\cite{Jejjala:2026dbidata} (\href{https://doi.org/10.5281/zenodo.25566239}{\texttt{10.5281/zenodo.25566239}}) contains the coefficient tables, the programs that reconstruct them, and the worked examples.
The files \texttt{D4F5.csv}, \texttt{D2F6.csv}, and \texttt{F7.csv} give the coefficients of $\mathcal H_5$, $\mathcal H_6$, and $\mathcal H_7$, respectively, in Section~\ref{sec:vertices}.
The columns \texttt{z5} and \texttt{z23} give the coefficients of $\zeta(5)$ and $\zeta(2)\zeta(3)$.
The additional six-field term $\mathcal G_6$ is specified in~\eqref{eq:vertices-g}.
The scripts \texttt{recover5.py}, \texttt{recover6.py}, and \texttt{certify.py} reconstruct the three tables.
The archive also contains the note \emph{Checks of the non-Abelian D-brane action} and the programs used there.
The note checks the disk matrices and the derivative contractions in~\eqref{eq:fourth} and gives a six-gluon calculation at weight six using the quintic coefficients in \texttt{quintic6.csv}.
It also describes the four- and five-point contact counts, the six-field rank calculations, and the expansion of the six- and seven-field interactions about the magnetic background.

\acknowledgments
The author thanks Robert de Mello Koch and Djordje Minic for their comments on the manuscript.
VJ is supported by the South African Research Chairs Initiative of the Department of Science, Technology, and Innovation and the National Research Foundation (grant 78554).

The author used OpenAI's \href{https://chatgpt.com/overview/}{ChatGPT} and \href{https://openai.com/codex/}{Codex} in December 2026 to help draft and revise the manuscript.
These tools helped develop and check the arguments for locality, the Ward identities, and the associator construction in Sections~\ref{sec:section}, \ref{sec:operators}, and~\ref{sec:finite}, as well as in Appendix~\ref{app:local}.
They also assisted in checking the five-gluon subtraction and its dimensional reduction in Sections~\ref{sec:five-subtraction} and~\ref{sec:five-reduced}, reconstructing the interactions and checking the magnetic spectrum in Section~\ref{sec:vertices}, and writing and testing the accompanying code.
The author used Anthropic's \href{https://claude.ai/}{Claude} and Google's \href{https://gemini.google.com/}{Gemini} to generate independent mock referee reports on earlier drafts of the manuscript.

\appendix

\section{Polynomial representations of disk integrals}\label{app:disk}

To use the disk integrals~\cite{Mafra:2011nv,Mafra:2011nw} in~\eqref{eq:answer}, we need each letter of the associator to supply one momentum product.
We derive~\eqref{eq:stages} in coordinates for the Knizhnik--Zamolodchikov recursion~\cite{Broedel:2013aza,Kaderli:2019dny} with linear residues and integer boundary maps.
The purpose of the change of basis is to avoid kinematic denominators even before summing the words, so that the polynomial construction of Section~\ref{sec:finite} applies at every stage.
We use the ordering and labels of~\eqref{eq:disk} and write the Koba--Nielsen factor for $M$ finite punctures as
\begin{equation}
 W_M(z)=\prod_{1\leq a<b\leq M}|z_a-z_b|^{\alpha'K_{ab}}\,.
 \label{eq:disk-cell}
\end{equation}
We begin with independent exponents of sufficiently large positive real part and continue to low energies before imposing the physical momentum constraints.

\subsection{The logarithmic forms and their residues}

We temporarily allow all $M$ finite punctures $z_1,\ldots,z_M$ to move.
After integrating over $z_2,\ldots,z_{t+1}$, the remaining labels form the set of anchors $L_t=\{1,t+2,\ldots,M\}$.
We index a column $E^{(t)}$ by lists $T$ with $T_i\in\{1,i+1,\ldots,M\}$ for $2\leq i\leq t+1$.
The entry $T_i$ is the parent of $i$.
We define
\begin{equation}
 \omega_{ab}=\mathrm d\log(z_a-z_b)\,,\qquad
 \Omega=\sum_{1\leq a<b\leq M} K_{ab}\omega_{ab}\,,\qquad
 E_T^{(t)}=\bigwedge_{i=2}^{t+1}\omega_{i,T_i}\,.
 \label{eq:disk-forms}
\end{equation}
The wedge product is in increasing label order and $E^{(0)}=1$.
The residue matrices are determined by
\begin{equation}
 E^{(t)}\wedge\Omega
 =\sum_{\substack{a<b\\a,b\in L_t}} R_{ab}^{(t)} E^{(t)}\wedge\omega_{ab}\,.
 \label{eq:disk-wedge}
\end{equation}
Let us start with $R_{ab}^{(0)}=K_{ab}$ and use $R_{ba}^{(t)}=R_{ab}^{(t)}$.
At step $t\geq 1$, we integrate over $z_q$ with $q=t+1$.
We group the components of a column $f$ by the parent $h=T_q$ of $q$.
Writing $R_{ab}=R_{ab}^{(t-1)}$ on the right, we obtain
\begin{equation}
 (R_{ab}^{(t)}f)_h=R_{ab} f_h+
 \delta_{ha}R_{qb}(f_a-f_b)+\delta_{hb}R_{qa}(f_b-f_a)\,.
 \label{eq:disk-update}
\end{equation}
Indeed, adjoining $\omega_{qh}$ to the previous wedge product only requires the identity
\begin{equation}
 \omega_{qh}\wedge\omega_{ql}
 =(\omega_{qh}-\omega_{ql})\wedge\omega_{hl}\,.
 \label{eq:disk-arnold}
\end{equation}
Successive residues at $z_i=z_{T_i}$ in increasing order extract the coefficient of $E_T^{(t)}$ when the remaining forms depend only on the anchors.
Wedging~\eqref{eq:disk-wedge} with $\Omega$ and extracting these coefficients shows that the matrix one-form $\sum_{a<b}R_{ab}^{(t)}\omega_{ab}$ on the anchors squares to zero.
Taking the residue of its square at $z_a=z_b$ separates disjoint pairs from pairs sharing the collapsed point.
The coefficients of the remaining logarithmic forms give, for distinct labels,
\begin{equation}
 [R_{ab}^{(t)},R_{cd}^{(t)}]=0\,,\qquad
 [R_{ab}^{(t)},R_{ac}^{(t)}+R_{bc}^{(t)}]=0\,.
 \label{eq:disk-braid}
\end{equation}

The change of coordinates that absorbs the kinematic factors at the boundaries uses
\begin{equation}
 S_0=1\,,\qquad S_t=\bigoplus_{h\in L_t} S_{t-1}R_{qh}^{(t-1)}\,.
 \label{eq:disk-S}
\end{equation}
The construction uses the forward map and applies even when $S_t$ is singular.
Inductively,
\begin{equation}
 S_t=S_t^{\mathsf T}\,,\qquad
 S_tR_{ab}^{(t)}=(R_{ab}^{(t)})^{\mathsf T}S_t\,.
 \label{eq:disk-intertwine}
\end{equation}
The second identity at $t-1$ gives symmetry of each block in~\eqref{eq:disk-S}.
The off-diagonal blocks of $S_tR_{ab}^{(t)}$ are $-S_{t-1}R_{qa}R_{qb}$ and $-S_{t-1}R_{qb}R_{qa}$, which are transposes.
The diagonal block at $a$ is symmetric because $R_{qa}$ commutes with $R_{ab}+R_{qb}$ by~\eqref{eq:disk-braid}.
The block at $b$ follows by interchange, and the other blocks use the disjoint-pair relation.
When a new spectator label is introduced, we extend a column by zero on all lists using that parent.
Equations~\eqref{eq:disk-update} and~\eqref{eq:disk-S} show by induction that $S_t$ and residues involving only the old labels commute with this extension.

\subsection{The two boundary integrals}

At stage $j$, the moving puncture is $z_{j+1}=x$.
We take $M=j+2$ and $t=j-1$, with $z_1=0$ and $z_{j+2}=1$.
We use $V_j$ for the column space of $E^{(j-1)}$ with these labels.
Its dimension is $(j+1)!/2$.
We define
\begin{align}
 A_j&=R_{1,j+1}^{(j-1)}\,,\qquad B_j=R_{j+1,j+2}^{(j-1)}\,,\nonumber\\
 D_j(x)&=(\alpha')^{j-1}\int_{0<z_2<\cdots<z_j<x}
 E^{(j-1)}\,W_{j+2}(z)\,.
 \label{eq:disk-partial}
\end{align}
In a fiber integral, the forms are restricted to the integration variables.
For $j=1$, there are no integration variables and $D_1(x)=x^{\alpha'K_{12}}(1-x)^{\alpha'K_{23}}$.
Since $\mathrm d W_{j+2}=\alpha' W_{j+2}\Omega$ and every $E_T^{(j-1)}$ is closed, fiber integration in~\eqref{eq:disk-wedge} yields
\begin{equation}
 \mathrm dD_j=\alpha'\left(A_j\frac{\mathrm dx}{x}
                 +B_j\frac{\mathrm dx}{x-1}\right)D_j\,.
 \label{eq:disk-differential}
\end{equation}
With the fiber differentials first, moving $\Omega$ past them cancels the sign from differentiating the fiber integral.
In the initial region, the weight vanishes sufficiently rapidly to suppress the boundary terms, including the moving face $z_j=x$ for $j>1$.

The two possible parents of $j+1$ are $1$ and $j+2$, at the endpoints $x=0$ and $x=1$, respectively.
Labeling the two blocks of the original integral column by these endpoints, we have
\begin{equation}
 U_{j,0}=\alpha'\int_0^1\frac{\dd x}{x}\,D_j(x)\,,\qquad
 U_{j,1}=\alpha'\int_0^1\frac{\dd x}{x-1}\,D_j(x)\,,\qquad
 A_j U_{j,0}+B_j U_{j,1}=0\,.
 \label{eq:disk-branches}
\end{equation}
The last relation follows by integrating~\eqref{eq:disk-differential}, since $D_j$ vanishes at both ends for sufficiently positive exponents.
In particular, $D_j$ contains the factor $(1-x)^{\alpha'K_{j+1,j+2}}$ while all other factors, including the logarithmic denominators, are bounded in this region after combining them with the weight.
At the next stage, the pair $(U_{j,0},U_{j,1})$ is extended by zero on lists using the new spectator $j+3$.

To compute the incoming boundary, we put $z_i=xw_i$ for $2\leq i\leq j+1$, so that $w_{j+1}=1$.
The Koba--Nielsen factors internal to $1,\ldots,j+1$ supply the common power of $x$ in
\begin{equation}
 D_j(x)=x^{\alpha'H_j}\big(c_j+O(x)\big)\,,\qquad
 H_j=\sum_{1\leq a<b\leq j+1}K_{ab}\,,\qquad A_jc_j=H_jc_j\,.
 \label{eq:disk-leading}
\end{equation}
The factor in parentheses is analytic at zero.
Each occurrence of the parent $j+2$ contributes a factor of $x$ from the fiber differential with no compensating denominator.
For all other lists, the limiting integral is precisely the previous stage with $w_{j+1}=1$.
Thus, $c_1=1$, and $c_j$ for $j>1$ is the extended pair from~\eqref{eq:disk-branches} at $j-1$.
The last equality in~\eqref{eq:disk-leading} follows by comparing the leading terms in~\eqref{eq:disk-differential}.

\subsection{Polynomial transport}

We write $S=S_{j-1}$ at this stage.
The map $S_j$ sends the two blocks in~\eqref{eq:disk-branches} to $(r_j,-r_j)$, where $r_j=SA_jU_{j,0}$.
It therefore suffices to adjoin the primitive of the first branch to the transformed column,
\begin{equation}
 \mathcal D_j(x)=
 \begin{pmatrix}
 S D_j(x)\\[2pt]
 \displaystyle\alpha' SA_j\int_0^x\frac{\dd s}{s}\,D_j(s)
 \end{pmatrix}\,.
 \label{eq:disk-primitive}
\end{equation}
Equations~\eqref{eq:disk-intertwine} and~\eqref{eq:disk-differential} give the desired pair on $V_j\oplus V_j$,
\begin{align}
 \mathrm d\mathcal D_j&=\alpha'\left(X_{0,j}\frac{\mathrm dx}{x}
                  + X_{1,j}\frac{\mathrm dx}{x-1}\right)\mathcal D_j\,,\nonumber\\
 X_{0,j}&=\begin{pmatrix} A_j^{\mathsf T}&0\\ A_j^{\mathsf T}&0\end{pmatrix}\,,\qquad
 X_{1,j}=\begin{pmatrix} B_j^{\mathsf T}&0\\0&0\end{pmatrix}\,.
 \label{eq:disk-pair}
\end{align}
For $y_j=S c_j$, both blocks of the incoming column $i_j y_j$ equal $y_j$.
Indeed, the leading contribution to the primitive is
$\alpha'H_j y_j\int_0^x\dd s\,s^{\alpha'H_j-1}=x^{\alpha'H_j}y_j$.
The second block at the tangential base point thus supplies the constant term of the disk integral.

We normalize the fundamental matrices at the two ends by
\begin{equation}
 G_0(x)=(1+O(x))x^{\alpha' X_{0,j}}\,,\qquad
 G_1(x)=(1+O(1-x))(1-x)^{\alpha' X_{1,j}}\,.
 \label{eq:disk-frobenius}
\end{equation}
We take generic exponents so that no two eigenvalues of the same residue $\alpha' X_{b,j}$ differ by a nonzero integer.
The analytic prefactors are then uniquely determined by their leading values.
The incoming vector is an eigenvector of $X_{0,j}$ with eigenvalue $H_j$.
Consequently, $G_0(x)i_j y_j$ and~\eqref{eq:disk-primitive} have the same power of $x$ times an analytic series with the same leading coefficient.
The differential equation fixes every subsequent coefficient uniquely.
At the other end, $\mathcal D_j$ is bounded in the initial convergence region, and the second block of $G_1^{-1}\mathcal D_j$ tends to $r_j$ because the second block row of $(1-x)^{-\alpha' X_{1,j}}$ is $(0,1)$.
In the convention with outermost letter first, $G_1^{-1}G_0=\Phi(\alpha' X_{0,j},\alpha' X_{1,j})$.
We have therefore obtained
\begin{equation}
 r_j=\operatorname{pr}_2\Phi(\alpha' X_{0,j},\alpha' X_{1,j})i_j y_j\,.
 \label{eq:disk-transfer}
\end{equation}
The minus sign of the other branch in the transformed coordinates follows from~\eqref{eq:disk-branches}, with $\mathrm dx/(x-1)$ as the second letter.
These identities continue meromorphically from the initial region.
Near zero, the regularized transport has its usual expansion by iterated integrals, with polynomial matrix coefficients even at $H_j=0$ or singular $B_j$.

\subsection{The final projection}

For arbitrary $t$, we distribute the labels $2,\ldots,t+1$ into ordered blocks $P_h$, one for each $h\in L_t$, with $h$ at the head of its block.
We write $a\prec_P i$ for precedence within one block and let $\nu_{P,T}$ be one if $T_i\prec_P i$ for every $i$ and zero otherwise.
We claim that
\begin{equation}
 \bigwedge_{i=2}^{t+1}\beta_i=\nu_P S_t E^{(t)}\,,\qquad
 \beta_i=\sum_{a\prec_P i}K_{ia}\omega_{ia}\,.
 \label{eq:disk-incidence}
\end{equation}

For $t=0$, both sides equal one.
Each term on the left is a rooted forest, since every edge leads to an earlier label in the same block.
At a vertex with two edges to remaining labels,~\eqref{eq:disk-arnold} replaces the pair by a sum of terms each having just one of those edges at that vertex.
Applying this reduction in increasing label order preserves the connected components and gives the triangular forms.
For $t\geq 1$, let $q=t+1$ as before.
If $q$ belongs to the block of $h$, the last parent in this expansion must therefore be $h$.

We omit $\beta_q$ and regard $q$ as another anchor.
Every label following $q$ in its block now belongs to the component rooted at either $q$ or $h$.
For each such split, we keep the inherited orders.
Every forest occurs for exactly one split, identified by following its edges to the roots.
The same partition applies to triangular lists with $T_q=h$ after deleting the last edge.
By induction, the coefficient row of the smaller wedge is thus $(\nu_P)_{T_q=h}S_{t-1}$.
We then wedge on the right with $\Omega$ and retain the terms with last parent $h$.
An edge between different original blocks cannot join the two components rooted at $q$ and $h$.
Within the original blocks, the sum of weighted edges is $\sum_{i=2}^{t+1}\beta_i$, of which only $\beta_q$ survives in the wedge.
By~\eqref{eq:disk-wedge}, the coefficient in this block is $(\nu_P)_{T_q=h}S_{t-1}R_{qh}^{(t-1)}$, as required by~\eqref{eq:disk-S}.
This proves~\eqref{eq:disk-incidence}.

Finally, we take $t=m$, $M=n-1$, and the blocks $(1,\sigma)$ and $(n-1)$.
On the fiber, the wedge on the left of~\eqref{eq:disk-incidence} is the product of ordered kernels in~\eqref{eq:disk}, because reordering the differentials and their labels by the same permutation gives a triangular determinant.
Only $T_{n-2}=1$ contributes.
Let $\nu_\sigma$ denote the corresponding row on $V_m$ with this last parent suppressed.
For $j<m$, let $\iota_{j,h}$ append $T_{j+1}=h$ to a list and extend by zero on lists using the new spectator $j+3$.
The boundary maps are
\begin{equation}
 i_j y=\binom{y}{y}\,,\qquad
 \pi_j\binom{y}{u}=
 \begin{cases}
 (\iota_{j,1}-\iota_{j,j+2})u & j<m\,,\\[2pt]
 (\nu_\sigma u)_{\sigma} & j=m\,.
 \end{cases}
 \label{eq:disk-result}
\end{equation}
Starting with $y_1=1$, successive application of~\eqref{eq:disk-transfer} and~\eqref{eq:disk-result} proves~\eqref{eq:stages}.
At zero weight, the two possible parents $1$ and $i+1$ of each label $2\leq i\leq n-3$ contribute $1-\mathbf 1_{i+1\prec_\sigma i}$, so only the identity permutation survives.

At five points, we recover the two independent integrals of Section~\ref{sec:five-disk}.
Ordering the three possible parents of leg 2 as $1,3,4$ gives $S_1D_2=(q_1,-q_3,-q_4)^{\mathsf T}$.
By~\eqref{eq:five-ibp}, we have $S_1D_2=Lq$, where the embedding $L$ satisfies
\begin{equation}
 L=\begin{pmatrix}1&0\\-1&1\\0&-1\end{pmatrix}\,,\qquad
 A_2^{\mathsf T}L=LM\,,\qquad B_2^{\mathsf T}L=LN\,.
 \label{eq:five-embedding}
\end{equation}
The two matrix identities follow from~\eqref{eq:disk-update} with $M$ and $N$ as in~\eqref{eq:five-outer} and~\eqref{eq:five-system}.
The final projection takes the first entry and the sum of the first two entries of the lower block, sending $Lr$ to $r$.
This gives~\eqref{eq:five-transfer} for every word.

\section{Locality and gauge invariance at arbitrary multiplicity}\label{app:local}

The subtraction in Section~\ref{sec:section} gives an on-shell amplitude, whereas the DBI action requires a local operator.
We justify the passage from one to the other on the ten-dimensional mass shell.
The first two steps remove the channel denominators and put one field strength on each external leg.
Polynomial division then determines the coefficients of the local operators at every derivative order.

\subsection{Intersecting massless channels}\label{app:shells}

Factorization determines each residue at generic momenta on the cut.
To extend the cancellation to intersections of cuts, we work with complex momenta, which allow noncollinear configurations even on a two-particle cut.

We work over $\mathbb C$ with a nondegenerate symmetric form on $V=\mathbb C^{10}$.
We impose the ten-dimensional identities before reduction to the brane.
Parity even means invariance under $O(V)$, including reflections.
For $n\geq 4$ and a subset $J$ of polarization labels, the shell is defined by
\begin{equation}
 P=\sum_{i=1}^n p_i=0\,,\qquad
 p_i^2=0\,,\quad (1\leq i\leq n)\,,\qquad
 p_i\cdot\epsilon_i=0\,,\quad (i\in J)\,.
 \label{eq:ward-shell}
\end{equation}
Only the polarizations in $J$ are variables.
This convention includes the shell on which we test a Ward identity after replacing one polarization by its momentum.

Let $P_I=\sum_{i\in I}p_i$, where $2\leq|I|\leq n-2$.
We can treat the ordinary mass shell and the channel $d_I=P_I^2=0$ together by fixing the momentum flowing out of a group of external legs.

\subsubsection{Phase space at fixed total momentum}

Let $X_b(Q)$ consist of $b$ null vectors with prescribed sum $Q$.
For $b\geq2$, this variety is irreducible and has dimension
\begin{equation}
 \dim X_b(Q)=9b-10+\delta_{b,2}\,\mathbf{1}_{Q=0}\,.
 \label{eq:ward-fiber}
\end{equation}
Indeed, for $b=2$, we eliminate one vector and call the other $p$.
If $Q\ne0$, the equation $2p\cdot Q=Q^2$ defines an affine hyperplane.
On this hyperplane, the quadratic part of $p^2$ has rank nine for non-null $Q$ and eight for null $Q$.
The quadric is therefore irreducible of dimension eight in either case.
At $Q=0$, we have the entire null cone.
In four dimensions, for nonzero null $Q$, the restriction of $p^2$ to $Q^\perp$ has rank two and factors into two linear forms over $\mathbb C$.

For $b>2$, we project to the first $b-2$ null vectors, whose parameter space is irreducible of dimension $9(b-2)$.
The generic fiber is the geometrically irreducible quadric just described.
The fiber dimension increases by one only when the first $b-2$ vectors already sum to $Q$.
This costs at least nine dimensions since the last of those vectors is fixed by the others.
Every component has dimension at least $9b-10$ by the number of equations.
Over a proper closed subset where the fiber dimension stays eight, the total dimension is at most $9b-11$, and the jump locus gives at most $9b-18$.
Consequently, no component can lie over a proper closed subset of the base, and the generic fiber gives a unique component.
This proves~\eqref{eq:ward-fiber} and covers the uncut momentum variety $X_n(0)$.

On a cut, we first allow $Q=P_I$ to vary over the nonzero null cone.
The fiber is $X_{|I|}(Q)\times X_{n-|I|}(-Q)$.
The same argument gives a unique component of dimension $9n-11$ over this open set.
At $Q=0$, the base loses nine dimensions and the two fibers together gain at most two.
This excludes any further momentum component.

\subsubsection{Transverse polarizations and zero momenta}

Over the locus where every momentum is nonzero, the transverse polarizations form a vector bundle of rank $9|J|$.
It remains to exclude components where some momenta vanish and the polarization constraints lose rank.
If exactly $z$ momenta vanish on a side of size $b$, we set $a=b-z$.
Relative to $9b-10$ for the momenta and nine dimensions per retained polarization, the dimension change is bounded above by
\begin{equation}
 -8z+\eta(a,Q)\,,\qquad
 \eta(a,Q)=
 \begin{cases}
 10 & a=0\,,\quad Q=0\,,\\
 1 & a=1\,,\quad Q\ne0\,,\\
 1 & a=2\,,\quad Q=0\,,\\
 0 & \text{otherwise}\,,
 \end{cases}
 \label{eq:ward-zero}
\end{equation}
on every nonempty stratum.
Indeed, a zero leg frees at most one polarization component.
For $a\geq2$, the remaining count follows from~\eqref{eq:ward-fiber}, while a single remaining vector or an empty tuple has no freedom.
If $z>0$ this bound is strictly negative, including the case $a=0$ since then $z=b\geq2$.
At $Q=0$ on a cut, one must also subtract nine for the base.
For the uncut shell, we take a single side of size $n$ and $Q=0$.
Thus, all the exceptional strata have dimension below the lower bound for a component.

At a generic point on either side, the differential of the sum map from nonzero null vectors onto $V$ is surjective.
Its image has annihilator equal to the intersection of the lines spanned by the individual momenta.
Two nonparallel null vectors with null sum exist over $\mathbb C$ in ten dimensions, so this argument also holds on a two-particle side.
The nonzero null cone for $Q$ is smooth and the polarization equations have independent derivatives in the polarization directions.
Hence, the equations have full Jacobian rank generically, also in the uncut case.
Their codimension equals their number in the polynomial ring, so they define a complete intersection with no embedded associated primes.
Generic reducedness and irreducibility now give primality.

Thus, the coordinate rings of~\eqref{eq:ward-shell} and its single cut are integral domains of dimensions $9n-10+9|J|$ and $9n-11+9|J|$, respectively.
In particular, a polynomial that vanishes on a dense open part of a channel is a multiple of $d_I$ modulo the uncut equations.

\subsubsection{Distinguishing the propagators}

To check that no two inequivalent channels have the same zero set, we choose null vectors $u,v$ with $u\cdot v\ne0$.
Placing $u,v$ on one side and $-u,-v$ on the other shows that $d_I$ is nonzero in the uncut ring.
We set all unused momenta and all polarizations to zero in these tests.
For crossing channels $I,L$, we place the pair $u,-u$ in $I$ and $v,-v$ outside $I$, with one member of each pair in $L$.
For noncrossing distinct channels, take complements as needed so that $L\subsetneq I$.
We then place $u,v$ in $L$, $-u$ in $I\setminus L$, and $-v$ outside $I$.
Both tests give $d_I=0$ and $d_L\ne0$, as required.

After identifying a channel with its complement, the inverse propagators are therefore distinct prime factors on the shell.
If a numerator $M$ vanishes on every cut, we can write $M=d_I M'$.
On any other cut $d_L=0$, the factor $d_I$ is generically nonzero, so $M'$ must vanish there as well.
Iterating cancels every propagator without assuming unique factorization of the whole ring.
We can retain the homogeneous part with the required momentum degree and polarization dependence, and average over the compact real form of the orthogonal group to preserve Lorentz invariance.

\subsection{Ward identities with momentum conservation}\label{app:ward}

Applying~\eqref{eq:one-leg-lift} to every leg requires Ward identities that hold for independent null momenta.
The Yang--Mills three-gluon amplitude illustrates the role of momentum conservation.
It obeys the Ward identities on shell with a single power of momentum.
Three linearized field strengths would require at least three powers.

For a parity-even contact $C$ with $n\geq4$ and momentum degree $h$, we write $P=\sum_i p_i$ on the complex shell~\eqref{eq:ward-shell}.
We seek a polynomial of the same degree that agrees with $C$ on shell and obeys each Ward identity before setting $P=0$.
We keep the tips of the null cones because the substitution $\epsilon_i\to p_i$ loses rank at zero momentum.

\subsubsection{Replacing a polarization by its momentum}
We suppress the leg label and write $S=\mathbb C[p_1,\ldots,p_{10}]$, now using subscripts for vector components in an orthonormal basis.
We set $Q=p^2$, $A=S/(Q)$, and $E=(A\otimes V)/Ap$.
An element of $E$ is the coefficient of $\epsilon$ modulo transversality.
The one-leg Ward complex, in cohomological degrees zero and one, is
\begin{equation}
 E\xrightarrow{\ p\cdot\ } A\,,\qquad
 H^0=K=\ker(p\cdot)\,,\qquad H^1=A/(p_1,\ldots,p_{10})=\mathbb C\,.
 \label{eq:ward-one}
\end{equation}
The map is well defined since $p^2=0$ in $A$.

To apply~\eqref{eq:one-leg-lift} also to antisymmetric tensors, we write $\iota_p$ for contraction by $p$ on exterior powers of $V$.
In $S$, the components of $p$ form a regular sequence.
Explicitly, on polynomial $j$-vectors of momentum degree $b$, the operator $H=\sum_\mu v_\mu\wedge\partial_{p_\mu}$ for an orthonormal basis $v_\mu$ satisfies
\begin{equation}
 \iota_p H+H\iota_p=(b+j)\,\mathrm{id}\,.
 \label{eq:ward-homotopy}
\end{equation}
This proves exactness of the contraction complex in positive exterior degree.
For a representative $u\in S\otimes V$ of a class in $K$, we have $p\cdot u=Qt$ for some $t\in S$.
Thus, $u-pt=\iota_p a$ for a polynomial bivector $a$.
Pairing with $\epsilon$ gives a contraction with $p\wedge\epsilon$ on the shell.

We will use that $E$ and its submodule $K$ are torsion free over $A$.
Indeed, suppose $p r\in A\otimes V$ for some $r$ in the fraction field of $A$.
We then reduce $p_2(p_1 r)=p_1(p_2 r)$ modulo $p_1$.
The ring $A/(p_1)$ is a domain since the remaining quadric has rank nine.
It follows that $p_1r\in p_1A$ and hence $r\in A$.
This proves that $Ap$ is saturated in $A\otimes V$, as claimed.

\subsubsection{Eliminating the last momentum}
For a tensor product $N$ of single leg modules $A$, $E$, or $K$ with independent momenta, let $H_j(P,N)$ denote homology at $\Lambda^j V\otimes N$ for the differential $\iota_P$, where $P$ sums the momenta of these legs.
All tensor products are over $\mathbb C$ unless specified.
In particular, $H_0(P,N)=N/(P)N$ imposes momentum conservation.
The higher groups measure the obstruction to exactness in this operation.
Concretely, a cycle in degree one is a polynomial vector $u$ with $P\cdot u=0$ in the module.
It is a boundary if $u=\iota_P b$ for an antisymmetric tensor $b$ in the same module.
A nonzero class measures the obstruction to finding such a $b$ subject to the null and transverse constraints.

We write $N=N'\otimes L$ with last momentum $p$, so that $P=P'+p$.
Let $G_\bullet$ be a free resolution of $L$ over $S$.
Then
\begin{equation}
 H_j(P,N'\otimes L)\simeq H_j(N'\otimes_S G_\bullet)\,,\qquad
 p_\mu t=-P'_\mu t\,,\quad (t\in N')\,.
 \label{eq:ward-basechange}
\end{equation}
To see this, we form the double complex with terms $\Lambda^a V\otimes N'\otimes G_b$.
Taking resolution homology first leaves the contraction complex for $P$ on $N$.
In the other order, each free summand gives $N'[p_1,\ldots,p_{10}]$ with the contraction differential for $p+P'$.
Translation of the polynomial variables by the commuting operators $P'_\mu$ is invertible on this module.
Consequently, these ten translated variables form a regular sequence on the free terms even when $N'$ has relations.
Only degree zero survives, with $p=-P'$.
In either order the first homology calculation leaves a single row or column, so there are no further differentials after taking the second homology.
Both orders compute the homology of the same bounded total complex.
In particular, no flatness assumption on $N'$ over $S$ is needed.

We abbreviate $S\otimes\Lambda^j V$ by $L_j$, with $L_0=S$.
Omitting grading shifts, the resolutions we need are
\begin{align}
 &0\longrightarrow S\xrightarrow{Q}S\longrightarrow A\longrightarrow0\,,\nonumber\\
 &0\longrightarrow S\xrightarrow{(Q,-p)}S\oplus L_1
 \xrightarrow{(s,u)\mapsto ps+Qu}L_1\longrightarrow E\longrightarrow0\,,\nonumber\\
 &0\longrightarrow L_{10}\longrightarrow\cdots\longrightarrow L_5
 \longrightarrow L_4\oplus S\xrightarrow{\iota_p\oplus p}
 L_3\oplus L_1\xrightarrow{\rho} L_2\longrightarrow K\longrightarrow0\,,
 \label{eq:ward-resolutions}\\
 &\rho(b,u)=\iota_p b+p\wedge u\,,\qquad L_2\longrightarrow K\,,\quad
 a\longmapsto [\iota_p a]\,.\nonumber
\end{align}
The arrows from $L_j$ for $j\geq5$ are contraction with $p$, with zero component in the extra scalar summand at $j=5$.
For $E$, the equation $ps+Qu=0$ forces $Q$ to divide $s$.
For $K$, a relation $\iota_p a=ps+Qu$ gives $s=-p\cdot u$ after contraction.
Hence, $\iota_p(a-p\wedge u)=0$ and~\eqref{eq:ward-homotopy} gives $a\in\mathrm{im}\,\rho$.
Next, $\rho(b,u)=0$ implies $Qu=p(p\cdot u)$.
Since $Q$ is prime in $S$ and divides none of the coordinates of $p$, we have $p\cdot u=Qt$ and $u=pt$.
This leaves $\iota_p b=0$, which gives the $L_4$ summand.
The rest follows from~\eqref{eq:ward-homotopy} and injectivity of $t\mapsto pt$ over $S$.

There are two useful consequences.
First, the resolution lengths are one, two, and eight.
By~\eqref{eq:ward-basechange}, every nonempty product $N$ has $H_9(P,N)=H_{10}(P,N)=0$.
Exterior duality therefore gives
\begin{equation}
 P\wedge u=0\ \Longrightarrow\ u=Pt\,,\qquad
 Pt=0\ \Longrightarrow\ t=0\,,\qquad
 u\in V\otimes N\,,\quad t\in N\,.
 \label{eq:ward-wedge}
\end{equation}
Second, if there are at least two legs then multiplication by $P^2$ on $N$ is injective.
Indeed each finitely generated torsion-free module embeds into a finite free module over its cone ring by clearing denominators in a fraction-field basis.
Their tensor product gives an injection from $N$ into a free module over the coordinate ring of the product of cones.
This ring is a domain, and $P^2$ is a nonzero polynomial there since two independent null vectors can have nonzero inner product.

\subsubsection{Successive gauge variations}
We now track what happens when we successively substitute the momenta of different legs for their polarizations.
Let $\mathcal C^\bullet$ be the tensor product of the $n$ complexes~\eqref{eq:ward-one} with the usual signed differential $d$.
Thus, $d^2=0$ and $d$ commutes with $\iota_P$ acting on the exterior factor.
The two steps of the argument require the vanishing statements
\begin{align}
 H_j(P,\mathcal C^q)&=0\,,\qquad j>0\,,\quad 0\leq q\leq n\,,
 \label{eq:ward-vertical}\\
 H_q\big(P,H^q(\mathcal C^\bullet)\big)^{O(V)}&=0\,,\qquad 1\leq q\leq n\,.
 \label{eq:ward-diagonal}
\end{align}
For~\eqref{eq:ward-vertical}, every summand of $\mathcal C^q$ has $n$ factors of type $E$ or $A$.
We then resolve the last factor and apply~\eqref{eq:ward-basechange}.
For $A$, the required injectivity is that of $(P')^2$.
For $E$, the last two differentials become
\begin{equation}
 t\longmapsto((P')^2t,P't)\,,\qquad
 (s,u)\longmapsto -P's+(P')^2u\,.
 \label{eq:ward-evaluate}
\end{equation}
The first is injective.
For a cycle of the second, we wedge with $P'$ and use injectivity of $(P')^2$ to obtain $P'\wedge u=0$.
Equation~\eqref{eq:ward-wedge} gives $u=P't$ and then $s=(P')^2t$.
This proves exactness in positive degree.

For~\eqref{eq:ward-diagonal}, taking the one-leg cohomologies first gives
\begin{equation}
 H^q(\mathcal C^\bullet)\simeq
 \bigoplus_{|B|=q}
 \left(\bigotimes_{i\in B}\mathbb C_{p_i=0}\right)
 \otimes\left(\bigotimes_{i\notin B}K_i\right)\,.
 \label{eq:ward-kunneth}
\end{equation}
Here, we apply the K\"unneth formula over $\mathbb C$ before imposing momentum conservation.
Each degree-one factor sets the corresponding momentum to zero by~\eqref{eq:ward-one}.
Splitting the complexes as vector spaces proves that the product map is an isomorphism.
The identification by products of cocycles is equivariant under polynomial multiplication and the orthogonal group.
On a summand with $m=n-q$ surviving momenta, we write $N_m$ for the product of their $K_i$ and put $N_0=\mathbb C$.
The other $q$ momenta act by zero.
Eliminating the surviving momenta in turn gives the following $O(V)$ representation, with the internal degree shifts suppressed,
\begin{equation}
 H_q(P,N_m)\simeq\Lambda^{q+2m}V=\Lambda^{2n-q}V\,,\qquad 1\leq q\leq n\,.
 \label{eq:ward-obstruction}
\end{equation}

For $m>0$, we resolve one $K$ factor.
In homological degree $j\geq3$, the resolution in~\eqref{eq:ward-resolutions} is the ordinary exterior complex shifted by two, so eliminating that leg replaces $H_j(P,N_m)$ by $H_{j+2}(P',N_{m-1})$.
There are two exceptional degrees.
At $j=q=2$, a cycle in the extra scalar summand obeys $P't=0$ and hence vanishes by~\eqref{eq:ward-wedge}, since $m-1=n-3\geq1$.
At $j=q=1$, the cycle equation is $\iota_{P'} b+P'\wedge u=0$.
Contracting once more gives
\begin{equation}
 (P')^2u=P'(P'\cdot u)\,.
 \label{eq:ward-low}
\end{equation}
Now $m-1=n-2\geq2$, so $(P')^2$ acts injectively.
Wedging~\eqref{eq:ward-low} with $P'$ and using~\eqref{eq:ward-wedge} gives $u=P't$.
The scalar boundary removes this component, leaving exactly the exterior homology in degree three.
These counts explain the lower bound on multiplicity.
At $n=3$ the single remaining momentum in~\eqref{eq:ward-low} is null, so the injectivity argument fails, as anticipated by the Yang--Mills cubic vertex.
For example, at four points with $q=1$, each summand of~\eqref{eq:ward-kunneth} has three surviving momenta.
Writing $P_j$ for the sum of the $j$ surviving momenta, the successive eliminations give
\begin{equation}
 H_1(P_3,N_3)\simeq H_3(P_2,N_2)\simeq H_5(P_1,N_1)\simeq\Lambda^7 V\,.
 \label{eq:ward-four}
\end{equation}
The first step uses~\eqref{eq:ward-low} with two momenta remaining.
The next two use the ordinary exterior complex shifted by two.

In general, iterating the shift by two until no legs remain gives~\eqref{eq:ward-obstruction} since the final differential is zero.
Exterior powers above ten vanish.
No positive exterior power carries an $O(V)$ singlet, as one sees by reflecting individual basis vectors.
In particular, $\Lambda^{10}V$ transforms by the determinant.
This proves~\eqref{eq:ward-diagonal} and identifies where parity enters.
For $SO(V)$, $\Lambda^{10}V$ is a singlet, so the argument leaves a possible obstruction in the parity-odd sector.
The Chern--Simons forms in the classification of local counterterms by Barnich, Brandt, and Henneaux~\cite{Barnich:2000zw} occur in odd spacetime dimensions and do not explain this ten-dimensional singlet.

\subsubsection{Removing the total momentum from the Ward identities}

Before imposing total momentum, the multilinear component of the null and transverse quotient is $\mathcal C^0$.
Omitting one polarization gives the corresponding summand of $\mathcal C^1$.
By the mass shell analysis of Appendix~\ref{app:shells}, the pointwise Ward identities give zero in these latter quotients after imposing $P=0$.
We choose a representative $W_0\in\mathcal C^0$ of $C$.
Then $dW_0\in(P)\mathcal C^1$.
We can therefore begin the sequence
\begin{equation}
 W_j\in\Lambda^j V\otimes\mathcal C^j\,,\qquad
 dW_{j-1}=\iota_P W_j\,,\qquad 1\leq j\leq n\,.
 \label{eq:ward-descent}
\end{equation}
To continue, we observe that $\iota_P dW_j=d^2 W_{j-1}=0$ and apply~\eqref{eq:ward-vertical}.
When $n>10$ this argument forces $dW_{10}=0$ and all subsequent $W_j$ can be zero.
Since $d$ and $\iota_P$ each raise momentum degree by one, every $W_j$ can have degree $h$.
At each step, averaging over the compact real form $O(10)$ gives an invariant preimage in that finite-dimensional degree.

We now descend, starting with $dW_n=0$.
If $dW_j=0$ for $j>0$, the class of $W_j$ in Ward cohomology is a cycle for $\iota_P$ by~\eqref{eq:ward-descent}.
Its invariant homology class vanishes by~\eqref{eq:ward-diagonal}.
Thus, $[W_j]=\iota_P[B_j]$ in Ward cohomology.
Choosing a Ward cocycle to represent $[B_j]$, we see that $W_j-\iota_P B_j$ is $d$-exact.
Writing this difference as $dU_j$ gives
\begin{equation}
 W_j=\iota_P B_j+dU_j\,,\qquad
 d(W_{j-1}-\iota_P U_j)=\iota_P^2 B_j=0\,.
 \label{eq:ward-correct}
\end{equation}
Here, $B_j\in\Lambda^{j+1}V\otimes\mathcal C^j$ and $U_j\in\Lambda^j V\otimes\mathcal C^{j-1}$ can be chosen invariant of degree $h-1$.
Replacing $W_{j-1}$ by the expression in parentheses preserves its preceding relation since $\iota_P^2=0$.
This procedure ends with a representative of the contact $C$ changed only by a multiple of total momentum and lying in $\ker(d|_{\mathcal C^0})=\bigotimes_i K_i$.

Each factor $K_i$ now supplies one $f_i$ through~\eqref{eq:one-leg-lift}.
There are $h-n$ momenta left, so no nonzero contact of this type exists when $h<n$.
We then average the resulting polynomial lift once more to make its coefficient tensor orthogonally invariant.
Such tensors are spanned by metric pairings.
For example, we compute the average using an orthonormal frame and integrate its columns from last to first.
Conditionally on the preceding columns, a column is uniform on the unit sphere of their orthogonal complement.
Its odd moments vanish and its even moments are sums of pairings of the complementary projector by the Gaussian moment formula.
Expanding that projector in the metric and the preceding columns proves the assertion by iteration.
A final finite average over label permutations with the required cyclic and reflection signs preserves the given contact.
All these operations are polynomial in vector components.
Thus, the decomposition~\eqref{eq:contact-tensors} holds on the actual ten-dimensional shell at arbitrary multiplicity, including the Gram relations.
Henning, Lu, Melia, and Murayama~\cite{Henning:2017fpj} likewise implement the mass shell and momentum conservation by taking a quotient of a polynomial ring.
Here, we also need a representative satisfying all the Ward identities before imposing momentum conservation.

As a check, we count the parity-even contacts with cyclic symmetry and reflection sign $(-1)^n$ directly in the polarization variables~\cite{Jejjala:2026dbidata}.
At four points, we use $z_{i,i\pm1}$, the polarization pairs, $s$, and $t$.
At momentum degrees $0$, $2$, and $4$, the Ward identity on leg~1 has ranks $2$, $8$, and $14$ on $2$, $8$, and $18$ independent orbit sums, respectively, leaving four contacts at degree four.
At five points, the same calculation gives $0$, $6$, $36$, and $126$ contacts at degrees $3$, $5$, $7$, and $9$, respectively.
The six at degree five are the contractions in~\eqref{eq:five-traces}, and the last count is~\eqref{eq:five-count}.

\subsection{Polynomial division for the contact vertices}\label{app:division}

We solve~\eqref{eq:section-map} uniformly in the derivative order.
For an individual word of the associator, the disk and the lower trees can have different residues.
We therefore define a linear map on all polynomial numerators that solves the equations whenever they are consistent.
It uses rational operations on polynomials and the finite matrix substitutions illustrated at four points in Section~\ref{sec:finite}.

\subsubsection{Matching the polarization dependence}

We eliminate $p_n$ by conservation, impose the null conditions, and solve the remaining linear relation among momentum products.
We use the formal coordinates $q_j=p_{h_j}\cdot p_{l_j}$ with $h_j<l_j<n$, omitting the pair $(n-2,n-1)$.
There are $s=n(n-3)/2$ coordinates.
We also eliminate linear relations in $\epsilon_i\cdot p_j$ by transversality and conservation.
We regard the $q_j$ as variables of a polynomial ring and impose all further identities by separate columns.

Let $Y_\beta$ run over the monomials made from the remaining $\epsilon_i\cdot p_j$ and $\epsilon_i\cdot\epsilon_j$, with each polarization occurring once.
The multi-index distinguishes these monomials from a Yang--Mills amplitude $Y_n$.
Let $T_\gamma$ run over all products of Lorentz traces of linearized curvatures and open chains $p_i\cdot f_{a_1}\cdots f_{a_k}\cdot p_j$ with $k\geq 1$, covering all curvature labels exactly once.
Pure momentum products belong to the coefficient ring.
These exhaust the contractions in~\eqref{eq:contact-tensors}, since each curvature carries two indices.
The following finite matrix describes the lift,
\begin{equation}
 T_\gamma=\sum_\beta Y_\beta M_{\beta\gamma}(q)\,,\qquad
 Q_n=\big(\Delta_n M\ \ J_n\big)\,,\qquad
 \Delta_n=\prod_{I}d_I\,.
 \label{eq:pres}
\end{equation}
The product runs once over every bipartition into sets of size at least two, so that it also clears the auxiliary orderings of~\eqref{eq:disk}.
The columns of $J_n$ generate all polynomial relations among the $Y_\beta$ on the ten-dimensional shell.

To see why these columns matter, we consider the determinant of the matrix of pairings between the two lists
\begin{equation}
 (p_1,\ldots,p_7,\epsilon_1,\ldots,\epsilon_4)\,,\qquad
 (p_1,\ldots,p_7,\epsilon_5,\ldots,\epsilon_8)\,.
 \label{eq:gram}
\end{equation}
The determinant vanishes in ten dimensions, is multilinear in the eight polarizations, and satisfies every Ward identity by row or column dependence.
To test the linear constraints alone, we take a symmetric momentum block with zero diagonal and nonzero entries on the edges of a seven-cycle of weights $(1,1,1,1,1,1,-6)$.
The sum of the weights vanishes, as required by $p_8^2=0$.
With zero mixed blocks and a unit $4\times4$ polarization block, the determinant is $-12$.
These formal scalar products satisfy all the linear constraints and violate the ten-dimensional Gram identity.

Given amplitude data $C$, we reduce the polynomial numerator $\Delta_n C$ to the above variables and let $b$ be its column of coefficients in the $Y_\beta$.
We choose a rational linear map $S_n$ on these columns that respects momentum degree and solves the system whenever it is consistent,
\begin{equation}
 Q_n S_n Q_n=Q_n\,,\qquad (x,y)^{\mathsf T}=S_n b\,.
 \label{eq:section-map}
\end{equation}
Here, $(x,y)^{\mathsf T}$ denotes the stacked columns, with $y$ in the relation coordinates.
At any fixed grade, we can take the first independent columns in a fixed order, solve using independent rows, and set the other coordinates to zero.
We extend the map linearly over the periods in the input.
For a physical contact, the construction in Appendix~\ref{app:ward} ensures that $b\in\im Q_n$.
We obtain $\Delta_n(C-\sum_\gamma x_\gamma T_\gamma)=0$ on the shell and hence equality of the two symbols there by the cancellation argument in Appendix~\ref{app:shells}.

For the comparison in~\eqref{eq:reference-difference}, we want two numerators that differ by a ten-dimensional identity to give the same lift.
We then apply the construction of~\eqref{eq:section-map} to $J_n$ itself to choose a homogeneous linear map $S_J$ and use
\begin{equation}
 J_n S_J J_n=J_n\,,\qquad b^\circ=(1-J_n S_J)b\,,\qquad
 (x,y)^{\mathsf T}=S_n b^\circ\,.
 \label{eq:gram-choice}
\end{equation}
The subtraction changes $b$ by a relation and annihilates every column in $\im J_n$.
Thus, $b^\circ$ depends only on the on-shell numerator.
Since $\im J_n\subseteq\im Q_n$, the system remains consistent whenever the original one was.
The same polynomial divisions below implement both maps, so this choice also works for the finite matrices of Section~\ref{sec:finite}.

\subsubsection{The ten-dimensional relations and momentum degree}

At $r$ points, we work in the polynomial ring $R_r$ of the formal momentum products $q_j$, each of degree one.
To construct $J_r$ in~\eqref{eq:pres}, we compute the kernel of the map that sends a column $b$ to $\sum_\beta b_\beta Y_\beta$ evaluated in the vector-component ring of the shell.
This includes pure momentum Gram identities multiplying individual polarization monomials.
The kernel is finitely generated because $R_r$ is Noetherian and the number of rows is finite.

To compute the relations, we adjoin variables for the scalar products and impose their expressions in vector components together with the shell equations.
We eliminate the vector components and take generators homogeneous in momentum degree and in the degree of each polarization.
For the multilinear sector, we multiply every generator of polarization degrees at most one by all monomials supplying the missing polarizations exactly once.
The remaining momentum products are coefficients in $R_r$.
This gives the required columns over $\mathbb Q$, since all the original equations have rational coefficients.
With these columns present, we can do the division in the polynomial ring, retaining the Gram relations as part of the equations.

Different rows and columns of $Q_r$ carry different numbers of explicit momenta.
We assign row $\beta$ the shift $b_\beta^{\rm row}=(\deg_p Y_\beta-r)/2$, where $\deg_p$ counts individual momenta.
This is an integer because each polarization pair removes two momenta.
A curvature column $\gamma$ has shift $c_\gamma^{\rm col}=\deg\Delta_r+a_\gamma$, where $a_\gamma$ counts the open chains.
Each homogeneous relation column likewise has a definite shift.
Writing the row and column shifts as $b_i,c_j$, the degree of each nonzero entry is $\deg Q_{ij}=c_j-b_i$.
A coefficient in row $i$ of degree $D-b_i$ has total grade $D$, and the same convention applies to column $j$ with shift $c_j$.
The cleared numerator at weight $w$ has grade $D=\deg\Delta_r+w+2-r$.
A solution respecting this grading gives degree $D-c_\gamma^{\rm col}=w+2-r-a_\gamma$ for the curvature coefficient, as required by~\eqref{eq:finite-degree}.

\subsubsection{Reduction to one fewer variable}

We suppress the multiplicity label on $Q_r$.
We choose a maximal nonsingular minor $A$ of $Q$ over the rational function field.
On the selected rows, the equations take the form $Ax+By=g$, with $x$ the coefficients of the pivot columns and $y$ all others.
For a consistent input, linear dependence over the fraction field then ensures that the remaining rows hold as well.
At rank zero, the map is zero.
If $\det A$ is a nonzero constant, we set $y=0$ and $x=A^{-1}g$.
This includes the case of no variables.

Otherwise $\det A$ is homogeneous of degree $d>0$ equal to the sum of the pivot column shifts minus the sum of the selected row shifts.
We choose a rational direction on which the determinant is nonzero and make a linear change of variables taking this direction to the last coordinate axis.
In the new coordinates, the ring is $R'[t]$.
With $a$ the coefficient of $t^d$ in the determinant, we set
\begin{equation}
 p=\frac{\det A}{a}\,,\qquad D_A=\frac{\operatorname{adj} A}{a}\,,\qquad
 C=D_A B\,,\qquad D_A A=pI\,.
\end{equation}
The pivot equations now read $p x+C y=D_Ag$, with $p$ monic in $t$.
We first reduce modulo $p$ to determine a suitable $y$ and then divide to obtain $x$,
\begin{equation}
 \overline C\,\overline y=\overline{D_Ag}\,,\qquad
 x=\operatorname{quo}_p(D_Ag-Cy)\,.
 \label{eq:finite-division}
\end{equation}
In the first equation, represent multiplication by each entry of $C$ in the basis $1,t,\ldots,t^{d-1}$ of $R'[t]/(p)$.
This gives a polynomial system over $R'$ with one fewer variable.
We then apply the same prescription recursively and lift the resulting $y$ with $t$-degree below $d$.
For consistent data, the reduced system has a solution and the remainder of $D_Ag-Cy$ vanishes.
Since $D_A$ is invertible over the fraction field, the solution then satisfies the original pivot equations.
For other inputs, the quotient in~\eqref{eq:finite-division} still defines a linear output.
We then undo the coordinate change and restore the original column order.
The resulting map $S$ is $\mathbb Q$-linear on the entire target and satisfies $QSQ=Q$.

For a selected row $i$ and pivot column $j$, each nonzero cofactor gives $\deg(D_A)_{ji}=d+b_i-c_j$.
In the reduced system, the column for $[t^l]y_k$ has shift $c_k+l$ and the row for $[t^h]\overline{(D_Ag)_j}$ has shift $c_j+h-d$.
Reduction modulo a homogeneous $p$ preserves total degree, and the final quotient lowers it by $d$.
Consequently, the recursion preserves the original grading at every step.

\subsubsection{Division inside a matrix product}

Let $C_p$ represent multiplication by $t$ modulo $p$ on columns of remainder coefficients in increasing powers of $t$, with coordinate vectors $e_0,\ldots,e_{d-1}$.
The quotient and remainder of any polynomial $g_0$ are obtained together from
\begin{equation}
 \mathsf T_p=\begin{pmatrix}t&e_{d-1}^{\mathsf T}\\0&C_p\end{pmatrix}\,,\qquad
 g_0(\mathsf T_p)\binom{0}{e_0}
 =
 \binom{\operatorname{quo}_p(g_0)}
       {\operatorname{coeff}_{t}\big(\operatorname{rem}_p(g_0)\big)}\,.
 \label{eq:finite-companion}
\end{equation}
Indeed, multiplying $pu+v$ by $t$ for $\deg_t v<d$ changes the quotient to $tu+[t^{d-1}]v$ and the remainder column to $C_p\operatorname{coeff}_{t}(v)$.
Starting with $1$ establishes~\eqref{eq:finite-companion} on every power of $t$ and hence on every polynomial by linearity.
When only the remainder is needed in the recursive call, its column is $g_0(C_p)e_0$.
All other variables act by scalar matrices.
Thus, division, the recursive step, and reassembly of the coefficients of $y$ use only commuting matrix substitutions, fixed polynomial factors, and linear combinations.
Each preserves the finite representation~\eqref{eq:finite-recognition}, with sizes determined by the polynomial system at the given multiplicity.
Finally, we discard the relation coordinates and apply~\eqref{eq:order} and~\eqref{eq:cov} to the curvature coefficients.

\begin{samepage}
\paragraph{Matrix sizes:}
Suppose that each scalar input to~\eqref{eq:section-map} has a representation~\eqref{eq:finite-recognition} with at most $M\geq1$ states.
Write $u$ for the number of columns of $Q$, $k$ for its rank, and $d$ for the degree of $\det A$ when $k>0$.
For the division just described, $M R(Q)$ states suffice for each scalar output, where
\begin{equation}
 R(Q)=
 \begin{cases}
 1 & k=0\,,\\
 k & k>0\,,\quad d=0\,,\\
 k(d+1)\big[1+(u-k)d^2R(\overline C)\big] & k>0\,,\quad d>0\,.
 \end{cases}
 \label{eq:division-size}
\end{equation}
\end{samepage}
Here, $\overline C$ in~\eqref{eq:finite-division} has $kd$ rows and $(u-k)d$ columns over a ring with one fewer variable.
We omit the recursive term when $u=k$.

The zero map takes one state.
For constant nonzero determinant, each entry of $A^{-1}g$ takes at most $kM$ states by direct sum.
For $d>0$, the same estimate holds for $D_Ag$, and substitution of $C_p$ multiplies the size by $d$ for each remainder coefficient.
After the recursive step, reassembling the $d$ coefficients of each component of $y$ therefore takes at most $d^2 k M R(\overline C)$ states.
For each pivot component we add at most $u-k$ such contributions to a component of $D_Ag$ and take the quotient using~\eqref{eq:finite-companion}, at a cost of a further factor $d+1$.
This gives~\eqref{eq:division-size}.
If we first apply~\eqref{eq:gram-choice}, the input bound acquires a factor of at most $1+u_J R(J_n)$, where $u_J$ is the number of columns of $J_n$.

\section{Constant fields and lower-order interactions}\label{app:scattering}

To identify the determinant in~\eqref{eq:dbi}, we show that scattering determines the couplings without explicit derivatives.
We then specify the lower interactions and the off-shell quartic vertices used in Sections~\ref{sec:example} and~\ref{sec:vertices}.

\subsection{Determining the couplings of constant fields}\label{app:injective}

A constant Abelian field strength on a single brane can be any two-form.
Each gluon probes a simple two-form $f_i=p_i\wedge\epsilon_i$ with $p_i^2=p_i\cdot\epsilon_i=0$, and the momenta of all the gluons must sum to zero.
Setting all momenta to zero would erase the contact.
We recover the coupling from the coefficient of its lowest allowed power of momentum.
We fix the color ordering and the lower vertices, including their off-shell continuation, and subtract their full contribution as in~\eqref{eq:lower}.
At weight $n-2$, the remaining $n$-gluon vertex has exactly one power of momentum per field strength and none to spare for derivatives.
In the parity-even sector, we can write
\begin{equation}
 [C_n]_{n-2}(\{p_i,\epsilon_i\})=\mathcal T(f_1,\ldots,f_n)\,,\qquad
 n\geq4\,.
 \label{eq:algebraic-wave}
\end{equation}
Here, $\mathcal T$ is the Lorentz tensor multiplying the ordered product of $n$ field strengths, in the normalization of the leading vertex.
To see how much of this tensor the waves measure, we consider a possible change $\delta\mathcal T$ that leaves~\eqref{eq:algebraic-wave} unchanged for every physical polarization.
We work with complex momenta in ten dimensions.

\subsubsection{Separating the Lorentz contractions}

At four points, the part of $K$ in~\eqref{eq:t8} containing only contractions between polarizations and momenta vanishes identically.
Four identical transverse polarizations instead give $K=s^2+t^2+u^2$, as in~\eqref{eq:scalar-test}.
Together these measurements determine all the couplings at four points.
From five through ten points, the terms with only mixed contractions suffice.

To isolate these terms, we set the formal scalar products $\epsilon_i\cdot\epsilon_j$ to zero and write
\begin{equation}
 Z_{ij}=\epsilon_i\cdot p_j\,,\qquad Z_{ii}=0\,,\qquad \sum_j Z_{ij}=0\,.
 \label{eq:Z}
\end{equation}
Here, $Z$ denotes the matrix of mixed products.
Setting the polarization pairs to zero selects coefficients in a polynomial in scalar products and places no orthogonality condition on the physical polarizations.

We must check that this selection respects on-shell identities.
After eliminating $p_n$ by momentum conservation, the mass-shell argument in Appendix~\ref{app:shells} expresses any polynomial that vanishes on all the waves as a sum of multiples of the null and transverse constraints.
These constraints are scalar products or linear combinations of them.
Averaging their coefficients over $O(10)$ preserves the identity and expresses the coefficients in terms of metric contractions of the required degree.
The total number of vector factors in each term is $2n$.
For $n\leq10$, there are no independent Gram identities at this degree.
Indeed, we can distinguish repeated vector arguments by polarization, replacing each vector by a sum of independent vectors and extracting the multilinear coefficient.
For any chosen pairing of the $2n$ arguments, we assign the same unit vector to both members of each pair and use a different orthonormal direction for every pair.
Only the chosen contraction survives.
Thus, in this degree, we can treat the scalar products as formal variables subject to the explicit kinematic constraints.
For the mixed products, these are precisely~\eqref{eq:Z}.

All metric contractions of the $f_i$ are products of Lorentz traces since each $f_i$ carries two antisymmetric indices.
A trace of length one vanishes.
In a longer trace, each $f_i$ can supply either $p_i$ or $\epsilon_i$ to the contraction with the next field strength.
A change of orientation forces a polarization pair somewhere along the cycle, so the mixed part is
\begin{equation}
 \tr(f_{i_1}\cdots f_{i_k})\longmapsto
 \prod_{a=1}^k Z_{i_a i_{a+1}}+(-1)^k\prod_{a=1}^k Z_{i_{a+1}i_a}\,,\qquad
 i_{k+1}=i_1\,.
\end{equation}
For a product of traces, each orientation gives a monomial $m_\pi=\prod_i Z_{i,\pi(i)}$ with no fixed point in the permutation $\pi$.
The row sums in~\eqref{eq:Z} give one combination that the waves cannot distinguish,
\begin{equation}
 \det Z=\sum_{\pi}\operatorname{sgn}(\pi)\,m_\pi=0\,,
\end{equation}
where the sum omits permutations with fixed points.

We can check for further cancellations by choosing mixed products that isolate two terms at a time.
Let us take permutations $\pi$ and $\sigma$ that differ by interchanging the images of two rows $a,b$ and have no fixed points.
In these rows, we put $1$ in the $\pi$ entry and $-1$ in the $\sigma$ entry.
In each other row $i$, we put $1$ in column $\pi(i)$ and $-1$ in either column $\pi(a)$ or $\pi(b)$, avoiding column $i$.
We then set all remaining entries to zero.
This assignment respects~\eqref{eq:Z}.
Rows $a,b$ exhaust their two columns in any surviving permutation, so the only nonzero monomials are $m_\pi=m_\sigma=1$.
The two coefficients in a vanishing combination must therefore have opposite signs and equal magnitude.

These interchanges relate every coefficient to every other one.
Exchanging the images of two labels in different cycles joins the cycles, so we can always reach a single cycle.
To reverse two neighbors in a segment $p\to a\to b\to q$, we exchange the images of $p,b$ and then those of $p,a$.
The intermediate cycles have lengths $2$ and $n-2$, and the final segment is $p\to b\to a\to q$.
Such adjacent exchanges generate all orderings of the cycle.
The relative coefficients are consequently fixed by permutation sign, leaving only the determinant.

Each monomial specifies its Lorentz traces up to cyclicity and reversal.
For $5\leq n\leq10$, let us compare the orientations $(123)(4\cdots n)$ and $(132)(4\cdots n)$.
Reversing the three-cycle preserves its sign in the determinant and reverses the sign of the Lorentz trace.
The mixed part of $\delta\mathcal T$ can therefore be proportional to $\det Z$ only if it vanishes term by term.
At four points, the expansion of~\eqref{eq:t8} gives $K\mapsto-4\det Z$.
The scalar amplitude~\eqref{eq:scalar-test} fixes the coefficient of $K$ and removes this last ambiguity.
Thus, the full polarization dependence fixes the tensor up to algebraic identities among the contractions.

\subsubsection{Independent wave directions at higher multiplicity}

With eleven or more gluons, we can choose the wave directions independently and adjust the energies to impose momentum conservation.
We choose generic null vectors $p_i$ such that any ten span $\mathbb C^{10}$.
For every $i$, the other vectors span the space, so there is a relation $\sum_j c_jp_j=0$ with $c_i\ne0$.
A generic linear combination of these relations has every $c_i\ne0$.
Rescaling the momenta by these coefficients preserves transversality and gives
\begin{equation}
 0=\delta\mathcal T(c_1p_1\wedge\epsilon_1,\ldots,c_np_n\wedge\epsilon_n)
   =\left(\prod_i c_i\right)\delta\mathcal T(p_1\wedge\epsilon_1,\ldots,p_n\wedge\epsilon_n)\,.
 \label{eq:rescale}
\end{equation}
Polynomial continuation extends the result to all null directions.
We can now superpose waves independently in each argument.
For mutually orthogonal unit vectors $u,v,w$, the two momenta $u\pm\ii w$ are null and transverse to $v$, and
\begin{equation}
 u\wedge v=\tfrac12\big[(u+\ii w)\wedge v+(u-\ii w)\wedge v\big]\,.
\end{equation}
The waves therefore span all 45 components of a two-form, so $\delta\mathcal T$ vanishes on arbitrary field strengths.
This completes the argument for the constant field terms of Section~\ref{sec:reduction}.

\subsection{The lower action and the off-shell quartic vertices}\label{app:lower}

We use the field variables of Koerber and Sevrin~\cite{Koerber:2002zb} with the overall sign of the fourth-order term corrected by Sevrin and Wijns~\cite{Sevrin:2003vs}.
In (1.1)--(1.6) of~\cite{Sevrin:2003vs}, we restore $\ell=2\pi\alpha'$ and replace their anti-Hermitian curvature by $\ii F$, keeping $D$ unchanged.
With $I_j=\tr[(\eta^{-1}F)^j]$ and the tension omitted, the density in our conventions is
\begin{align}
 L_{\leq4}&=\tfrac14\Tr_c I_2+\ell^2 L_2+
        4(\alpha')^3\zeta(3)L_3+\ell^4(L_{4,0}+L_{4,2}+L_{4,4})\,,\label{eq:lower-density}\\
 L_2&=\STr_c\!\left(\tfrac18 I_4-\tfrac1{32}I_2^2\right)\,,\\
 L_3&=\Tr_c\!\left([F_{CB},D_D F_{EA}]\,D^E[F^{DC},F^{AB}]\right)\,,
 \label{eq:lthree}\\
 L_{4,0}&=\STr_c\!\left(\tfrac1{12} I_6-\tfrac1{32}I_4 I_2+\tfrac1{384}I_2^3\right)\,.
\end{align}
The algebraic terms follow from~\eqref{eq:ref}.
For the derivative terms, let $A_r$ and $B_r$ denote the contractions in the order of the two derivative sums in (1.6) of~\cite{Sevrin:2003vs}, with the explicit curvatures written in our conventions.
The first sum contains four explicit curvatures and the second contains two.
The factors $\ii^4$ and $\ii^2$ therefore give
\begin{equation}
 L_{4,2}=-\frac1{48}\sum_{r=1}^8 a_r A_r\,,\qquad
 L_{4,4}=\frac1{1440}\sum_{r=1}^8 b_r B_r\,,
 \label{eq:fourth}
\end{equation}
where $(a_r)=(-2,-1,2,3,2,2,2,1)$ and $(b_r)=(1,4,2,6,4,4,4,2)$.
Table~\ref{tab:lower} gives the contractions in our conventions.
Each space in a row separates factors of the symmetrized color trace.
The last two digits of a factor label the indices of $F$, and the preceding digits label covariant derivatives in the order written.
Brackets denote commutators of derivatives nested to the right.
For example, $[563]$ stands for $[D_5,[D_6,D_3]]$.
We contract repeated indices with the metric.
Before counting curvature slots, we expand the derivative commutators using~\eqref{eq:ddf}.
In particular, each $B_r$ then has at least four slots.
The accompanying note checks these contractions on the connection in~\eqref{eq:pauli-field} and in six-gluon scattering.

\begin{table}[!htbp]
\centering
\small
\renewcommand{\arraystretch}{1.12}
\begin{tabular}{@{}crlrl@{}}
\toprule
$r$ & $a_r$ & $A_r$ & $b_r$ & $B_r$\\
\midrule
1&$-2$&\texttt{12 16523 634 45}&1&\texttt{6[42]55[13]612 34}\\
2&$-1$&\texttt{12 5623 6134 45}&4&\texttt{26[41][563]512 34}\\
3&2&\texttt{12 [61]523 34 456}&2&\texttt{2[64][61]5[53]12 34}\\
4&3&\texttt{4512 23 [61]34 56}&6&\texttt{2[64]5[61][53]12 34}\\
5&2&\texttt{6[45]12 23 134 56}&4&\texttt{65[64][51][43]12 23}\\
6&2&\texttt{6512 [61]23 34 45}&4&\texttt{65[42][61][53]12 34}\\
7&2&\texttt{[61]3412 23 45 56}&4&\texttt{6[54][32][561]12 34}\\
8&1&\texttt{[64]12 23 [31]45 56}&2&\texttt{[61][26][54][53]12 34}\\
\bottomrule
\end{tabular}
\caption{\textsf{Derivative contractions in~\eqref{eq:fourth} translated from~\cite{Sevrin:2003vs}.
The weights exclude the common factors in~\eqref{eq:fourth}.}}
\label{tab:lower}
\end{table}

For the exchange in Section~\ref{sec:example}, we need the four-gluon vertices before imposing the mass shell condition on the internal leg.
We strip off $(\alpha')^a\zeta(a)$ at weights $a=2,3,4$.
At weight two, $V_2=K$.
To write $V_3$ and $V_4$ compactly, we set $Q=p_a+p_b+p_c$ in each summand and define
\begin{align}
 U_{abcd}&=p_b f_c f_a f_d f_b(p_c+p_d)\,,\\
 W_{abcd}&=(Q\cdot p_c)(p_b+p_c)^2\operatorname{tr}(f_a f_c f_b f_d)
           -4(p_b\cdot p_c) Q f_b f_d f_a f_c Q\,.
\end{align}
Here, juxtaposition denotes contraction of Lorentz indices.
Summing over the four rotations of $abcd=1234$ with unit weight gives
\begin{align}
 V_3&=-4\sum_{\mathrm{cyc}}(U_{abcd}-U_{bacd}-U_{abdc}+U_{badc})\,,\label{eq:six-vthree}\\
 V_4&=5\sum_{(a,b,c,d)\in S_4}(p_b\cdot p_c)(2p_b+p_c) f_a f_b f_c f_d p_b
       \nonumber\\
 &\hspace{1cm}+\sum_{\mathrm{cyc}}(W_{abcd}-W_{acbd}-W_{cabd}+W_{cbad})\,.
 \label{eq:six-vfour}
\end{align}
For four on-shell gluons, $V_3$ and $V_4$ reduce to $(s+t)K$ and $(s^2+t^2+st/4)K$, respectively, in agreement with~\eqref{eq:h}.

\bibliographystyle{JHEP-serial}
\bibliography{DBI_JHEP}
\end{document}